\documentclass[12pt]{article}
\pdfoutput=1
\usepackage{epsf,amsfonts,amssymb,epsfig,amsmath,graphics,cite}
\usepackage{hyperref,graphicx,subfig}
\usepackage{slashed}
\usepackage{bbm}
\usepackage{xcolor}
\usepackage{soul}
\usepackage{mathrsfs}
\usepackage[normalem]{ulem}
\makeatletter

\newcommand{\Rmnum}[1]{\expandafter\@slowromancap\romannumeral #1@}
\makeatother

\makeatletter
\DeclareRobustCommand{\jpg}{\@ifnextchar2{\jpg@two}{\jpg@one}}
\newcommand{\jpg@one}[1]{\textbf{jpg: {#1}}}
\long\def\jpg@two2#1{{\color{red}\textbf{jpg2: {#1}}}}
\makeatother

\definecolor{claudebrickred}{HTML}{B6321C}

\newcommand{\nn}{\notag }
\def\be{\begin{equation}}
\def\ee{\end{equation}}
\def\bea{\begin{eqnarray}}
\def\eea{\end{eqnarray}}

\newcommand{\ii}{\mathrm{i}}

\newcommand{\diff}{\mathrm{d}}
\newcommand{\vol}{\mathrm{vol}}
\newcommand{\C}{\mathbb{C}}

\newcommand{\tX}{\widetilde{X}}

\newcommand{\tL}{\widetilde{L}}

\newcommand\cA{\mathcal{A}}

\newcommand\cC{C}
\newcommand\cD{\mathcal{D}}
\newcommand\cK{\mathcal{K}}
\newcommand\cG{\mathcal{G}}
\newcommand\cF{\mathcal{F}}
\newcommand\tcF{\widetilde{\mathcal{F}}}
\newcommand\cL{\mathcal{L}}

\newcommand\cN{\mathcal{N}}

\newcommand\cR{\mathcal{R}}

\newcommand\cT{\mathcal{T}}
\newcommand\cV{\mathcal{V}}

\newcommand\cI{\mathcal{I}}
\newcommand\bL{\mathbb{L}}
\newcommand\bW{\mathbb{W}}
\newcommand\bT{\mathbb{T}}
\newcommand{\e}{\mathrm{e}}
\newcommand{\dd}{\mathrm{d}}

\newcommand{\tz}{\tilde{z}}

\newcommand{\R}{\mathbb{R}}
\newcommand{\Z}{\mathbb{Z}}

\newcommand{\DeltaIFT}{\Delta^I_\text{FT}}

\newcommand{\BilinearTwo}{\Upsilon}

\newcommand{\BilinearConf}{\lambda}
\newcommand{\BilinearSO}{\theta}
\newcommand{\BilinearSU}[2]{\Theta^{#1}{}_{#2}}

\newcommand{\BilinearOneMix}{\rho}

\newcommand{\fund}{\mathrm{II}}

\def\etet1{\nu}

\newcommand{\PsiSO}{\Psi_{SO(1,1)}}
\newcommand{\PsiSU}{\Psi_{SU(2)}}

\newcommand{\gammas}{\gamma}
\newcommand{\boldI}{\mathbb{I}}
\newcommand{\boldJ}{\mathbb{J}}
\newcommand{\g}{\mathfrak{g}}

\DeclareMathOperator{\Tr}{Tr}

\newcommand{\hook}{\mathbin{\rule[.2ex]{.4em}{.03em}\rule[.2ex]{.03em}{.9ex}}}
\newcommand{\ph}[1]{\phantom{#1}}

\newcommand{\newkappa}{\varsigma}

\newcommand{\eqstar}{%
  \refstepcounter{equation}%
  \tag{\theequation$^{\star}$}%
}

\numberwithin{equation}{section}       

\begin{document}
\begin{titlepage}

\vskip 1cm

\begin{center}

{\Large \bf Equivariant localization for \\ 
\vskip 0.2cm
conformal supergravity}

\vskip 1cm
{Pietro Benetti Genolini,$^{\mathrm{a}}$ Florian Gaar,$^{\mathrm{b}}$ Jerome P. Gauntlett,$^{\mathrm{c}}$
\vskip 0.1cm
 and James Sparks$^{\mathrm{b}}$}

\vskip 1cm

${}^{\mathrm{a}}$\textit{D\'epartement de Physique Th\'eorique, Universit\'e de Gen\`eve,\\
24 quai Ernest-Ansermet, 1211 Gen\`eve, Suisse\\}

\vskip 0.2cm

${}^{\mathrm{b}}$\textit{Mathematical Institute, University of Oxford,\\
Andrew Wiles Building, Radcliffe Observatory Quarter,\\
Woodstock Road, Oxford, OX2 6GG, U.K.\\}

\vskip 0.2cm

${}^{\mathrm{c}}$\textit{Abdus Salam Centre for Theoretical Physics, Imperial College, \\
Prince Consort Rd., London, SW7 2AZ, U.K.\\}

\vskip 0.2 cm

\end{center}

\vskip 0.5 cm

\begin{abstract}
\noindent  

We consider $\mathcal{N}=2$ conformal supergravity in $D=4$, which provides a powerful off-shell formalism to construct
higher derivative actions of $\mathcal{N}=2$ Poincar\'e supergravity in $D=4$ after gauge-fixing. 
We show that  chiral multiplets are associated with a canonical set of equivariantly closed forms
that can be used to compute various physical observables for supersymmetric solutions, 
including the action, using localization and without solving any equations of motion.
We derive explicit formulae for the contributions from nuts and bolts. As an application, we use the bolt formula together with
a proposed all-derivative prepotential to reproduce
power-law terms in the large $N$ expansion of the ABJM
partition function on smooth Seifert manifolds. 
\end{abstract}

\end{titlepage}

\tableofcontents
\newpage

\section{Introduction}

Supersymmetric solutions of supergravity theories continue to play a key role in our understanding of string theory, as well as quantum field theory via the AdS/CFT correspondence. 
Starting with \cite{BenettiGenolini:2023kxp}, a framework based on equivariant localization has been developed for computing certain supersymmetric observables for such solutions. This approach avoids the need to explicitly solve the underlying differential equations, but instead requires
inputting some global topological data together with the assumption that the supersymmetric solution exists. This allows one to compute a variety of key observables, including black hole entropies, central charges of dual SCFTs and on-shell actions, and  including situations where explicit solutions are unlikely ever to be constructed in closed form.

The framework of \cite{BenettiGenolini:2023kxp} was initially developed for Poincar\'e supergravity theories with two derivatives, where the resulting equivariant structure appears to be universal \cite{BenettiGenolini:2023kxp,BenettiGenolini:2023yfe,BenettiGenolini:2023ndb,BenettiGenolini:2024kyy,Suh:2024asy,Couzens:2024vbn,BenettiGenolini:2024xeo,Cassani:2024kjn,BenettiGenolini:2024hyd,BenettiGenolini:2024lbj,Colombo:2025ihp,Gautason:2025per,Couzens:2025ghx,Cassani:2025iix,BenettiGenolini:2025icr,Couzens:2025nxw,Colombo:2025yqy,Park:2025fon,Couzens:2026qne,Sparks:2026taw,BenettiGenolini:2026hmz,Cassani:2026teb,Couzens:2026xmi,Gregory:2026qna,Barbagallo:2026xop,Gaar:2026gmo,Gregory:2026yiq,Chae:2026klj, BenettiGenolini:2026ojt}. \footnote{Other approaches to equivariant localization in supergravity, based on equivariant volumes \cite{Martelli:2023oqk,Colombo:2023fhu,Cassia:2025jkr} and gravitational building blocks \cite{Hristov:2021qsw, Hristov:2024cgj}, have also been explored.}
In this setting, any supersymmetric solution, which by definition solves both the equations of motion and a set of Killing spinor equations, admits a Killing vector field $\xi$, which can be constructed as a bilinear of the Killing spinor. Furthermore, other spinor bilinears, combined with the supergravity fields, give rise to a collection of polyforms that are equivariantly closed with respect to the differential operator $\dd_\xi \equiv \dd - \xi \hook \mskip2mu$. The integrals of these polyforms compute supersymmetric observables and, being equivariantly closed, can be evaluated using the Berline--Vergne--Atiyah--Bott (BVAB) fixed point theorem \cite{BV:1982,Atiyah:1984px}. 
As a result, these observables reduce to contributions determined by data on the fixed point set, where $\xi=0$, together with possible boundary contributions. The fixed point set may contain both isolated points and higher-dimensional components.

One important application is the computation of the on-shell action for supersymmetric Euclidean solutions with asymptotically hyperbolic boundaries. 
Via the AdS/CFT correspondence, the on-shell action can be identified with minus the logarithm of the partition function of the dual superconformal field theory defined on the boundary. This has been studied in detail for the case of $\mathcal{N}=2$ gauged supergravity
in $D=4$ \cite{BenettiGenolini:2023kxp,BenettiGenolini:2024xeo,BenettiGenolini:2024hyd,BenettiGenolini:2024lbj}, where two additional noteworthy features arise. Firstly, 
the evaluation of the on-shell action entails several boundary contributions which, remarkably, cancel in combination, leaving only the fixed point contributions.
Secondly, the equivariantly closed forms allow one to obtain  ``gluing rules" and ``UV/IR relations" which allow one to express the fixed point data in the bulk of the solution purely in terms of boundary data directly associated with the dual SCFT.

The extension to higher derivative theories in four dimensions was introduced in \cite{BenettiGenolini:2026qdm}, using conformal supergravity \cite{Kaku:1977pa,Kaku:1977rk,Kaku:1978ea,Das:1978nr,Kaku:1978nz,Townsend:1979ki}, and applied to five-dimensional black holes through reduction to four dimensions in \cite{Gaar:2026nqq}.
Recall that
Poincar\'e supergravity can be constructed by gauging the Poincar\'e supergroup and supplementing it with suitable constraints
\cite{Chamseddine:1976bf}.
An alternative approach, in dimensions $D\le 6$,
 is to start with a theory of conformal supergravity\footnote{``Conformal supergravity'' is sometimes used in a more restrictive sense to denote the specific supersymmetric and Weyl-invariant theory whose leading bosonic term is the square of the Weyl tensor. Here, instead, it refers to any theory 
of supergravity obtained by gauging the  superconformal group, with the Weyl-invariant theory arising as a very special case.\label{footnote:Defn_ConformalSUGRA}} 
by gauging the superconformal group \cite{Kaku:1978ea,Das:1978nr}.
One then recovers Poincar\'e supergravity by including compensating multiplets for the extra conformal symmetries, gauge-fixing these symmetries and eliminating the auxiliary fields.

Conformal supergravity provides an off-shell multiplet calculus with important technical advantages. In particular, it allows the construction of supermultiplets
independently of the dynamics of a specific model, as well as
the systematic construction of composite multiplets via a
superconformal calculus. 
At the level of two derivatives, this already facilitates the construction of  theories of supergravity coupled to matter and, moreover, illuminates the various geometric structures that
arise after gauge-fixing to Poincar\'e supergravity. 
It also greatly facilitates the construction of theories of supergravity with an arbitrary number of spacetime derivatives; such theories
have important physical applications including studying the behaviour of black holes beyond the strict thermodynamic limit and precision
holography at sub-leading orders in the large $N$ expansion.

Expanding on \cite{BenettiGenolini:2026qdm}, we give a systematic treatment of equivariant localization in $\mathcal{N}=2$, $D=4$ conformal supergravity \cite{deWit:1979dzm, Bergshoeff:1980is}. The basic supermultiplet is the Weyl multiplet and we also consider chiral, vector,
hyper and tensor multiplets.
Of particular importance is the fact that the Weyl and vector multiplets can be both viewed 
as (constrained) chiral multiplets. 
Utilizing off-shell supersymmetry, we define \textit{supersymmetric configurations} to be configurations of the 
bosonic fields for which the supersymmetry transformations vanish. Such configurations admit a conformal Killing vector $\xi$
which can be constructed as a spinor bilinear
\cite{Klare:2013dka}.  
We construct canonical equivariantly closed polyforms whose top components are the Lagrangian four-forms for chiral multiplets. Composite chiral multiplets then give a common construction for a broad class of higher derivative actions, without imposing any equations of motion. 
We also construct equivariant extensions of the $SU(2)$ and
$SO(1,1)$ R-symmetry curvatures of the Weyl multiplet, with
moment maps determined by bilinears involving the $Q$- and
$S$-supersymmetry parameters. These describe the lift of the
conformal Killing vector to the R-symmetry bundles.

The equivariant construction applies with $\xi$ conformal Killing.
Assuming that $\xi$ generates a one-parameter subgroup of a compact torus,
we obtain explicit expressions for the contributions from isolated fixed
points (nuts) and fixed surfaces (bolts). Equivariant completions of vector multiplet field strengths similarly determine the fixed point contributions to flux integrals. A Lorentzian superspace origin for these polyforms, as components of closed superforms evaluated on supersymmetric backgrounds, was identified in \cite{Galli:2026lsl}. 
In the context of supersymmetric configurations which asymptotically approach hyperbolic boundaries, we show that the ``gluing rules" and ``UV/IR relations"
for Poincar\'e supergravity mentioned above, all have natural generalizations to conformal supergravity.

At two derivatives, we recover gauged Poincar\'e supergravity after gauge-fixing and eliminating the auxiliary and compensating fields. On supersymmetric solutions, the equivariant polyforms obtained from conformal supergravity differ from those of \cite{BenettiGenolini:2024lbj} by an explicit equivariantly exact term. This includes the total derivative relating the Lagrangian four-forms and implies equality of their fixed point contributions. Using the boundary cancellation established in \cite{BenettiGenolini:2024lbj}, these fixed point contributions reproduce the full holographically renormalized gravitational free energy of the supersymmetric asymptotically hyperbolic solutions considered there.
We conjecture that the fixed point contributions also reproduce the full gravitational free energy in higher derivative theories, although the required cancellation of boundary contributions including holographic renormalization remains to be established.

We illustrate our results with two applications to holography
beyond leading order in the large $N$ expansion. First, we consider
the off-shell supersymmetric $\Omega\mathbb H^4$ configurations
discussed in~\cite{Hristov:2022plc}. There, the higher derivative
off-shell action was computed by direct evaluation, using a specific
boundary prescription. We recover the same result, to all orders
in the prepotential considered there, simply by applying our
localization formula at the single nut.  
For the second application, we use the proposed all-derivative
prepotential for the gravitational dual of ABJM theory, 
conjectured in \cite{Hristov:2022lcw} and subsequently derived
at the level of its localized nut contribution directly from
M-theory in \cite{BenettiGenolini:2026cyc}.
We evaluate the contributions from our new
bolt formula and compare the resulting power-law terms in the
large $N$ expansion with field theory results on smooth Seifert
manifolds~\cite{Hong:2024uns}.

In general, the explicit construction of a theory of $\mathcal{N}=2$, $D=4$ Poincar\'e supergravity with higher derivatives is involved. Solving the equations of motion then adds an additional level of complexity. However, there are some
instances where progress has been made, including maximally supersymmetric solutions of ungauged supergravity. In particular,
$AdS_2\times S^2$ solutions, arising as the near-horizon limit of asymptotically flat black holes, have been studied
in \cite{LopesCardoso:1998tkj} and higher derivative corrections to the black hole entropy have been computed. Similarly, the action for the $\Omega\R^4$ background
was calculated in \cite{Hristov:2022plc}. 
Another setting is theories with four derivatives, where the Einstein--Hilbert term is supplemented with a Weyl-squared and Gauss--Bonnet term. In this setting supersymmetric solutions of the two-derivative theory are automatically supersymmetric solutions of the four-derivative theory and this allows one to compute the on-shell action for these solutions \cite{Bobev:2020egg,Bobev:2021oku,Genolini:2021urf}
(see also \cite{Charles:2016wjs}).
However, these examples are the exception and finding explicit supersymmetric solutions and then extracting physical properties quickly
becomes intractable. 
The equivariant calculus instead determines fixed point contributions directly from supersymmetry and the couplings of the theory, without constructing the solutions explicitly. A recent application to asymptotically flat Euclidean black hole saddles derives the OSV relation from the higher derivative saddle action, to all orders in the topological string coupling at leading semi-classical order \cite{Bobev:2026ije}.

The plan of the rest of the paper is as follows.
In section \ref{confsugra} we summarize some key aspects of $\mathcal{N}=2$, $D=4$ Euclidean conformal supergravity 
and construct equivariantly closed forms. In section \ref{locaction} we explain how the action and flux integrals
for supersymmetric configurations can be computed using equivariant localization. For a very general class of
the theories we also show how the fixed point expressions can be made even more explicit.
In section \ref{poincsec} we explain how the equivariantly closed forms for Poincar\'e supergravity at the two-derivative level 
\cite{BenettiGenolini:2024xeo,BenettiGenolini:2024lbj}
can be obtained from those in conformal supergravity after using a hypermultiplet compensator and 
gauge-fixing. In section \ref{sec:tensor} we discuss tensor multiplets, which in contrast to the hypermultiplet realise supersymmetry off-shell, and we construct additional equivariantly closed forms. We also explain how the Fayet--Iliopoulos parameters enter the equivariant structure, through the R-symmetry moment map and the obstruction to equivariant completions of the dual field strengths. 
In section \ref{sec:examples} we discuss the $\Omega\mathbb{H}^4$ background and the ABJM bolt contributions, including the comparison with field theory on smooth Seifert manifolds.
We conclude with some discussion in section \ref{sec:discusssion}. 

Appendices~\ref{app:convids}--\ref{app:bolts} collect our conventions,
derive the bilinear relations and equivariant forms, and give details of
the bolt contributions. In appendix~\ref{app:Euler} we review the construction of equivariant
characteristic classes and give a proof of the Lefschetz fixed point formula
for the Euler characteristic on manifolds with boundary using relative
equivariant localization.

\section{Conformal supergravity}\label{confsugra}

We will study $\mathcal{N}=2$ conformal supergravity in $D=4$ \cite{deWit:1979dzm, Bergshoeff:1980is} (reviews can be found in \cite{Mohaupt:2000mj,Lauria:2020rhc,fvpbook}).
We will focus on Euclidean supergravity, which was first constructed in \cite{deWit:2017cle}; our conventions, and the differences from \cite{deWit:2017cle}, are reviewed in appendix~\ref{app:convids}.
In section~\ref{poincsec} we also compare with the conventions of \cite{BenettiGenolini:2024xeo,BenettiGenolini:2024lbj}.

Before starting, we make some general remarks about Euclidean supergravity. One approach \cite{Freedman:2013oja} is to start with the Lorentzian theory, 
 and then double the degrees of freedom when passing to Euclidean signature, 
considering a complex metric, gauge fields, scalar fields, etc. In particular 
a complex scalar field and its Lorentzian complex conjugate become 
independent fields in the Euclidean theory. Spinor fields 
and their Lorentzian charge conjugates correspondingly become independent fields once 
Euclideanized. 
 Such a complex Euclidean theory may then admit one or more ``real sections'', where 
an appropriate reality condition is imposed on the Euclidean fields. 
This is discussed in some detail for $D=4$ gauged supergravity coupled to vector multiplets 
in \cite{BenettiGenolini:2024lbj}. Instead the Euclidean  $\mathcal{N}=2$, $D=4$
conformal supergravity constructed  in \cite{deWit:2017cle} was obtained 
from a timelike reduction of $D=5$ Lorentzian conformal supergravity. 
This results in the particular real Euclidean theory studied in this paper. 
As far as we are aware, the first approach has not been carried out for 
conformal supergravity. 

\subsection{Multiplets}\label{sec:multiplets}

Conformal supergravity is obtained by gauging the superconformal group $SU^*(4|2)$
whose bosonic group consists of the product of the Euclidean conformal group, $SO(5,1)$,
with the R-symmetry 
group $SU(2)\times SO(1,1)$.\footnote{
For reference, we also record different notations and isomorphisms: $SU^*(2n) \equiv SL(n,\mathbb{H})$, $Spin(5,1) \cong SL(2,\mathbb{H}) = SU^*(4)$, $SO(1,1) \cong \R^*$.} The Weyl multiplet 
includes the associated gauge fields combined with a number of auxiliary fields that are required for the off-shell closure of the superconformal algebra. More precisely, the bosonic and fermionic fields are given by:
\begin{align}
\label{eq:Weyl_Multiplet}
\text{Weyl:}\qquad \{e_\mu^a, b_\mu, \mathcal{V}_{\mu j}^i, A_\mu,\omega_\mu^{ab}, f_\mu{}^a, T_{ab}, D\}\,,\qquad \{\psi_\mu^i, \phi_\mu^i,\chi^i\}\,,
\end{align}
with $\mu,\nu =1,\dots,4$, $a,b=1,\dots, 4$ 
being spacetime and frame indices  and $i,j=1,2$ being $SU(2)$ R-symmetry indices.
The multiplet contains gauge fields associated with general coordinate transformations, $e_\mu^a$, dilatations, $b_\mu$, 
$SU(2)$ and $SO(1,1)$ symmetry, $\mathcal{V}_{\mu j}^i$ and $A_\mu$, and $Q$-supersymmetry, $\psi_\mu^i$. 
The remaining gauge fields are associated with Lorentz transformations, $\omega_\mu^{ab}$, 
special conformal transformations, $f_\mu{}^a$, and $S$-supersymmetry transformations, $\phi_\mu^i$, and all are composite fields which are determined in terms of the other fields by conventional constraints (see (2.3), (3.8) of \cite{deWit:2017cle}). Note that $\omega_\mu^{ab}$ is not yet the spin connection, 
since it contains terms proportional to $b_\mu$ and $\psi_\mu^i$; however, after gauge fixing 
$b_\mu=0$, it is the spin connection for bosonic backgrounds. Our $\omega_\mu^{ab}$ is minus that of \cite{deWit:2017cle}, so that after gauge fixing it is the standard spin connection (see appendix~\ref{app:randomstuff}). We record that at the bosonic level 
\begin{align}\label{effexpression}
	f_\mu{}^a &= - \frac{1}{2} R_\mu{}^{a} - \frac{1}{4} \Big( D - \frac{1}{3}R \Big) \e_\mu^a - \frac{1}{4} \varepsilon_{cd\mu}{}^{a} R(A)^{cd} - \frac{1}{32}T^-_{\mu b}T^{+ba} \, ,
\end{align}
with $R(A)=\dd A$, and $R_{\mu\nu}$ and $R$ the Ricci tensor and scalar for $\omega_\mu^{ab}$, $e^a_\mu$, with the curvature conventions of appendix~\ref{app:randomstuff}, in which the round sphere has positive curvature.
In addition, there are three auxiliary fields: a real scalar $D$, a real anti-symmetric tensor $T_{ab}$
and the fermion $\chi^i$. The bosonic fields are all real, with the exception of $\mathcal{V}_{\mu j}^i$ which is anti-Hermitian and traceless. All fields in the multiplet
have definite Weyl weights, $w$, and $SO(1,1)$ weights $c$,  which are given in table 2 of \cite{deWit:2017cle}. In \eqref{effexpression} we have denoted the self-dual and anti-self-dual projections of the two-form $T_{ab}$ by
\begin{align}
	T^\pm_{ab} \equiv \frac{1}{2}\Big(T_{ab} \pm \frac{1}{2!}\varepsilon_{abcd}T^{cd}\Big)\, ,
\end{align}
so that $T_{ab}=T_{ab}^++T_{ab}^-$. We will use the same notation for two-forms that appear in other multiplets.
 
All fermions in the multiplet are symplectic Majorana spinors\footnote{We allow non-spin manifolds with a combined spin and gauge structure compatible with all multiplets ($\mathrm{Spin}^c$ in the $U(1)_R$-gauged Poincar\'e theory).}; our spinor conventions
are summarized in appendix \ref{app:convids}.
In particular, in Euclidean signature the gamma matrices are 
Hermitian $\gammas_\mu^\dagger=\gammas_\mu$, with $\gammas_5\equiv \gammas_{1234}$ and $\gammas_5^2=1$. 
The $Q$- and $S$-supersymmetry variations are parametrized by symplectic Majorana spinors $\epsilon^i$ and $\eta^i$, respectively, which can be decomposed into chiral and anti-chiral components $\epsilon^i_\pm $ and $\eta^i_\pm$, where
\begin{align}\label{chiralprojection}
\epsilon^i_\pm \equiv \frac{1}{2}(1 \pm \gammas_5)\epsilon^i\, .
\end{align} 
The spinors $\epsilon^i$ and $\eta^i$ are charged under dilatations, and the $SU(2)$ and $SO(1,1)$ R-symmetries. The covariant derivatives of these spinors are given by
\begin{align}	\label{cDsusySpinors}
	\cD_\mu \epsilon^i_\pm& = \nabla_\mu\epsilon^i_\pm + \frac{1}{2}b_\mu\epsilon^i_\pm\pm \frac12A_\mu\epsilon^i_\pm+\frac12\cV_{\mu j}^i \epsilon^j_\pm\,,\nn\\
	\cD_\mu \eta^i_\pm& = \nabla_\mu\eta^i_\pm - \frac{1}{2}b_\mu\eta^i_\pm\mp \frac12A_\mu\eta^i_\pm+\frac12\cV_{\mu j}^i \eta^j_\pm\,,
\end{align}
where $\nabla_\mu\epsilon^i= (\partial_\mu{}+\frac{1}{4}\omega_\mu^{ab}\gammas_{ab})\epsilon^i$. More generally, we denote the covariant derivative with respect to Lorentz transformations, dilatations and $SU(2)$ and $SO(1,1)$ R-symmetry transformations by $\cD_\mu$.
For a bosonic configuration, the supersymmetry transformations of the independent fermions in the Weyl multiplet are given by 
\begin{align}\label{susyweylmult}
	\delta\psi_{\mu\pm}^i&=2\cD_\mu\epsilon^i_\pm+\frac{\ii}{16}T^\mp_{ab}\gammas^{ab}\gammas_\mu\epsilon^i_\mp-\ii\gammas_\mu\eta^i_\mp\,,\nn  \\
	\delta \chi^i_\pm &=\frac{\ii}{24}\gammas^{ab}\slashed{D}T^\mp_{ab}\epsilon^i_\mp+\frac{1}{6}{{R(\mathcal{V})^\mp_{ab}}^{i}}_j \gammas^{ab}\epsilon^j_\pm \mp\frac{1}{3}R(A)^\mp_{ab}\gammas^{ab}\epsilon^i_\pm+D\epsilon^i_\pm
	+\frac{1}{24}T^\mp_{ab}\gammas^{ab}\eta^i_\pm\,,
\end{align}
where $D_\mu T_{ab}^\mp$ is the full superconformal covariant derivative given in 
\eqref{connectiondefs}
and the curvatures $R(\mathcal{V})$, $R(A)$ can be found in \eqref{curvatures}. 
As usual, a slash denotes contraction with gamma matrices, so 
$\slashed{D}T^\mp_{ab}\equiv\gammas^\mu D_\mu T^\mp_{ab}$.
Furthermore, the supersymmetry transformation of the composite fermion in the Weyl multiplet is given by
\begin{align}	\label{susyweylcomp}
	\delta\phi^i_{\mu\pm} = &\,2\cD_\mu\eta^i_\pm + 2\ii f_{\mu}{}^a \gamma_a \epsilon^i_\mp + \frac{1}{16}\slashed{D}T_{ab}^\pm \gamma^{ab}\gamma_\mu \epsilon^i_\pm \nn\\
	&-\frac{\ii}{4}R(\cV)^\mp_{ab}{}^i{}_j\gamma^{ab}\gamma_\mu\epsilon^j_\mp - \frac{\ii}{2}(*R(A))_{ab}\gamma^{ab}\gamma_\mu\epsilon^i_\mp\,,\end{align}
where $*$ denotes the Hodge dual.

We next consider chiral/anti-chiral multiplets $\Phi_\pm$, with the $\pm$ label correlated with the chirality of the spinor fields in the multiplet (thus justifying the name).
In fact for brevity, and where there can be little confusion, we will often refer to both $\Phi_\pm$
as ``chiral multiplets.''
The bosonic and fermionic fields in these multiplets are given by
\begin{align}\label{chiralcomponents}
\text{Chiral $\Phi_\pm$:}\qquad \{A_\pm,B^{ij}_\pm,F^{\mp}_{ab},C_\pm  \}\,,\qquad
\{\Psi_\pm^i,\Lambda^i_\pm\}\,,
\end{align}
where $A_\pm$, $C_\pm$ are real scalars,
$F^\mp_{ab}$ are real anti-self-dual/self-dual two-forms, and
$B^{ij}_\pm=B^{(ij)}_\pm$ satisfy the pseudo-reality condition $(B^{ij})^*=B_{ij}\equiv \varepsilon_{ik}\varepsilon_{jl} B^{kl}$.
The fermions are  chiral symplectic Majorana spinors.
For a bosonic configuration, the supersymmetry transformations of the fermions in a chiral multiplet with Weyl weight $w$ are
given by
\begin{align}\label{chiralsusytfs}
	\delta \Psi_\pm^i =& -2\ii \slashed{D}A_\pm \epsilon^i_\mp - \frac{1}{2}F^\mp_{ab}\gammas^{ab}\epsilon^i_\pm 
	+\varepsilon_{kj}B^{ik}_\pm\epsilon^j_\pm + 2w A_\pm \eta^i_\pm\,, \nn\\
	\delta\Lambda^{i}_{\pm}
	=& \frac12\,\ii \gammas^{ab} \slashed{D} F^{\mp}_{ab} \epsilon^{i}_{\mp}
	+ \ii\slashed{D} B^{ij}_{\pm} \varepsilon_{jk} \epsilon^{k}_{\mp}
	+ C_{\pm} \epsilon^{i}_{\pm}+ \frac18 \ii \big( \slashed{D} A_{\pm} T^{\pm}_{ab} + w A_{\pm} \slashed{D} T^{\pm}_{ab} \big)
	\gammas^{ab} \epsilon^{i}_{\mp} \nonumber \\
	& - (1+w)\varepsilon_{jk} B^{ij}_{\pm}  \eta^{k}_{\pm}
	+ \frac12 (1-w) \gammas^{ab} F^{\mp}_{ab} \eta^{i}_{\pm}\,.
\end{align}
Here, in particular,
$  D_\mu A_\pm = (\partial_\mu -w\, b_\mu \pm w \,A_\mu ) A_\pm $, 
with the other covariant derivatives given in \eqref{connectiondefs}.  
Supersymmetric invariant actions can be constructed from
chiral and anti-chiral multiplets $\Phi_\pm$ with weight $w=2$,  with the bosonic part given by 
\begin{align}\label{genactform}
I_\pm = \int \mathcal{L}_\pm\vol_4 = \int \frac{1}{2}\Big[C_\pm +\frac{1}{16}A_\pm (T^\pm)^2\Big]\vol_4\,,
\end{align}
where recall $T^\pm_{ab}$ arises from the Weyl multiplet, $(T^\pm)^2\equiv T^\pm_{ab}T^{\pm ab}$, and $\vol_4$ denotes the usual Riemannian volume form 
$\vol_4=\sqrt{\det g}\mskip2mu\diff x^1\wedge \diff x^2\wedge \diff x^3\wedge \diff x^4$.
The scalar Lagrangians $\mathcal{L}_\pm $ have conformal weight 4 and the four-forms $\mathcal{L}_\pm\vol_4$ have weight zero.

The multiplets of primary interest in this paper, including the Weyl multiplet, can all be built from chiral multiplets.
We first recall that the product of two chiral multiplets of weights $w_1$ and $w_2$ yields
a chiral multiplet of weight $w_1+w_2$ \cite{deWit:2017cle}. 
In particular, real homogeneous functions $\mathcal{G}^\pm(\Phi_\pm)$ of several chiral
multiplets $\Phi^\Lambda_\pm = \{A_\pm^\Lambda,B^{ij\Lambda}_\pm,F^{\mp \, \Lambda}_{ab},C_\pm^\Lambda \}$ define chiral multiplets, with 
bosonic components given by\footnote{\label{footone}
Consistency with the Euclidean supersymmetry transformations requires
reversing the sign of the $Bb$ term in (4.5) of
\cite{deWit:2017cle}. The corrected sign is opposite to that in the
Minkowski product rule (C.1) of \cite{deWit:2010za}.
The corresponding $B^\Lambda B^\Sigma$ term in $C_\pm$ in (4.6)
of \cite{deWit:2017cle} must also change sign, giving agreement
with (2.3) of \cite{Bobev:2021oku}.}
\begin{align}
  \label{eq:chiralfunction}
  A_\pm\vert_{\mathcal{G}^\pm} =&\; \mathcal{G}^\pm(A_\pm) \, ,
  \nonumber \\[1mm]
  B^{ij}_\pm\vert_{\mathcal{G}^\pm} =&\;
  \mathcal{G}^\pm_\Lambda\,B^{ij\Lambda}_\pm
  \, , \nonumber \\[1mm] 
  F_{ab}^\mp\vert_{\mathcal{G}^\pm} =&\; \mathcal{G}^\pm_\Lambda\,
  F_{ab}^{\mp\,\Lambda} 
  \, , \nonumber \\[1mm] 
  C_\pm\vert_{\mathcal{G}^\pm} =&\; \mathcal{G}^\pm_\Lambda\,
  C_\pm^\Lambda +
  \frac14\,\mathcal{G}^\pm_{\Lambda\Sigma}\,\big[\varepsilon_{ik}\varepsilon_{jl}
  \,B^{ij\Lambda}_\pm \, B^{kl \Sigma}_\pm -
  2\,F_{ab}^{\mp\,\Lambda} F^{\mp ab \Sigma} \big]\,,
  \end{align}
where $\mathcal{G}^\pm_\Lambda$ denotes the derivative
of $\mathcal{G}^\pm$ with respect to $\Phi^\Lambda_\pm$ and
$\mathcal{G}^\pm_{\Lambda\Sigma}$ denotes a second derivative.

The Weyl multiplet is the sum of a chiral anti-self-dual tensor and an anti-chiral self-dual tensor multiplet,
each with Weyl weight $w=1$. We can construct scalar chiral and anti-chiral  multiplets of weight
$w=2$ by considering the square of these Weyl multiplets. We shall refer to these Weyl-squared
chiral and anti-chiral scalar multiplets as $\mathbb{W}^2_\pm$. The components of $\mathbb{W}^2_\pm$ are given in
(4.7) of \cite{deWit:2017cle}, and in particular we have the bosonic expressions 
\begin{align}\label{weylsqchiraldecomp}
A_\pm|_{\mathbb{W}^2_\pm}&=T^\mp_{ab}T^{\mp ab}\,,\nn\\
B^{ij}_\pm \rvert_{\mathbb{W}^2_\pm} &= 16 \, T^{\mp \, ab} \varepsilon^{k(i}R(\cV)_{ab}{}^{j)}{}_k \, , \nn\\
F_{ab}^\mp \rvert_{\mathbb{W}^2_\pm} &= - 16 \, \cR(M)^{cd\mp}{}_{ab}T_{cd}^{\mp} \, , \nn\\
C_\pm|_{\mathbb{W}^2_\pm}&=-64\mathcal{R}(M)^{cd\mp}{}_{ab}\mathcal{R}(M)_{cd}{}^{\mp ab}
-32R(\mathcal{V})^{\mp abi}{}_jR(\mathcal{V})_{ab}^{\mp j}{}_i 
+16T^{\mp ab}D_aD^c T_{cb}^\pm\,,\nn\\
&=64\mskip2mu\Big[- C^\mp_{abcd}C^{\mp abcd}-2 R(A)_{ab}^\mp R(A)^{\mp ab}- 3 D^2 - \frac{1}{2} R(\mathcal{V})^\mp_{ab}{}^i{}_jR(\mathcal{V})^{\mp ab}{}^j{}_i \nonumber\\
	& \qquad \quad+ \frac{1}{4}(T^\mp)^{ab}D_aD^c(T^\pm)_{cb} \Big]\, ,
\end{align}
with the curvatures given in \eqref{curvatures}, \eqref{modcurvatures}.
The corresponding Lagrangians $\mathcal{L}_\pm$ in \eqref{genactform}, which we denote by
$\mathcal{L}_{\mathbb{W}^2_\pm}$, are explicitly given in \eqref{WL}
and each give the action of $\mathcal{N}=2$ conformal supergravity (in the 
restrictive sense of footnote \ref{footnote:Defn_ConformalSUGRA}).
Note that $\mathcal{L}_{\mathbb{W}^2_+}-\mathcal{L}_{\mathbb{W}^2_-}$
is a topological density plus a total derivative as given in \eqref{WLdiff}. 

Next, the bosonic and fermionic components of a single vector multiplet are given by
\begin{align}\label{vectorcomponents}
\text{Vector $\mathbb{V}$:}\qquad \{X_\pm, W_\mu, Y^{ij}   \}\,,\qquad
\{\mskip2mu \Omega^i_{\pm}\}\,,
\end{align}
where $X_\pm$ are real scalars with conformal weight $w=1$,
$W_\mu$ is a real gauge field and 
$Y^{ij}=Y^{(ij)}$ satisfies a pseudo-reality condition
$(Y^{ij})^*=Y_{ij}\equiv \varepsilon_{ik}\varepsilon_{jl} Y^{kl}$.
If we have multiple vector multiplets we will append an index $I$.
We
focus on the case of Abelian multiplets for simplicity and will write the field strength as $F(W)\equiv \dd W$.
For a bosonic configuration, the supersymmetry variation of the fermion in the vector multiplet is given 
by\footnote{\label{foottwo} The sign of the $Y$ term is opposite to (5.1) of \cite{deWit:2017cle}
and in agreement with (E.1) of \cite{Bobev:2021oku}. With the hypermultiplet Lagrangian \eqref{eq:Compensating_cLH}, which agrees with (5.12) of \cite{deWit:2017cle} and with (2.8) of \cite{Bobev:2021oku}, consistency requires this sign (see appendix~\ref{app:hypervanishing}). The signs in footnote~\ref{footthree} and in \eqref{LBF} follow from the same change.}
\begin{equation}\label{vmsusytransf}	
		\delta \Omega_\pm^i = -2 \ii \slashed{D}X_\pm \epsilon^i_\mp - \frac{1}{2}
		\big({F}(W)^\mp_{ab}-\frac{1}{4}X_\mp T^\mp_{ab}\big)\gammas^{ab}\epsilon^i_\pm +\varepsilon_{kj} Y^{ik}\epsilon^j_\pm + 2 X_\pm \eta^i_\pm\,.
\end{equation}
A vector multiplet $\mathbb{V}$ is a constrained combination of a chiral and an anti-chiral multiplet each with Weyl weight $w=1$. 
Expressions for the associated chiral and anti-chiral scalar multiplet components are given in (5.13) of \cite{deWit:2017cle}. For the bosonic fields we find\footnote{\label{footthree}Correlated with footnote \ref{foottwo}, the sign of the right hand side of
$B^{ij}_\pm|_\mathbb{V}$ is opposite to that in (5.13) of \cite{deWit:2017cle} (but agrees with the Minkowski result (D.1) of \cite{deWit:2010za}).}
\begin{align}\label{vmultexpchirals}
A_\pm|_\mathbb{V}&=X_\pm\,,\nn\\
B^{ij}_\pm|_\mathbb{V}&=Y^{ij}\,,\nn\\
F_{ab}^{\mp}|_\mathbb{V}&={F}(W)^\mp_{ab}- \frac{1}{4} X_\mp T_{ab}^\mp\,,\nn\\
C_\pm|_\mathbb{V}&=2\, \square_c X_\mp + \frac{1}{4} \big( F(W)_{ab}^\pm - \frac{1}{4} X_\pm T_{ab}^\pm \big) T^{ab \pm} \, .
\end{align}
Note that if $D_\mu$ is the full superconformal derivative and
$\mathcal{D}_\mu$ is the covariant derivative with respect to Lorentz, dilatation, $SO(1,1)$ and $SU(2)$ transformations,
then if $\varphi$ is a scalar field with Weyl weight $w$,
at the bosonic level we have (using \eqref{effexpression})
\begin{equation}
\label{eq:SC_dAlembertian}
	\square_c\, \varphi\equiv {D}^\mu D_\mu \varphi  = \mathcal{D}^\mu D_\mu \varphi  {}- w \Big( \frac{1}{6} R + D \Big) \varphi \, .
\end{equation}
with $R=R(\omega,e)$.

We are also interested in the T-log multiplet \cite{Butter:2013lta}. To construct this multiplet, one starts with an anti-chiral or chiral
multiplet $\Phi'_\mp$ of weight $w'\ne 0$ in superspace. One then constructs the logarithm of this multiplet which, in contrast to $\Phi'_\mp$, now transforms
inhomogeneously under constant dilatations and chiral $SO(1,1)$ transformations. After applying 
four superspace derivatives one is led to a chiral or anti-chiral T-log multiplet of
weight $w=2$, denoted ${\mathbb T}_\pm$ (or ${\mathbb T}(\log \Phi'_\mp)$).
In Minkowski signature, the components of ${\mathbb T}_\pm$ are given in (4.4) of \cite{Butter:2013lta} and
are expressed in terms of the components of $\log \Phi'_\mp$ given in (2.11) of \cite{Butter:2013lta}.
Applying \eqref{eq:chiralfunction} to $\log\Phi'_\mp$ gives the bosonic lowest component of the Euclidean T-log multiplet in terms of the primed components of $\Phi'_\mp$:
\begin{equation}\label{tlogaexpressions}
        A_\pm|_{\mathbb{T}_\pm}=C_\mp|_{\log \Phi'_\mp}=\frac{C'_\mp}{A'_\mp}-\frac{1}{4(A'_\mp)^2}\Big[ \varepsilon_{ij}\varepsilon_{kl}B'{}^{ik}_{\mp}B'{}^{jl}_{\mp}-2F'{}^{\pm ab}F'{}^\pm_{ab} \Big]\,.
\end{equation}
An explicit expression for the bosonic part of the top component is given by  
\cite{Butter:2013lta, Bobev:2021oku}:\footnote{The $w'$-dependent part of this expression has the opposite
overall sign to (2.16) of \cite{Bobev:2021oku}, while
$(\mathcal{L}_{\mathbb{T}_+}+\mathcal{L}_{\mathbb{T}_-})/w'$
agrees, up to total derivatives, with their normalized Lagrangian
(2.18). The relative sign of $R(A)_{ab}R(A)^{ab}$ agrees with
(4.6) of \cite{Butter:2013lta} after continuing the Lorentzian
$U(1)$ connection to the Euclidean $SO(1,1)$ connection.}
\begin{align}
\label{eq:T-comp}
&C_\pm\big\vert_{\mathbb{T}_\pm} = w'\Bigl[-2\mskip1mu R_{ab}R^{ab} +\frac{2}{3}R^2 - 2 R(A)_{ab}R(A)^{ab} - 6\mskip1mu D^2 - \bigl(R(\mathcal{V})^\pm_{ab}{}^i{}_j\bigr)^2\nn \\
& \qquad\qquad + \frac{1}{2}\mskip1mu T^{ab\,\mp}D_a D^c T_{cb}{\!}^\pm + \frac{1}{512}\mskip1mu (T_{ab}^\mp)^2(T_{cd}^\pm)^2\mskip1mu \Bigr] - \frac1{16}\,(T_{ab}^\pm)^2 A_\pm\big\vert_{\mathbb{T}_\pm} + \mathcal{D}_a V_\pm^a \, ,
\end{align}
where $V_\pm^a$ are vectors built out of the components of the~$\log \Phi_\mp'$ multiplet, and are given
in (4.7) of \cite{Butter:2013lta}. These vectors have zero $SO(1,1)$ weight and are $SU(2)$ singlets, so in the K-gauge $b_\mu=0$ (see \eqref{Kgauge} below) we have
\begin{align}\label{caldeeisnabladee}
\mathcal{D}_a V_\pm^a= \nabla_a V_\pm^a\,,
\end{align}
and thus these terms will only contribute to a boundary term in the action \eqref{genactform}. The Lagrangians  $\mathcal{L}_{\mathbb{T}_\pm}$
are explicitly given in \eqref{TlogL} and, ignoring the boundary term, will be independent\footnote{In general this will not be the case for the more complicated Lagrangians involving the T-log multiplet that we consider in section
\ref{specactionssec}, due to the presence of $V^a_\pm$.} 
of the original chiral field $\Phi'_\mp$. 
Furthermore, when $\mathcal{L}_{\mathbb{T}_\pm}$ are combined with $\mathcal{L}_{\mathbb{W}^2_\pm}$ they provide a precise way to 
construct supersymmetric invariants involving the Euler density and the Pontryagin density; see \eqref{WTsum}, \eqref{WTdiff},
respectively.
 We also highlight that $\mathcal{L}_{\mathbb{T}_+}-\mathcal{L}_{\mathbb{T}_-}$
is, up to a boundary term, a topological density given in \eqref{TlogLdiff}.
Finally, we note that, in general, the construction of the T-log multiplet uses chiral fields $\Phi'_\mp$
of weight $w'$. However if we write $\Phi'_\mp= (\Phi''_\mp)^{w'/2}$ then $\Phi''_\mp$ has weight $w''=2$ and
$\log \Phi'_\mp= (w'/2) \log\Phi''_\mp$. Thus, up to a simple field redefinition, one can always work with chiral fields
with weight $w'=2$ to build a T-log multiplet. 

In order to obtain Poincar\'e supergravity we need to gauge fix. This can be achieved, for example, using
a vector multiplet plus a hypermultiplet ``compensator". The hypermultiplet is described in section 5.3 of \cite{deWit:2017cle}, and
also see (2.8) of \cite{Bobev:2021oku}. Since supersymmetry for the hypermultiplet is realized on-shell, we delay further
discussion of this multiplet here. We note that this gauge-fixing procedure includes choosing the ``K-gauge'':
\begin{align}\label{Kgauge}
\text{K-gauge:}\qquad b^\mu=0\,.
\end{align}
To simplify some formulae, we continue our analysis using this gauge.
An alternative approach to obtaining Poincar\'e supergravity uses a tensor multiplet as a compensator. In section
\ref{sec:tensor} we discuss tensor multiplets, which realise supersymmetry off-shell.

\subsection{Spinor bilinears}
\label{subsec:SpinorBilinears}
We now define various spinor bilinears and discuss some of their properties, with further details in appendix~\ref{app:eqclosedresults}.
We begin with scalar, one-form and two-form bilinears constructed
from the spinors $\epsilon^i_\pm$, which parametrize the $\mathcal{N}=2$
$Q$-supersymmetries. We take the spinors to be commuting and use
$\bar\epsilon_i\equiv (\epsilon^i)^\dagger$, with the chiral projections
$\epsilon^i_\pm$ defined in \eqref{chiralprojection}. We write
$\gamma_{(r)}\equiv \frac{1}{r!}\gamma_{\mu_1\cdots\mu_r}\diff
x^{\mu_1}\wedge \cdots\wedge \diff x^{\mu_r}$ and define
\begin{align}
S_\pm&\equiv \bar\epsilon_{i\pm}\epsilon^i_\pm \, , 
\qquad\qquad
\xi^\flat\equiv-\ii\bar\epsilon_i\gammas_{(1)}\gammas_5\epsilon^i= \pm 2\ii \bar\epsilon_{i\pm}\gammas_{(1)}\epsilon^i_\mp  \, , \nn\\
\mathcal{K}_{\pm i}{}^{ j}&\equiv \bar{\epsilon}_{i\pm}\gammas_{(1)}\epsilon^{j}_{\mp}\, , \qquad
\BilinearTwo_{\pm i}{}^{j}\equiv \bar{\epsilon}_{i\pm}\gammas_{(2)}\epsilon^{j}_{\pm}\, . \label{eq:QBilinears}
\end{align}
The scalars $S_\pm$ and the one-form $\xi^\flat$ are real, while
the one-form $\mathcal{K}_{\pm i}{}^j$ and the two-form $\BilinearTwo_{\pm i}{}^j$ are complex.
Observe that $\mathcal{K}_{\pm i}{}^{ i}=\mp\frac{\ii}{2}\xi^\flat$ and 
that the two-forms $\BilinearTwo_{\pm i}{}^{j}$ are anti-self-dual/self-dual, respectively:
\begin{equation}
\label{eq:Bilinears_WithIndices_Hodge}
	\BilinearTwo_{\pm i}{}^{j} = \left( \BilinearTwo_{\pm i}{}^{j}\right)^\mp \, ,
\end{equation}
with $\BilinearTwo_{\pm i}{}^{i}=0$. 

Using the supersymmetry transformations it can be shown that $\xi^\mu$ is a conformal Killing vector 
\cite{Klare:2013dka}.
Furthermore,
since 
\begin{align}\label{fptexgen}
\|\xi^\flat\|^2=4S_+S_-\,,
\end{align} the action of this conformal Killing vector has fixed points when either $S_+ =0$ or $S_-=0$.
From \eqref{eq:QBilinears}
we see that at such a fixed point, the spinor $\epsilon^i$ will be of fixed chirality $\epsilon^i_-$ or $\epsilon^i_+$,
respectively.

There are various further algebraic relations that will be useful later. We have
\begin{align}
\label{eq:Identity_cKs}
\mathcal{K}_{+i}{}^k\varepsilon_{jk}=\mathcal{K}_{-j}{}^k\varepsilon_{ik}\,,
\end{align}
and furthermore 
\begin{align}\label{symkomegaexpr}
	\mathcal{K}_{+ (i}^{\ \ \ k}\varepsilon_{j)k} = \mathcal{K}_{- (i}^{\ \ \ k}\varepsilon_{j)k} = \pm \frac{\ii}{2S_\pm} \varepsilon_{jk}\, \xi\hook \BilinearTwo_{\pm i}^{\ \ \ k} \, .
\end{align}
It  
follows that if $B^{ij}=B^{(ij)}$ is a symmetric tensor 
then 
\begin{align}\label{twooneidentity}
B^{ij}\mathcal{K}_{+ i}^{\ \ \ k}\varepsilon_{jk} = B^{ij}\mathcal{K}_{- i}^{\ \ \ k}\varepsilon_{jk} = \pm \frac{\ii}{2S_\pm} B^{ij}\varepsilon_{jk}\, \xi\hook \BilinearTwo_{\pm i}^{\ \ \ k}\, .
\end{align}
We also have 
\begin{align}\label{beesquaredfierz}
	\varepsilon_{jk}B^{ij} \varepsilon_{ln}B^{ml}(\BilinearTwo_{\mp i}{}^k)^{ab}(\BilinearTwo_{\mp m}{}^n)_{ab} &= 2 S_\mp^2 \varepsilon_{ik}\varepsilon_{jl}B^{ij} B^{kl}\,.
\end{align}

We next introduce mixed bilinears built from $\epsilon^i$
and the spinors $\eta^i$ that parametrize the $S$-supersymmetries.
The scalar and one-form bilinears that we will need are
\begin{align}
&\BilinearConf \equiv - \bar{\epsilon}_i\gamma_5\eta^i\,,\qquad
	\BilinearSO \equiv -\bar{\epsilon}_i\eta^i\,,\qquad
	\BilinearSU{i}{j}\equiv 4 \bar\epsilon_{j}\gamma_5\eta^i-2\delta^i{}_j\bar{\epsilon}_k\gamma_5\eta^k\,. \nn\\
&\BilinearOneMix_\pm \equiv \ii \bar\epsilon_{i\pm}\gamma_{(1)}\eta^i_\mp\,. \label{defMixedBilin}
\end{align}
Note that the scalars $\BilinearConf$ and $\BilinearSO$ are real, while $\BilinearSU{i}{j}$ is traceless and anti-hermitian.
The one-forms $\BilinearOneMix_\pm$ are real.
We have the useful identity
\begin{align}	\label{FierzMixOneForm}
	S_\pm \eta^i_\mp = -\ii \BilinearOneMix_\pm^\mu \gamma_\mu\epsilon^i_\pm\,.
\end{align}

Finally, we define the following one-form bilinear that is constructed from two $S$-supersymmetry spinors, 
\begin{align}\label{defEtaEtaOneForm}
\etet1 &\equiv -\ii\bar\eta_i\gamma_{(1)}\gamma_5\eta^i\,.
\end{align}
The one-form $\etet1$ is real.

\subsection{Supersymmetry and lifted conformal symmetries}
\label{sec:WeylEquivariant}
A bosonic configuration is \emph{supersymmetric} if the fermion supersymmetry
variations vanish for a non-trivial choice of supersymmetry parameters.
The variations for chiral and vector multiplets are given in
\eqref{chiralsusytfs} and \eqref{vmsusytransf}, respectively.
For the Weyl multiplet we use the variations
\eqref{susyweylmult}, together with the variation \eqref{susyweylcomp} of the
composite $S$-supersymmetry gauge field. The relations below follow from
these conditions without imposing equations of motion. Their derivations
are given in appendix~\ref{app:eqclosedresults}. The organizing data are
the vector $\xi$, constructed from two $Q$-supersymmetry spinors, and
the mixed bilinears $\BilinearConf$, $\BilinearSU{}{}$ and $\BilinearSO$.
They determine a conformal flow on spacetime and its lift to the
R-symmetry bundles.

In the gauge $b_\mu=0$ of \eqref{Kgauge}, the vector $\xi$ is conformal
Killing \cite{Klare:2013dka}, with conformal factor given by the mixed
bilinear $\BilinearConf$:
\begin{align}\label{eq:ConformalKillingXi}
\nabla_{(\mu}\xi_{\nu)}=\BilinearConf g_{\mu\nu}\,,\qquad
\BilinearConf=\frac14\nabla_\mu\xi^\mu\,.
\end{align}
Thus $\mathcal L_\xi g=2\BilinearConf g$. In particular, $\xi$ is Killing
precisely when $\BilinearConf=0$.

The mixed bilinears $\BilinearSU{}{}$ and $\BilinearSO$ provide moment maps
for the $SU(2)$ and $SO(1,1)$ R-symmetry curvatures:
\begin{align}\label{eq:WeylMomentMaps}
\cD\BilinearSU{}{}=\xi\hook R(\cV)\,,\qquad
\diff\BilinearSO=\xi\hook R(A)\,.
\end{align}
Here $\cD\BilinearSU{}{}=\diff\BilinearSU{}{}+
\frac12[\cV,\BilinearSU{}{}]$, following the connection normalization in
\eqref{cDsusySpinors}. Define the polyforms
\begin{align}
(\PsiSU)^i{}_j&=R(\cV)^i{}_j+\BilinearSU{i}{j}\,,\qquad
\PsiSO=R(A)+\BilinearSO\,,\label{eq:WeylEquivariantCurvatures}
\end{align}
By the Bianchi identities $\cD R(\cV)=0$ and $\diff R(A)=0$,
\eqref{eq:WeylMomentMaps} is equivalent to covariant equivariant closure
of $\PsiSU$ and ordinary equivariant closure of $\PsiSO$:
\begin{align}\label{eq:WeylEquivariantClosure}
(\cD-\xi\hook\mskip1mu)\PsiSU=0\,,\qquad
\diff_\xi\PsiSO=(\diff-\xi\hook\mskip1mu)\PsiSO=0\,.
\end{align}
Equivalently, the connections satisfy
\begin{align}\label{eq:ConnectionPreservingLift}
\mathcal L_\xi\cV=\cD\big(\BilinearSU{}{}+\xi\hook\cV\big)\,,\qquad
\mathcal L_\xi A=\diff\big(\BilinearSO+\xi\hook A\big)\,.
\end{align}
Combining the conformal flow with compensating R-symmetry
transformations thus gives a connection-preserving infinitesimal
lift to the R-symmetry bundles. The globally defined mixed bilinears
specify its vertical part relative to the connections, and the
polyforms~\eqref{eq:WeylEquivariantCurvatures} are its equivariant curvatures.
Invariant polynomials in $\PsiSU$ are ordinary equivariantly closed
forms. For example, $\diff_\xi\Tr(\PsiSU^2)=0$, and its four-form component
$\Tr[R(\cV)\wedge R(\cV)]$ is proportional to the second Chern form of the
$SU(2)$ R-symmetry bundle.

The lift of $\xi$ to the supersymmetry spinors includes compensating
dilatations and R-symmetry transformations, as well as the spinorial Lie
derivative \cite{Berline:1983zer,Kosmann:1971}. For the $Q$-supersymmetry
spinor, this gauge- and conformally compensated derivative is
\begin{align}\label{LxiEpsilonDef}
\bL_\xi\epsilon^i={}&\cD_\xi\epsilon^i+
\frac18(\diff\xi^\flat)_{ab}\gamma^{ab}\epsilon^i
-\frac12\BilinearConf\epsilon^i
+\frac12\BilinearSU{i}{j}\epsilon^j
+\frac12\BilinearSO\gamma_5\epsilon^i\,,
\end{align}
where $\cD_\xi=\xi^\mu\cD_\mu$. On a supersymmetric configuration,
\begin{align}\label{LxiEpsilonZero}
\bL_\xi\epsilon^i=0\,.
\end{align}
The $S$-supersymmetry spinor has opposite dilatation and $SO(1,1)$ weights,
so its compensated derivative is
\begin{align}\label{LxiEtaDef}
\bL_\xi\eta^i={}&\cD_\xi\eta^i+
\frac18(\diff\xi^\flat)_{ab}\gamma^{ab}\eta^i
+\frac12\BilinearConf\eta^i
+\frac12\BilinearSU{i}{j}\eta^j
-\frac12\BilinearSO\gamma_5\eta^i\,.
\end{align}
The corresponding supersymmetry identity is
\begin{align}\label{LxiEtaSusy}
\bL_\xi\eta^i=-\ii\gamma^\mu(\partial_\mu\BilinearConf)\epsilon^i\,.
\end{align}
Thus $\eta^i$ need not be invariant for a general conformal Killing vector.
It is invariant whenever $\BilinearConf$ is constant, and in particular when
$\xi$ is Killing (and $\lambda=0$).

The one-form $\etet1$, constructed from two $S$-supersymmetry spinors in
\eqref{defEtaEtaOneForm}, completes this picture in the special conformal
sector. The anti-commutator of two $S$-supersymmetries generates a special
conformal transformation \cite{deWit:2017cle}, and $\etet1$ is its
spinor-bilinear contribution. On a curved supersymmetric background it
appears together with the Weyl multiplet fields. In the gauge $b_\mu=0$,
its relation to the conformal factor takes the form
\begin{align}\label{eq:SpecialConformalBilinear}
\partial_\mu\BilinearConf-\xi^\nu f_{\nu\mu}
&=-\frac12\etet1_\mu+\frac34D\xi_\mu
-\frac18\Big[(S_++S_-)D^\nu(*T)_{\mu\nu}
 +(S_+-S_-)D^\nu T_{\mu\nu}\Big]\,.
\end{align}
Here $f_{\nu\mu}=f_\nu{}^a e_{\mu a}$ is the special conformal connection
given in \eqref{effexpression}.

The conformal flow, its connection-preserving R-symmetry lift, and the
spinor identities above are general consequences of supersymmetry.
We apply this structure to chiral and vector multiplets in
section~\ref{sec:eqclosedresults}, and study their restrictions to the
fixed point set in section~\ref{sec:FixedPointRestrictions}.

\subsection{Equivariant forms for chiral and vector multiplets}\label{sec:eqclosedresults}
We now present some general results for supersymmetric configurations for chiral multiplets, with the proofs 
outlined in appendix \ref{app:eqclosedresults}. Our first main result is that for arbitrary chiral or anti-chiral multiplets $\Phi_\pm$ with weight $w=2$ and components given in
\eqref{chiralcomponents}, we can construct
respective equivariantly closed forms
\begin{align}\label{eqclosedactone}
\Psi^\pm=\Psi^\pm_4+\Psi^\pm_2+\Psi^\pm_0\,,
\end{align}
with $\dd_\xi \Psi^\pm\equiv (\dd-\xi\hook\mskip1mu)\Psi^\pm=0$, where
\begin{align}\label{eqclosedactwo}
\Psi^\pm_4&\equiv  \frac{1}{2}\Big[C_\pm +\frac{1}{16}A_\pm (T^\pm)^2\Big]\vol_4 = 
\frac{1}{2}C_\pm \vol_4 \pm \frac{1}{16}A_\pm T^\pm\wedge T^\pm \, ,\nn\\
\Psi^\pm_2  &\equiv
2S_\mp\Big(F^\mp + \frac{1}{2} A_\pm T^\pm\Big)  -
  B^{ij}_\pm\varepsilon_{jk}\BilinearTwo_{\mp i}^{\ \ \ k}\, ,\nn\\
\Psi^\pm_0  &\equiv\pm 4A_\pm S_\mp^2\,.
\end{align}
In particular, the Lagrangian four-forms $\mathcal{L}_\pm\,\vol_4$ for chiral multiplets with weight $w=2$,
given in \eqref{genactform}, are the top-forms of equivariantly closed forms.

For a chiral multiplet of \emph{general} weight $w$ 
we can also write down
\begin{align}\label{eqclosedw}
\Psi_2^\pm & \equiv (2S_\mp)^{w-1}\Big(F^\mp + \frac{1}{4}w A_\pm T^\pm\Big) -  (2S_\mp)^{w-2}B^{ij}_\pm \varepsilon_{jk} \BilinearTwo_{\mp i}^{\ \ \ k}\, ,\nn\\
\Psi^\pm_0  &\equiv\pm A_\pm (2S_\mp)^w\,,
\end{align}
satisfying $\diff \Psi^\pm_0=\xi\hook \Psi^\pm_2$. We will make 
use of these forms later for chiral multiplets with $w=0$, $w=1$, where we will
not need to further equivariantly complete $\Psi^\pm_2$ to a four-form.

Next, for each vector multiplet, which can also be viewed 
as being built from chiral multiplets with weight $w=1$, we can construct additional equivariantly closed forms.
Specifically, suppose we have $n_v+1$ vector multiplets labelled
by $I=0,1,\dots, n_v$, then if we define
\begin{align}\label{fieldstrengthec}
	\Psi^I_{(F)}&\equiv F^I(W) +2(X_+^IS_--X_-^IS_+)\,,	
	\end{align}
where $F^I(W)=\dd W^I$, we have $\dd_\xi \Psi^I_{(F)}=0$. 
It is possible, locally, to define a supersymmetric gauge for
$W^I$ as follows. 
First choose a gauge with $\mathcal{L}_\xi W^I=0$, then the equivariant closure of
\eqref{fieldstrengthec} implies $\dd(\Psi^I_{(F)0}+\xi\hook W^I)=0$ and
hence $\Psi^I_{(F)0}+\xi\hook W^I$ is constant. A \emph{supersymmetric gauge for $W^I$} is one for which this constant vanishes: 
$\Psi^I_{(F)0}+\xi\hook W^I=0$. Note that a gauge field in such a gauge will not 
be well-defined at a fixed point, and
so we do not use this gauge in any of our localization procedures (this gauge will briefly appear in section \ref{sec:tensorequivariant}).

We also note the following equation, that holds for any chiral multiplet $\Phi'_\mp$ of weight $w'$:
\begin{align}\label{dxieqappendix}
	(\dd\xi^\flat)^\pm=\mp\frac{1}{2}S_\pm T^\pm\pm\frac{1}{w'A'_\mp}\Big[2S_\mp F'{}^\pm+
			B'{}^{ij}_\mp\varepsilon_{jk}\BilinearTwo_{\mp i}{}^k \mp2 ( DA'_\mp \wedge \xi^\flat )^\pm\Big]\,.
\end{align}

Although we shall not use it further in this paper, we note the observation that if we set 
the weight of the chiral multiplet $\Phi'_\pm$  to be $w'=2$ in the above, then 
in general (i.e. not necessarily at a fixed point), we have the following\footnote{In general, note that $F'{}^++F'{}^-\ne F(W)$. For example, in the case of vector multiplets see \eqref{vmultexpchirals}.}
 relationship between $*\mskip1mu\dd\xi^\flat$ and $\Psi^\pm_2|_{\Phi'_\pm}$
associated with these multiplets as in \eqref{eqclosedactwo}:  
\begin{align}
\label{eq:KomarCharge_GenericChiral}
	\Psi_2^\pm|_{\Phi'_\pm} &= -2 A'_\mp \left(*\mskip1mu\dd \xi^\flat \right)^\pm+2 S_\mp (F'{}^++F'{}^-) + \left( A'_\pm S_\mp - A'_\mp S_\pm \right) T^\pm \nn\\
	& \ \ \   \mp \left( B'{}_+^{ik} - B'{}^{ik}_- \right) \varepsilon_{kj} \BilinearTwo_{\mp i}{}^{j}  \mp 2 (D A'_\mp \wedge \xi^\flat)^\pm \, .
\end{align}
This can be compared with (2.40) of \cite{BenettiGenolini:2024lbj} in the context of on-shell two-derivative supergravity.

\subsection{Restrictions to the fixed point set}
\label{sec:FixedPointRestrictions}
We now study the fixed point set of the conformal Killing
vector $\xi$, retaining the general conformal factor $\lambda$ of
\eqref{eq:ConformalKillingXi}. We consider isolated fixed points, called
\emph{nuts}, and smooth fixed surfaces, called \emph{bolts}
\cite{Gibbons:1979xm}, at which the supersymmetry spinor is nonzero and the
linearization of $\xi$ is non-degenerate in the directions normal to each
fixed component.

At a nut $p$, the skew part $\tfrac12\diff\xi^\flat|_p$, viewed as an
endomorphism using the metric, can be put in block form on two oriented
planes with rotation parameters $b_1,b_2$. In polar coordinates $(r_i,\varphi_i)$ on these
planes, with each $\varphi_i$ of period $2\pi$, the linearized vector field
on $T_pM$ is
\begin{align}\label{eq:FixedPointLinearization}
\xi_{\mathrm{lin}}
&=\lambda(p)\big(r_1\partial_{r_1}+r_2\partial_{r_2}\big)
+b_1\partial_{\varphi_1}+b_2\partial_{\varphi_2}\,.
\end{align}
When $\lambda(p)=0$, the $b_i$ are the usual non-zero rotation weights.
For $\lambda(p)\ne0$, they describe the rotational part of a linearization
that also dilates, and either $b_i$ may vanish. The global assumptions
needed for localization will be introduced in section~\ref{locaction}.
Neither the order of the two planes nor
their simultaneous orientation reversal changes the orientation of the
four-manifold. Physical formulas must therefore be invariant under
$(b_1,b_2)\mapsto(b_2,b_1)$ and
$(b_1,b_2)\mapsto(-b_1,-b_2)$ \cite{BenettiGenolini:2019jdz}.
At a bolt, $\xi$ vanishes identically along the fixed surface, so
$\nabla_v\xi=0$ for every tangent vector $v$. The conformal Killing
equation then implies $\lambda=0$ there. The tangent plane weight
vanishes, while the non-zero weight $b$ rotates the normal plane. Reversing both the bolt orientation and the sign of $b$
likewise preserves the ambient orientation.

At a fixed point where $\epsilon^i$ has chirality $\pm$, the mixed bilinear
definitions \eqref{defMixedBilin} give $\BilinearConf=\pm\BilinearSO$.
Consequently the terms $-\tfrac12\lambda\epsilon^i_\pm$
and $\tfrac12\theta\gamma_5\epsilon^i_\pm$ in
\eqref{LxiEpsilonDef} cancel, without requiring $\lambda=0$.
On bolts, both $\lambda$ and $\theta$ vanish.
Write $\diff\xi^\flat|_\pm$ for the value of the
two-form at such a fixed point. Equation \eqref{LxiEpsilonZero} then gives
\begin{align}\label{LxiFP}
\left[\frac18\delta^i{}_j(\diff\xi^\flat|_\pm)^\mp_{ab}\gamma^{ab}
+\frac12\BilinearSU{i}{j}\right]\epsilon^j_\pm=0\,,\qquad\text{at $\pm$ fixed point$\mskip1mu$}.
\end{align}
At a nut, choose an oriented orthonormal frame in which the
rotation parameters $b_1,b_2$ correspond to the $\bar1\bar2$ and
$\bar3\bar4$ planes. This becomes
$(b_1\mp b_2)\gamma^{\bar1\bar2}\epsilon^i_\pm
=-\BilinearSU{i}{j}\epsilon^j_\pm$. Squaring and using
$\epsilon^i_\pm\ne0$ at the fixed point gives
\begin{align}\label{SU2constraint}
\Tr(\Theta^2)=-2(b_1\mp b_2)^2\,,\qquad\text{at a $\pm$ nut$\mskip1mu$.}
\end{align}
This determines the zero-form component of $\Tr(\PsiSU^2)$ at nuts.
At a bolt it gives $\Tr(\Theta^2)=-2b^2$.
On a bolt $\Sigma_\pm$, the two-form component is determined in de Rham
cohomology by
\begin{align}\label{eq:SU2BoltClass}
\big[\Tr(R(\cV)\BilinearSU{}{})\big]
=4\pi b\big[\pm c_1(\cT)-c_1(\cN)\big]\,,\qquad\text{in $H^2_{\mathrm{dR}}(\Sigma_\pm)\mskip2mu$},
\end{align}
where $\cT=T\Sigma_\pm$ and $\cN=N\Sigma_\pm$, with orientations as above.
This is \eqref{SU2boltCoho} in appendix~\ref{app:Weyl2}.
Since the two-form component of $\Tr(\PsiSU^2)$ is
$2\Tr(R(\cV)\BilinearSU{}{})$, equations \eqref{SU2constraint} and
\eqref{eq:SU2BoltClass} provide the fixed point data needed below.

We now evaluate the polyforms \eqref{eqclosedactwo} on the fixed point set for the
Weyl-squared and T-log multiplets. Their zero-form components enter the
nut contributions to localization, while bolts also require the two-form
components. In addition, the Weyl-squared identities below relate both components
to $\Theta$, $\diff\xi^\flat$ and the R-symmetry and spacetime curvatures, providing
the input for the global comparison with equivariant characteristic forms in
appendix~\ref{app:Euler}.

For the Weyl-squared multiplet $\bW^2_\mp$ of weight $w=2$, write
$\Psi^\mp|_{\bW^2_\mp}$ for the polyform obtained from
\eqref{eqclosedactwo}. At a fixed point where the supersymmetry spinor has
chirality $\pm$, its zero-form component is
\begin{align} \label{WeylSquaredZeroSU2}
\Psi^\mp_0|_{\bW^2_\mp}
&=\mp16\Big[(\diff\xi^\flat)_{ab}(\diff\xi^\flat)^{ab}
+2\Tr(\Theta^2)\Big]\,,\quad\text{at $\pm$ fixed point$\mskip1mu$.}
\end{align}
The derivation is given in appendix~\ref{app:genchiral}.
At a nut, equation \eqref{SU2constraint} and the identity
$(\diff\xi^\flat)_{ab}(\diff\xi^\flat)^{ab}=8(b_1^2+b_2^2)$ give
\begin{align}\label{b1pmb2}
\Psi^\mp_0|_{\bW^2_\mp}
&=\mp4S_\pm^2 A_\mp|_{\bW^2_\mp}
=\mp64(b_1\pm b_2)^2\,,\qquad\text{at $\pm$ nut$\mskip1mu$.}
\end{align}
On a bolt $\Sigma_\pm$, appendix~\ref{app:Weyl2} establishes the
corresponding identity for the pulled-back two-form:
\begin{align}\label{eq:WeylSquaredBoltRestriction}
\Psi^\mp_2|_{\bW^2_\mp}
&=\mp64\Big[\Tr(R(\cV)\Theta)
+\Omega^{ab}(\diff\xi^\flat)_{ab}\Big]\,,\qquad\text{on $\Sigma_\pm \mskip2mu$.}
\end{align}
Here $\Omega^{ab}$ is the Levi-Civita curvature two-form in the
convention used in appendix~\ref{app:Euler}.
In de Rham cohomology of $\Sigma_\pm$,
$[\Omega_{ab}(\diff\xi^\flat)^{ab}]=8\pi b c_1(\cN)$.
Together with \eqref{eq:SU2BoltClass}, this gives
\begin{align}\label{eq:WeylSquaredBoltClass}
\big[\Psi^\mp_2|_{\bW^2_\mp}\big]
&=-256\pi b\big[c_1(\cT)\pm c_1(\cN)\big]\,,
\qquad\text{in $H^2_{\mathrm{dR}}(\Sigma_\pm)\mskip2mu$.}
\end{align}

Next, we consider a T-log multiplet $\mathbb{T}_\mp$, constructed as in \eqref{tlogaexpressions} from the logarithm of a chiral multiplet $\Phi'_\pm$ of weight $w'\ne0$.
The logarithm requires a smooth non-zero lowest component $A'_\pm\equiv A_\pm|_{\Phi'_\pm}$.
At a fixed point of chirality $\pm$, contracting the  fermion variation \eqref{chiralsusytfs} gives
$0=\bar\epsilon_{i\pm}\delta\Psi'^i_\pm=-2w'A'_\pm\theta$.
Hence $\theta=\lambda=0$ there, independently of whether $\xi$ is Killing elsewhere. 
Write $\Psi^\mp|_{\bT_\mp}$ for its polyform, again with the
normalization of \eqref{eqclosedactwo}. Its zero-form component is
determined entirely by the $SU(2)$ moment map, as shown in
appendix~\ref{app:genchiral}:
\begin{align}\label{TlogZeroSU2}
\Psi^\mp_0|_{\bT_\mp}
&=\pm w'\Tr(\Theta^2)\,,\qquad\text{at $\pm$ fixed point$\mskip1mu$.}
\end{align}
At a nut, \eqref{SU2constraint} gives the complementary combination
of rotation parameters:
\begin{align}\label{b1mpb2}
\Psi^\mp_0|_{\bT_\mp}
&=\mp4S_\pm^2 A_\mp|_{\mathbb{T}_\mp}
=\mp2w'(b_1\mp b_2)^2\,,\qquad\text{at $\pm$ nut$\mskip1mu$.}
\end{align}
For conformal Killing $\xi$, the corresponding two-form obeys
\begin{align}\label{eq:TlogBoltRelation}
\Psi^\mp_2|_{\bT_\mp}
&=\pm2w'\Tr(R(\cV)\Theta)+\diff_\Sigma\beta_\pm\,,
\qquad\text{on $\Sigma_\pm\mskip2mu$.}
\end{align}
Here $\beta_\pm$ is a globally defined one-form on the bolt. We prove
this relation and give $\beta_\pm$ explicitly in appendix~\ref{app:Tlog}. Together with \eqref{eq:SU2BoltClass}, this gives
\begin{align}
	\big[\Psi^\mp_2|_{\mathbb T_\mp}\big]
	=8\pi b w'\big[c_1(\cT)\mp c_1(\cN)\big]\,,
	\qquad\text{in }H^2_{\mathrm{dR}}(\Sigma_\pm)\,.
\end{align} 
In particular, the bolt cohomology class depends on the choice of chiral multiplet entering the construction of the T-log multiplet only through its Weyl weight $w'$. 

\section{Localization of the action}\label{locaction}
Using the equivariantly closed forms constructed in the previous
section, we express the action of a supersymmetric configuration for an
arbitrary chiral or anti-chiral multiplet of conformal weight $w=2$ in terms
of fixed point contributions and a boundary integral. These results apply
off-shell and apply under the geometric assumptions stated below.

\subsection{Localizing via BVAB}\label{sec:BVAB}
Recall from section~\ref{sec:FixedPointRestrictions} that $\xi$ is conformal Killing 
for the metric $g$. To apply localization to the supersymmetric configurations considered below, we further assume
that $\xi$ generates a one-parameter subgroup of a compact torus acting
smoothly on $M$. 
For a Killing vector on a Riemannian manifold, the fixed components are totally geodesic and have even codimension 
\cite{Gibbons:1979xm}. For a conformal Killing vector, however, the linearization may also contain a dilation, as in \eqref{eq:FixedPointLinearization}, and isolated fixed points can occur in odd dimensions (such as the origin under dilations of $\mathbb R^3$). The compact torus assumption allows us to average over the closure of the flow, obtaining a conformally related metric for which $\xi$ is Killing and the usual fixed set geometry applies. 
 At a fixed point, compactness rules out the dilation
part of the linearization in \eqref{eq:FixedPointLinearization}, and hence
\begin{equation}\label{eq:ConformalLocalizationSetup}
\nabla_{(\mu}\xi_{\nu)}=\BilinearConf g_{\mu\nu}\,,
\qquad
\left.\BilinearConf\right|_{\{\xi=0\}}=0\,.
\end{equation}
The weights entering localization are therefore the rotation parameters
of this same vector $\xi$, computed using the supergravity metric as in
section~\ref{sec:FixedPointRestrictions}.\footnote{\label{foot:InvariantConformalMetric}For the proof of
localization, an invariant metric can be obtained by averaging $g$ over
the closure of the flow of $\xi$. This compact group acts conformally,
so the averaged metric is conformally related to $g$.}

We briefly recall the Berline--Vergne--Atiyah--Bott (BVAB) theorem
\cite{BV:1982,Atiyah:1984px}.  Let $M$ be a compact
oriented four-manifold, possibly with smooth boundary, equipped with the
torus action just described. We take $\xi$ to be tangent to $\partial M$
and nowhere zero there.

Suppose $\Psi=\Psi_4+\Psi_2+\Psi_0$ is a globally defined smooth
polyform satisfying $\diff_\xi\Psi=0$. Then the integral of $\Psi_4$ is
given by a contribution from the fixed point set, where $\xi=0$, and a
boundary contribution:
\begin{align}\label{fptplusbdy}
\int_M\Psi_4=I^{\text{FP}}+I_{\partial M}\,.
\end{align}
As in section~\ref{sec:FixedPointRestrictions}, we consider a fixed point
set consisting of co-dimension four nuts and co-dimension two bolts.
The boundary assumption places all these components in the interior of $M$.

To simplify the formulae, we assume the fixed point set does not\footnote{The generalization to orbifolds is straightforward, with
\eqref{genFP} and resulting subsequent formulae being dressed with various discrete orbifold data.} 
have orbifold singularities, and then the BVAB theorem gives 
\begin{align}\label{genFP}
I^{\text{FP}}=\sum_\text{nuts}\frac{(2\pi)^2}{b_1b_2}\Psi_0+\sum_\text{bolts}\frac{2\pi}{b}\int_\Sigma\Big[\Psi_2
-\frac{2\pi}{b}\Psi_0\, c_1(\mathcal{N})\Big]\,.
\end{align}
Here $b_i$ and $b$ are the non-zero weights of the action of $\xi$ on
the normal bundle to the fixed point set. They are intrinsic to this action
and, since $\lambda=0$ at the fixed set, coincide with the rotation
parameters extracted from $\tfrac12\diff\xi^\flat$ using $g$ in
section~\ref{sec:FixedPointRestrictions}. The flow of $\xi$ need not be
periodic. The class $c_1(\mathcal{N})$ is the first Chern class of the normal
bundle $\mathcal{N}$ to the bolt surface $\Sigma$ in $M$.\footnote{Note that defining this first Chern class involves 
picking an orientation on the $\R^2$ normal to the bolt, so that we 
identify $\R^2\cong \C$, and that the sign of $b$ is correlated with this choice of orientation. In particular this means that the sign of $c_1(\mathcal{N})$ is 
convention dependent, while $c_1(\mathcal{N})/b$ is not.}
The boundary contribution
in \eqref{fptplusbdy} is given by
\begin{align}\label{bdybvab}
I_{\partial M}=-\int_{\partial M}\frac{1}{\|\xi\|^2}\xi^\flat\wedge \Big(\Psi_2+\Psi_0\frac{\dd\xi^\flat}{\|\xi\|^2}\Big)\,,
\end{align}
Here $\xi^\flat$ and $\|\xi\|^2$ are computed using the supergravity
metric $g$. The fact that $\xi$ is conformal Killing already implies  that
$\alpha\equiv \xi^\flat/\|\xi\|^2$ satisfies $\mathcal L_\xi\alpha=0$, and
$\alpha$ is also invariant under conformal rescaling of $g$. The integrand
in \eqref{bdybvab} can be written as
$\alpha\wedge(\Psi_2+\Psi_0\diff\alpha)$, so the boundary formula is the
same as for an invariant conformally related metric.

For non-compact geometries, we assume
the fixed point set is compact and first apply these formulas to compact
torus-invariant cutoff regions containing it in their interior. Removing
the cutoff requires treating the boundary terms discussed below.

Now consider the supersymmetric action \eqref{genactform} built from chiral multiplets with weight $w=2$:
\begin{equation}
	I_\pm=\int_M\frac{1}{2}\Big(C_\pm \vol_4 \pm \frac{1}{8}A_\pm T^\pm \wedge T^\pm\Big)\, .
\end{equation}
Since the integrand is the top-form of an equivariantly closed form given in
\eqref{eqclosedactone}, \eqref{eqclosedactwo}, we can immediately obtain an expression for
the fixed point contribution to the action using the BVAB theorem. From the form of 
\eqref{eqclosedactwo}, we see that the action for a chiral multiplet only receives contributions from
fixed points where the spinor $\epsilon^i$ has $-$ chirality and we find
\begin{align}\label{bvabchiralgen1}
		&I^{\text{FP}}_+
		= \sum_{\mathrm{nuts}-}\frac{16\pi^2}{b_1b_2} A_+ S_-^2\nn \\
		+&\sum_{\mathrm{bolts}_-}\int \Big[ \frac{2\pi}{b}\Big(2S_- (F^- + \tfrac12 A_+ T^+) -B^{ij}_+\varepsilon_{jk}\BilinearTwo_{- i}^{\ \ \ k}\Big) - \frac{16\pi^2}{b^2}A_+S_-^2 c_1(\mathcal{N})\Big]\,. 
\end{align}
Similarly, the action for an anti-chiral multiplet will only receive contributions 
where the spinor $\epsilon^i$ has $+$ chirality and we obtain
\begin{align}\label{bvabchiralgen2}
		&I^{\text{FP}}_-
		= \sum_{\mathrm{nuts}+}-\frac{16\pi^2}{b_1b_2} A_- S_+^2\nn \\
		+&\sum_{\mathrm{bolts}_+}\int \Big[ \frac{2\pi}{b}\Big(2S_+ (F^+ + \tfrac12 A_- T^-) - 
		B^{ij}_-\varepsilon_{jk}\BilinearTwo_{+ i}^{\ \ \ k}\Big) + \frac{16\pi^2}{b^2}A_-S_+^2 c_1(\mathcal{N})\Big]\,.
\end{align}
These are off-shell results for the action of supersymmetric
configurations of conformal supergravity satisfying the geometric and global assumptions stated at the beginning of section \ref{sec:BVAB}.
To obtain on-shell results for Poincar\'e supergravity, one has to gauge-fix, something we return to in sections 
\ref{poincsec} and \ref{sec:tensor}.

We can also be considerably more explicit for a specific class of off-shell supergravity theories that we discuss in
section \ref{specactionssec}. Before doing that we make several comments regarding different boundary contributions to the 
action.  First, there is the boundary contribution arising in \eqref{bdybvab} from the BVAB theorem, 
 whose evaluation requires detailed
 knowledge of the boundary behaviour of the configuration. Second, in any physical application the action needs
 to be supplemented with various additional boundary terms. These include Gibbons--Hawking--York type terms \cite{York:1972sj,Gibbons:1976ue,Myers:1987yn}
 to ensure that one has a good variational principle. In a holographic context, when $M$ asymptotically 
 approaches hyperbolic space, there are additional boundary terms that are required to remove divergences and implement holographic renormalization. Alternatively, in the asymptotically flat case, one needs to implement some kind of background subtraction procedure. Finally, 
 in moving to on-shell Poincar\'e supergravity from off-shell conformal supergravity, various total derivatives may need to be taken into account 
 in order to obtain the final action, and these can also make a boundary contribution.
 
 It is beyond the scope of this paper to analyse these issues here. However, importantly, 
 in the case of two-derivative on-shell $\mathcal{N}=2$, $D=4$ gauged supergravity with vector multiplets, it has been shown that the combination of all these boundary terms precisely cancels \cite{BenettiGenolini:2024xeo,BenettiGenolini:2024lbj}. 
 Thus, for these two-derivative theories, the holographic on-shell action is 
 exactly given by the fixed point result. It is therefore natural to conjecture that our fixed point result for off-shell configurations
 given in \eqref{bvabchiralgen1}, \eqref{bvabchiralgen2} does indeed give the correct physical on-shell
 result, at least for many interesting cases. 
In a related setting, for asymptotically flat saddles of
higher-derivative ungauged supergravity, the boundary terms
evaluated in \cite{Bobev:2026ije} combine into a universal
term in the canonical ensemble (see also
\cite{Mahajan:2026fhc}), whilst the fixed points give the
Wald entropies of the horizons.

\subsection{Flux integrals, gluing rules and UV/IR relations}\label{sec:glue}
In the presence of vector multiplets, a general off-shell supersymmetric configuration
also has the equivariantly closed forms $\Psi^I_{(F)}$ given in \eqref{fieldstrengthec}. 
With $F^I(W)=\dd W^I$, the field strength of the gauge field $W^I_\mu$,
we define the flux through any closed two-cycle $\Sigma$ via
\begin{align}\label{pflux}
\mathfrak{p}^I(\Sigma)\equiv \frac{1}{4\pi}\int_\Sigma F^I(W)\,.
\end{align}	
For solutions that are uplifted to $D=11$ on a seven-sphere $S^7$, we take the gauge field, suitably
normalized, to be that of a $U(1)$ connection and then there is a quantization condition on the fluxes.
The normalization involves gauge-fixing as we discuss in section \ref{poincsec}.

The global existence of a Killing spinor in conformal supergravity gives rise to additional conditions which constrain the Abelian fluxes $\mathfrak{p}^I(\Sigma)$ as well as the flux of the $SU(2)$ field strengths $R(\mathcal{V})$. We will not investigate this further here, but we highlight that after gauge-fixing, which introduces Fayet--Iliopoulos (FI) terms $\zeta_I$, this gives rise to an important constraint on the R-symmetry flux
$\zeta_I \mathfrak{p}^I$, as we also discuss in section \ref{poincsec}.

We now discuss how to obtain the ``gluing rules" following
\cite{BenettiGenolini:2024xeo,BenettiGenolini:2024hyd,BenettiGenolini:2024lbj} (the name is inspired by \cite{Hosseini:2019iad}).
To do so we consider $\Sigma=S^2$ to be a two-sphere\footnote{The extension to $\Sigma\cong\mathbb{WCP}^1_{[n_N,n_S]}$ being a spindle is straightforward:
the first line of \eqref{aneto} is replaced by 
$\mathfrak{p}^I(\Sigma)=\frac{1}{2n_Nb_N}\Psi^I_{(F)0}|_N+\frac{1}{2n_Sb_S}\Psi^I_{(F)0}|_S$, 
where  $n_N b_N = - n_S b_S=b_0$ and 
$\xi= b_0\partial_\varphi$ rotates the spindle with $\varphi$ having period $2\pi$. }
that is 
mapped into itself under the action of $\xi$, i.e. $\xi$ is tangent to the $S^2$. The equivariantly closed form $\Psi^I_{(F)}$ in
 \eqref{fieldstrengthec} then 
pulls back to an equivariantly closed form on $S^2$, and we can use a two-dimensional version of
the BVAB theorem to express the flux in terms of the fixed points. Assuming that $\xi$ is not identically zero on $\Sigma$,
$\xi$ will have fixed points at the north and south poles of the $S^2$.
The BVAB theorem then says that
\begin{align}\label{aneto}
\mathfrak{p}^I(S^2)&=\frac{1}{2b_N}(\Psi^I_{(F)0}|_N-\Psi^I_{(F)0}|_S )\,,\nn\\
&=\frac{1}{b_N}\Big[(X_+^IS_--X_-^IS_+)|_N-(X_+^IS_--X_-^IS_+)|_S\Big]\,,
\end{align}
where 
 we used the fact that the weights at the poles are related by $b_S=-b_N$.
The spinor $\epsilon^i$ has a fixed $\pm$ chirality at each pole and correspondingly 
$\Psi^I_{(F)0}|_\pm=\mp2 X^I_\mp S_\pm$, which simplifies the expression. 
This important relationship between the quantized fluxes and the weights $b_N$, which can both be viewed as global topological data, 
and the values of $X_\pm^IS_\mp$ at the poles, which is not, is called a ``gluing rule.'' In theories with FI parameters the analogous construction
for electric charges is generally obstructed, as discussed
in section~\ref{sec:FIequivariance}.

To obtain the UV/IR relations  we again follow \cite{BenettiGenolini:2024xeo,BenettiGenolini:2024hyd,BenettiGenolini:2024lbj}.\footnote{An inspiration was provided by the observations made in
\cite{Bobev:2020pjk} for specific classes of solutions.}
We now consider a non-compact two-dimensional submanifold that is mapped into itself under the action of $\xi$.
Assume this has topology $\mathbb{R}^2$ and 
intersects the boundary $\partial M$ on an $S^1$. On this $\mathbb{R}^2$ we can introduce a coordinate $\varphi$ with
$\Delta\varphi=2\pi$ with $\xi=b\mskip1mu \partial_\varphi$. The origin of the $\mathbb{R}^2$ necessarily ends on the fixed point
set. We can take $F^I(W)=\dd W^I$ for a \emph{globally defined} one-form $W^I$; integrating the
flux over the $\mathbb{R}^2$ gives rise to a holonomy:
\begin{align}\label{defDeltaI}
\Delta^I\equiv (4\pi)^{-1}\int_{S^1}W^I=(4\pi)^{-1}\int_{\mathbb{R}^2}F^I(W)\,.
\end{align}
We also define the boundary value 
\begin{align}
\sigma^I\equiv -{\ii}(4\pi)^{-1}\Psi^I_{(F)0}|_{S^1}\,,
\end{align}
where 
$\Psi^I_{(F)0}$ is the zero-form part of $\Psi^I_{(F)}$ in \eqref{fieldstrengthec}. 
Note that $\Delta^I$ does not depend on the coordinate parametrizing the boundary $S^1$
but, in general, will depend on the other boundary coordinates. The same is true for 
$\sigma^I$, which follows from $\mathcal{L}_\xi\Psi^I_{(F)0}=0$ and that $\xi$ is tangent
to the boundary $S^1$. 
The BVAB formula then implies 
\begin{align}\label{UVIR}
\frac{1}{2b}\Psi^I_{(F)0}|_{\text{fixed point}_\pm}=\mp b^{-1}S_\pm X^I_{\mp} = 
\Delta^I+\ii\frac{2\pi}{b}\sigma^I\,.
\end{align} 
Since $\frac{1}{2b}\Psi^I_{(F)0}|_{\text{fixed point}}$ is a constant, this also implies that
the sum $\Delta^I+\ii\frac{2\pi}{b}\sigma^I$ must be independent of all boundary coordinates, even though
this is not necessarily true of $\Delta^I$ and $\sigma^I$ separately.

Equation \eqref{UVIR} is an important ``UV/IR relation,'' as 
it relates fixed point quantities to boundary quantities. In the holographic context these UV/IR relations, combined with
the gluing rules of the previous paragraph, 
are crucial in allowing one to interpret the action in terms of boundary field theory data \cite{BenettiGenolini:2024xeo,BenettiGenolini:2024hyd,BenettiGenolini:2024lbj}.
For example, if we consider a simply-connected manifold $M$, then we have
the topological formula $\chi(M)=1+b_2(M)$, 
where $\chi(M)$, $b_2(M)$ are the Euler characteristic and second Betti number of $M$. 
Then there are $\chi(M)-1$ gluing conditions for data at $\chi(M)$ nuts, leaving just one scalar (for each $I$)
undetermined. This is the setup for toric $M$, and more details can be found in \cite{BenettiGenolini:2024hyd}.

Finally, we note that after gauge-fixing using a hypermultiplet, which introduces (FI) parameters $\zeta_I$, an additional
general condition relating the weights can also be derived; see \eqref{Rconstraint}.

\subsection{A specific class of actions}\label{specactionssec}

We now focus on a particular class of theories, which allows us to give more explicit formulae than in section \ref{locaction} 
by utilizing our general results for the weights given in 
\eqref{b1pmb2}, \eqref{b1mpb2}.

Specifically, we consider chiral multiplets of weight $w=2$ that are constructed from  $n_v+1$ vector multiplets $\mathbb{V}^I$, $I=0,\dots,n_v$, the Weyl-squared multiplets
$\mathbb{W}^2_\pm$, and T-log multiplets 
$\mathbb{T}_\pm$ constructed from $\log\Phi'_\mp$, where $\Phi'_\mp$ is a chiral multiplet of weight $w'$.
Recalling that $\mathbb{V}^I$ has weight 1, and $\mathbb{W}^2_\pm$, $\mathbb{T}_\pm$ have weight 2,
to couple these multiplets together and obtain a chiral multiplet of
weight $w=2$, we consider functions $\mathcal{F}^\pm(X^I_\pm, A_\pm |_{\mathbb{W}^2_\pm},A_\pm |_{\mathbb{T}_\pm})$ satisfying the homogeneity condition
\begin{equation}\label{weighted}
	\lambda^2\mathcal{F}^\pm(X^I_\pm, A_\pm|_{\mathbb{W}^2_\pm}, A_\pm |_{\mathbb{T}_\pm})=\mathcal{F}^\pm(\lambda X^I_\pm, \lambda^2A_\pm |_{\mathbb{W}_\pm^2},\lambda^2 A_\pm |_{\mathbb{T}_\pm})\,.
\end{equation}
The bosonic component fields of this chiral multiplet can then be obtained from \eqref{eq:chiralfunction}
\begin{align}\label{chain}
	A_\pm &= \mathcal{F}^\pm(X^I_\pm, A_\pm|_{\mathbb{W}^2_\pm},A_\pm|_{\mathbb{T}_\pm})\,, \nn\\
	B^{ij}_\pm &= \frac{\partial \mathcal F^\pm}{\partial X^I_\pm} Y^{I{ij}}+ \frac{\partial \mathcal{F}^\pm}{(\partial{A_\pm |_{\mathbb{W}^2_\pm}})} B^{ij}_\pm|_{\mathbb{W}^2_\pm}+\frac{\partial \mathcal{F}^\pm}{(\partial{A_\pm|_{\mathbb{T}_\pm}})}  B^{ij}_\pm|_{\mathbb{T}_\pm}\,, \nn\\
	F^\mp_{ab} &=\frac{\partial \mathcal F^\pm}{\partial X^I_\pm}(F^I(W)^{\mp}_{ab}-\tfrac14 X_\mp^I T^\mp_{ab})+ \frac{\partial \mathcal{F}^\pm}{(\partial{A_\pm |_{\mathbb{W}^2_\pm}})} F^\mp_{ab}|_{\mathbb{W}^2_\pm}
	+\frac{\partial \mathcal{F}^\pm}{(\partial{A_\pm |_{\mathbb{T}_\pm}})}  F^\mp_{ab}|_{\mathbb{T}_\pm}\,.
\end{align}
Rather than writing the expression for $C_\pm$, 
we instead give the full Lagrangians $\mathcal{L}_\pm = \frac{1}{2}[C_\pm + \frac{1}{16}A_\pm 
(T^\pm)^2]$, where the actions $I_\pm$ in \eqref{genactform} are 
$I_\pm = \int_M \mathcal{L}_\pm \vol_4$:
\begin{align}\label{Lpm}
\mathcal{L}_\pm  =&  \ \mathcal{F}^\pm_I \Box_c X_\mp^I + \frac{1}{8}
\mathcal{F}^\pm_I\big(F^I(W)^{\pm}_{ab}  - \tfrac{1}{4}X_\pm^I T^\pm_{ab}\big)T^{\pm ab}+  \frac{1}{8}\mathcal{F}^\pm_{IJ}\varepsilon_{ik}\varepsilon_{jl}Y^{I ij}Y^{Jkl}\nonumber\\
& -  \frac{1}{4}\mathcal{F}^\pm_{IJ}\big(F^I(W)^{\mp}_{ab}-\tfrac{1}{4}X_\mp^I 
T^\mp_{ab}\big)\big(F^J(W)^{\mp ab}-\tfrac{1}{4}X_\mp ^J T^{\mp ab}\big) 
+ \frac{1}{32}\mathcal{F}^\pm T^\pm_{ab}T^{\pm ab}\nonumber
\\
& + \frac{1}{2}\mathcal{F}^\pm_{\boldI}C_\pm^{\boldI} + \frac{1}{4}
\mathcal{F}^\pm_{\boldI\mskip1mu I}
\varepsilon_{ik}\varepsilon_{jl}B^{\boldI \mskip1mu ij}_\pm Y^{I kl} -
\frac{1}{2}\mathcal{F}^\pm_{\boldI \mskip1mu I}F^{\boldI\mskip1mu \mp ab}\big(F^I(W)^{\mp}_{ab}-\tfrac{1}{4}X_\mp^I 
T^\mp_{ab}\big)\nonumber\\
& +\frac{1}{8}\mathcal{F}^\pm_{\boldI\mskip1mu \boldJ}
\varepsilon_{ik}\varepsilon_{jl}B^{\boldI \mskip1mu ij}_\pm B^{\boldJ \mskip1mu kl}_\pm
-\frac{1}{4}\mathcal{F}^\pm_{\boldI \mskip1mu \boldJ}F^{\boldI \mskip1mu\mp ab}F^{\boldJ\mskip1mu \mp}_{ab}\, .
\end{align}
This entire expression comes from expanding $\frac{1}{2}C_\pm$
using \eqref{eq:chiralfunction} for $A_\pm = \mathcal{F}^\pm$, with the additional $\frac{1}{32}A_\pm (T^\pm)^2$ term 
appearing as the last term on the second line. 
Here we have labelled the Weyl-squared $\mathbb{W}^2$ and T-log 
$\mathbb{T}$ multiplets by an index $\boldI=1,2$ (and $\boldJ=1,2$), respectively. 
We use the same subscript notation for partial derivatives of $\mathcal{F}^\pm$ introduced in \eqref{eq:chiralfunction}, 
so that $\mathcal{F}^\pm_I=\partial \mathcal{F}^\pm/\partial X_\pm^I$,  
$\mathcal{F}^\pm_{\boldI=1}=\partial \mathcal{F}^\pm/\partial (A_\pm |_{\mathbb{W}^2_\pm})$, 
$\mathcal{F}^\pm_{\boldI=2}=\partial \mathcal{F}^\pm/\partial (A_\pm |_{\mathbb{T}_\pm})$, with similar formulas for second derivatives.
 Likewise\footnote{
For the action associated with \eqref{Lpm},
notice that, in general, the total derivative $\nabla_a V^a_\pm$ in \eqref{eq:T-comp}, \eqref{caldeeisnabladee} will
 lead to a dependence on the chiral multiplets
 $\Phi'_\mp$ that is used to construct the T-log multiplet.}, 
 $C_\pm^{\boldI=1}=C_\pm |_{\mathbb{W}^2_\pm}$, $C_\pm^{\boldI=2}=C_\pm |_{\mathbb{T}_\pm}$, and similarly for other fields in the Weyl-squared and T-log multiplets.
 
Even with this relatively compact notation, 
the Lagrangians \eqref{Lpm} are quite unwieldy. In the literature 
these are typically worked with directly, suitably gauge-fixing 
to Poincar\'e supergravity  and then varying the action 
to obtain equations of motion. For example, in \cite{Hristov:2022plc}
the component fields for the relatively simple Omega background solution
were determined, substituted into \eqref{Lpm}, and then directly 
integrated over $M=\Omega\mathbb{H}^4\cong\R^4$ to obtain 
an on-shell action. Instead for applications of higher derivative Lagrangians 
to the Bekenstein--Hawking--Wald entropy for supersymmetric black holes, 
one needs to compute the derivative of the Lagrangians with respect to the 
Riemann tensor (which are implicitly contained in \eqref{Lpm} via 
component fields where curvature tensors appear), before then integrating 
this, evaluated on-shell for the black hole solution, over the horizon to obtain the entropy, see e.g. \cite{Bobev:2021oku, Hegde:2024bmb} for a recent such computation. Such computations 
are typically extremely lengthy, with the final results often surprisingly simple.

Instead we can evaluate the corresponding actions $I_\pm=
\int_M \mathcal{L}_\pm \vol_4$ directly in conformal supergravity using the fixed point formulas 
 in \eqref{bvabchiralgen1}, \eqref{bvabchiralgen2}. 
We first consider the nut contributions. Substituting \eqref{b1pmb2}, \eqref{b1mpb2} into
\eqref{bvabchiralgen1}, \eqref{bvabchiralgen2} we immediately deduce that they can be written in the compact form 
\begin{align}\label{genclocresult}
	I_\pm^\text{nuts} &= \sum_{\mathrm{nuts}\mp} \pm \frac{16\pi^2}{b_1b_2}\mathcal{F}^\pm\big(S_\mp X^I_\pm,S_\mp^2A_\pm |_{\mathbb{W}^2_\pm},S_\mp^2A_\pm |_{\mathbb{T}_\pm}\big)\,,\nn\\
&= \sum_{\mathrm{nuts} \mp}\pm \frac{16\pi^2}{b_1b_2}\mathcal{F}^\pm\Big( S_\mp X^I_\pm, 16(b_1\mp b_2)^2, \frac{w'}{2}(b_1\pm b_2)^2\Big)\,,
\end{align}
where $w'$ is the weight of the anti-chiral or chiral multiplet used to construct the chiral or anti-chiral T-log multiplet $\mathbb{T}_\pm$. 
Notice that the unwieldy Lagrangians \eqref{Lpm} arise by 
starting from the simple lowest weight fields $A_\pm=\mathcal{F}^\pm$ in these chiral multiplets of weight $w=2$, and the supermultiplet structure then determines the resulting 
forms of $C_\pm |_{\mathcal{F}^\pm}$ and hence Lagrangians. On the other hand, 
equivariant localization seems to effectively reverse that propagation from 
lowest to highest weight fields in the multiplet, expressing the isolated 
nut contributions only in terms of the original lowest weight field $A_\pm=\mathcal{F}^\pm$ at these fixed points.
Moreover, remarkably the higher derivative multiplets $\mathbb{W}^2_\pm$, 
$\mathbb{T}$ contribute only via the weights  \eqref{b1pmb2}, \eqref{b1mpb2}. 
The expression in \eqref{genclocresult} can immediately be evaluated 
given a choice of $\mathcal{F}^\pm$, in terms of the weights $b_1,b_2$ 
of the R-symmetry vector $\xi$ at the nuts, together with $S_\mp X_\pm^I$. 
{\it A priori}, the latter require knowing the solution in order to evaluate the action. However, instead one 
can in fact use the gluing rules and UV/IR relations derived in section~\ref{sec:glue} 
to determine these quantities in terms of the quantized fluxes $\mathfrak{p}^I(\Sigma)$ 
and $\Delta^I+\ii\frac{2\pi}{b}\sigma^I$ on $\partial M$. In the holographic 
context, this allows one to evaluate this on-shell action as a function 
of the boundary data on $\partial M$, together with global topological data on
the filling four-manifold $M$. 

Next we turn to the bolt contributions. 
Euler's theorem for weighted homogeneous functions \eqref{weighted} gives
\begin{align}
\mathcal{F}^\pm = \frac{1}{2}X^I_\pm \frac{\partial \mathcal{F}^\pm}{\partial X_\pm^I} + 
A_\pm |_{\mathbb{W}^2_\pm} \frac{\partial \mathcal{F}^\pm}{(\partial A_\pm |_{\mathbb{W}^2_\pm})}+
A_\pm |_{\mathbb{T}_\pm} \frac{\partial \mathcal{F}^\pm}{(\partial A_\pm |_{\mathbb{T}_\pm})}\, .
\end{align}
Substituting this together with the ``chain rule'' type formulas 
for $B^{ij}_\pm$ and $F^\mp_{ab}$ in \eqref{chain} into 
the bolt formula expressions in \eqref{bvabchiralgen1}, \eqref{bvabchiralgen2}, 
the multiplets  separate out into
\begin{align}\label{boltsub}
&I_\pm^\text{bolts}  = \sum_{\text{bolts $\Sigma_\mp$}} \Big[4\pi\frac{\partial \mathcal{F}^\pm}{\partial X_\pm^I}\int_{\Sigma_\mp} \Psi_2^\pm |_{\mathbb{V}^I} + \frac{2\pi}{b} \frac{\partial \mathcal{F}^\pm}{(\partial A_\pm |_{\mathbb{W}^2_\pm})}\int_{\Sigma_\mp} \Psi_2^\pm |_{\mathbb{W}^2_\pm}\nonumber\\
& + \frac{2\pi}{b} \frac{\partial \mathcal{F}^\pm}{(\partial A_\pm |_{\mathbb{T}_\pm})}\int_{\Sigma_\mp} \Psi_2^\pm |_{\mathbb{T}_\pm} \mp 16\pi^2 \mathcal{F}^\pm \int_{\Sigma_\mp} c_1(\mathcal{N})\Big]\Big|_{\mathcal{F}^\pm=\mathcal{F}^\pm(b^{-1}S_\mp X^I_\pm,16,\frac{w'}{2})}\, .
\end{align}
Here $\Psi_2^\pm |_{\mathbb{V}^I}$ is the two-form in \eqref{eqclosedw}, where 
note that the vector multiplet has weight $w=1$, while 
$\Psi^\pm_2 |_{\mathbb{W}^2_\pm}$, $\Psi^\pm_2 |_{\mathbb{T}_\pm}$
are the two-forms that are part of equivariantly closed forms \eqref{eqclosedactwo} for the Weyl-squared 
and T-log chiral multiplets. The functions $\mathcal{F}^\pm$ and their 
derivatives in \eqref{boltsub} are evaluated on the bolt, where we may use 
\eqref{b1pmb2}, \eqref{b1mpb2} with one of $b_1$ or $b_2$ set to zero and the other set to 
$b$, where we have also used the homogeneity property \eqref{weighted} with 
$\lambda=b^{-1}$. Finally, we have noted that 
all of the functions $S_\mp^2\mathcal{F}^\pm$, $S_\mp\partial\mathcal{F}^\pm/\partial X_\pm^I$,  
$\partial \mathcal{F}^\pm/\partial (A_\pm |_{\mathbb{W}^2_\pm})$ and 
$\partial \mathcal{F}^\pm/\partial (A_\pm |_{\mathbb{T}_\pm})$ are constant 
over the bolt, and may therefore be moved outside the integrals in \eqref{boltsub}. 
To see this one uses  \eqref{eqclosedw}, which implies that 
$A_\pm (2S_\mp)^w$ is constant over a connected component 
of a fixed point set, for any chiral multiplet of weight $w$.

We next use the equation \eqref{dxieqappendix} for $\diff\xi^\flat$, 
where recall the fields on the right hand side are for a chiral multiplet of 
arbitrary weight $w'$. Applying this to the $w'=1$ chiral multiplets that 
make up the vector multiplet, 
as given in \eqref{vmultexpchirals},  together with the definition of 
$\Psi_2^\pm |_{\mathbb{V}^I}$ in \eqref{eqclosedw}, 
and evaluating on a bolt$_\mp$ where 
$S_\pm=\BilinearTwo _{\pm i}{}^j=0$, we obtain
\begin{align}
\mbox{On bolt $\Sigma_\mp$:} \quad \Psi_2^\pm |_{\mathbb{V}^I}\pm \diff[(2S_\mp)^{-1}X_\mp^I\xi^\flat] = F^I(W)\, .
\end{align}
Combining this with the definition of the quantized flux \eqref{pflux} then gives
\begin{align}\label{Psi2bolt}
\frac{1}{4\pi}\int_{\Sigma_\mp}\Psi_2^\pm |_{\mathbb{V}^I} = \mathfrak{p}^I(\Sigma_\mp)\, .
\end{align}
Thus, this two-form integral is a quantized magnetic flux.
For the Weyl-squared and T-log multiplets, the corresponding relations are
\begin{align}\label{WTbolt}
\int_{\Sigma_\mp} \Psi^\pm_2 |_{\mathbb{W}^2_\pm } & = 
-256\pi b \int_{\Sigma_\mp}[c_1(\mathcal{T}) \mp c_1(\mathcal{N})]\, ,\nonumber\\
\int_{\Sigma_\mp} \Psi^\pm_2 |_{\mathbb{T}_\pm } & = 
16\pi b \frac{w'}{2} \int_{\Sigma_\mp}[c_1(\mathcal{T}) \pm c_1(\mathcal{N})]\, .
\end{align}
Here $\mathcal{T}$ and $\mathcal{N}$ are the tangent and normal bundles to the 
bolt $\Sigma_\mp\subset M$, where we note that $\Sigma_\mp \cong \Sigma_\mp^g$ 
will be some genus $g$ Riemann surface for which 
$\int_{\Sigma_\mp}c_1(\mathcal{T}) = 2-2g$. 
The two relations in \eqref{WTbolt} are proved for bolts of
arbitrary genus directly in conformal supergravity in
appendices~\ref{app:Weyl2} and \ref{app:Tlog}, respectively. For the
T-log multiplet, the source is assumed smooth with a nowhere-zero
lowest component near the bolt, as in
section~\ref{sec:FixedPointRestrictions}. Both relations also follow
from the nut formula \eqref{genclocresult} for the genus zero bolts
obtained in the limiting construction of appendix~\ref{app:nutstobolts}.
Substituting \eqref{Psi2bolt} and \eqref{WTbolt} into
\eqref{boltsub} gives the bolt formula:
\begin{align}\label{Iboltagain}
		I^\text{bolts}_\pm =   \sum_{\text{bolts $\Sigma_\mp$} } & 16 \pi^2 \Bigg\{ \mathfrak{p}^I(\Sigma_\mp)\frac{\partial\mathcal{F}^\pm}{\partial{X^I_\pm}} -32 \frac{\partial\mathcal{F}^\pm}{(\partial A_\pm|_{\mathbb{W}^2_\pm})}\int_{\Sigma_\mp}[c_1(\mathcal{T}) \mp  c_1(\mathcal{N})]  \nn \\
	&\quad \qquad  
		+w'\frac{\partial\mathcal{F}^\pm}{(\partial A_\pm|_{\mathbb{T}_\pm})}\int_{\Sigma_\mp}[c_1(\mathcal{T}) \pm  c_1(\mathcal{N})] \mp \mathcal{F}^\pm \int_{\Sigma_\mp}
		c_1(\mathcal{N})\Bigg\}\, .
\end{align}
Here $\mathcal{F}^\pm$ and its partial derivatives are evaluated at $\mathcal{F}^\pm(b^{-1}S_\mp X^I_\pm,16,\frac{w'}{2})$. 
Remarkably the expression \eqref{Iboltagain} depends only 
on the choice of $\mathcal{F}^\pm$ and topological invariants, together 
with $b^{-1}S_\mp X_\pm^I$ which precisely occurs in
the UV/IR relation \eqref{UVIR}.
For the relation to equivariant Euler and Pontryagin forms, see
appendix~\ref{app:Euler}.
After gauge-fixing to minimal
gauged Poincar\'e supergravity, the resulting bolt contributions agree with
the known on-shell expressions \cite{Genolini:2021urf}, as discussed in
section~\ref{subsec:fourderivsgf}. 

\subsection{Two- and four-derivative actions}\label{sec:fourderivative}

As a special sub-class of the actions considered in the previous section, we now
consider the specific choice  
\begin{align}\label{2and4derivs}
\mathcal{F}^\pm = 
\hat{\mathcal{F}}^\pm(X^I_\pm)-a_{\mathbb{W}} A_\pm|_{\mathbb{W}^2_\pm}+a_{\mathbb{T}} A_\pm|_{\mathbb{T}_\pm}\,,
\end{align}
where $a_\mathbb{W}$, $a_\mathbb{T}$ are constants.
This gives rise to the Lagrangian
\begin{align}
\label{eq:4Der_Theory_Lag}
\mathcal{L}_++  \mathcal{L}_-=(\mathcal{L}_{2\partial +}+\mathcal{L}_{2\partial -})+(32a_\mathbb{W}-w'a_\mathbb{T})\mathcal{L}_{{W}^2}+w'a_\mathbb{T} \mathcal{L}_{\text{GB}}\,,
\end{align}
where from appendix \ref{app:Euler}
\begin{align}\label{twoandfourstuff}
\mathcal{L}_{2\partial\pm}&\equiv  \Big[ \hat{\mathcal{F}}^\pm_I \Box_c X_\mp^I + \frac{1}{8}
\hat{\mathcal{F}}^\pm_I\big(F^I(W)^{\pm}_{ab}  - \tfrac{1}{4}X_\pm^I T^\pm_{ab}\big)T^{\pm ab}+  \frac{1}{8}\hat{\mathcal{F}}^\pm_{IJ}\varepsilon_{ik}\varepsilon_{jl}Y^{I ij}Y^{Jkl}\nonumber\\
& -  \frac{1}{4}\hat{\mathcal{F}}^\pm_{IJ}\big(F^I(W)^{\mp}_{ab}-\tfrac{1}{4}X_\mp^I 
T^\mp_{ab}\big)\big(F^J(W)^{\mp ab}-\tfrac{1}{4}X_\mp ^J T^{\mp ab}\big) 
+ \frac{1}{32}\hat{\mathcal{F}}^\pm T^\pm_{ab}T^{\pm ab}\Big]\,,\nn\\[10pt]
\mathcal{L}_{{W}^2}&\equiv \Big[C_{abcd}C^{abcd}+2 R(A)_{ab} R(A)^{ab}+ \frac{1}{2} R(\mathcal{V})_{ab}{}^i{}_jR(\mathcal{V})^{ab}{}^j{}_i 
	  +6 D^2 \nonumber\\
	& - \frac{1}{4}(T^-)^{ab}D_aD^c(T^+)_{cb}
	- \frac{1}{4}(T^+)^{ab}D_aD^c(T^-)_{cb}
	 - \frac{1}{512}(T^-)^2 (T^+)^2\Big]\, ,\nn\\[10pt]
\mathcal{L}_{\text{GB}}\,\vol_4&\equiv
(R_{abcd}R^{abcd}-4 R_{ab}R^{ab}+R^2)\vol_4-\frac{1}{2w'}\dd *(V_++V_-)\,,
\end{align}
and expressions for $V^a_\pm$, 
which are built out of  components of the $\log \Phi'_\mp$ multiplet used in the construction of the T-log multiplet, 
 can be obtained from (4.7) of \cite{Butter:2013lta}. Notice, in particular, that up to a boundary term 
 $\mathcal{L}_{\text{GB}}$ is the topological Gauss--Bonnet Lagrangian density.
After gauge-fixing this gives rise to an action involving two and four derivatives. 

For this class of theories the fixed point contributions to the on-shell action simplify.
Specifically, the nut$_\mp$ contribution in \eqref{genclocresult} reads
\begin{align}\label{genclocresult2}
	I_\pm^\text{nuts} &= 16\pi^2\sum_{\text{nuts  $\mp$}}\bigg[\pm \frac{1}{b_1b_2}\hat{\mathcal{F}}^\pm\Big( S_\mp X^I_\pm\Big)
	\mp 16a_\mathbb{W}\frac{(b_1\mp b_2)^2}{b_1 b_2}
	\pm \frac{w'}{2}a_\mathbb{T}\frac{(b_1\pm b_2)^2}{b_1 b_2}\bigg]
	\,,
\end{align}
and the bolt$_\mp$ contribution in \eqref{Iboltagain} is given by
\begin{align}
\label{eq:FourDerivatives_Bolts_v1}
&I^\text{bolts}_\pm =  16 \pi^2 \sum_{\text{bolts $\Sigma_\mp$} }  \Bigg\{ \mathfrak{p}^I(\Sigma_\mp)\partial_I\hat {\mathcal{F}}^\pm 
		\mp\hat{ \mathcal{F}}^\pm \int_{\Sigma_\mp}c_1(\mathcal{N})  \nn \\
		&\qquad\qquad+32a_\mathbb{W} \int_{\Sigma_\mp}\big[ c_1(\mathcal{T}) \mp \frac{1}{2}  c_1(\mathcal{N})\big]
		+w'a_\mathbb{T} \int_{\Sigma_\mp} \big[ c_1(\mathcal{T}) \pm \frac{1}{2}  c_1(\mathcal{N})\big]\Bigg\}\,,
\end{align}
where $\hat{\mathcal{F}}^\pm$ and its partial derivatives are evaluated at $\hat{\mathcal{F}}^\pm(b^{-1}S_\mp X^I_\pm)$. 

If one further restricts to minimal
gauged supergravity (i.e. a single vector multiplet in the conformal theory), this is precisely the class of theories considered in \cite{Bobev:2020egg,Bobev:2021oku,Genolini:2021urf}. We will recover the four-derivative on-shell action of \cite{Genolini:2021urf} after gauge-fixing in section~\ref{subsec:fourderivsgf}.
  In the next section, we also explain in detail the gauge-fixing procedure at the level of two-derivatives
 (i.e. setting $a_\mathbb{W}=a_\mathbb{T}=0$) and recover the results of \cite{BenettiGenolini:2024xeo,BenettiGenolini:2024lbj}.

\section{Poincar\'e supergravity and hypermultiplets}\label{poincsec}

Until now, we have discussed Euclidean conformal supergravity, where the entire superconformal group is gauged, as encoded in the Weyl multiplet \eqref{eq:Weyl_Multiplet}. To make contact with Poincar\'e supergravity, we need to construct a superconformal action with additional matter multiplets than those appearing in the Poincar\'e theory. The extra matter multiplets, known as compensating multiplets, play the role of St\"uckelberg multiplets for the subset of conformal symmetries that are not gauged in the Poincar\'e theory. Thus, after gauge-fixing the latter, those symmetries disappear and we are led to a Poincar\'e supergravity with additional auxiliary fields that can be removed. 
This procedure provides a powerful method to construct Poincar\'e supergravity coupled to matter
and is reviewed in Lorentzian signature in e.g. \cite{Mohaupt:2000mj, fvpbook, Lauria:2020rhc}. 
Here we focus on Euclidean signature, which was also considered in \cite{Bobev:2021oku} for minimal supergravity theories with 
four derivatives. 

We consider superconformal Lagrangians built from chiral and anti-chiral multiplets, including the class introduced in section~\ref{specactionssec}, which couples  
$n_v+1$ vector multiplets $\mathbb{V}^I$, the Weyl-squared multiplets $\mathbb{W}^2_\pm$, and T-log multiplets $\mathbb{T}_\pm$, via the functions $\cF^\pm (X^I_\pm, A_\pm \rvert_{\mathbb{W}^2}, A_\pm \rvert_{\mathbb{T}})$,  
satisfying the homogeneity condition \eqref{weighted}. One of the vector multiplets acts as a compensating multiplet. 
However, for $\cN=2$ supergravity we need an additional compensating multiplet to fix all the gauge redundancy of the original conformal supergravity. In this section, we discuss a compensating hypermultiplet.

The hypermultiplet is an on-shell representation: its supersymmetry algebra closes modulo its equations of motion.
In section~\ref{subsec:hyper}, we show that on bosonic supersymmetric
configurations the hypermultiplet scalar equations of motion hold automatically
and $\cL_H$, including the total derivative in \eqref{eq:Compensating_cLH},
vanishes pointwise. We also derive constraints on the fixed point
weights and the R-symmetry flux through bolts.
In sections~\ref{subsec:twoderiv} and \ref{subsec:twoderiv_Spinors}, we reduce
the two-derivative theory to Poincar\'e supergravity and recover the equivariant
forms and localized action of \cite{BenettiGenolini:2024xeo,BenettiGenolini:2024lbj}.
Finally, sections~\ref{subsec:ThetaTerms} and \ref{subsec:fourderivsgf} discuss
additional two-derivative terms and four-derivative actions in minimal gauged
supergravity. 

\subsection{Hypermultiplet compensator}\label{subsec:hyper}
Following \cite{deWit:2017cle}, the bosonic and fermionic fields of $r$ hypermultiplets are given by 
\begin{align}
\text{Hypermultiplet:}\quad \{ A_i{}^{\alpha}  \}\,,\quad \{\zeta_\pm^\alpha\}\, .
\end{align}
Here, $A_i{}^{\alpha} $ are scalar local sections of an $Sp(r)\times Sp(1)$ bundle, with $\alpha=1,\ldots,2r$ and $i=1,2$, and they satisfy the pseudo-reality condition $A_i{}^{\alpha}  \varepsilon^{ij}\Omega_{\alpha\beta} = 
(A_j{}^{\beta} )^*$, where $\Omega_{\alpha\beta}$ is a covariantly constant anti-symmetric tensor. 
The fermions $\zeta^\alpha_\pm$ are chiral symplectic Majorana fermions.
The Weyl and $SO(1,1)$ weights can be found in table 4 of \cite{deWit:2017cle}.

We need a single compensating hypermultiplet, so we set $r=1$ and take
\begin{align}
\Omega_{\alpha\beta}=\varepsilon_{\alpha\beta}\,.
\end{align}
In the construction of interest, we consider a $U(1)$ gauged R-symmetry, with $U(1)\subset Sp(r=1)=SU(2)$, and the
covariant derivatives then contain both the vector multiplet gauge fields (as a subgroup of $Sp(r=1)$) and the $Sp(1)=SU(2)$ R-symmetry gauge fields $\mathcal{V}_{\mu j}^i$.
For example, the covariant derivative acting on the scalars has the form (in the K-gauge \eqref{Kgauge} with $b_\mu=0$):
\begin{equation}	\label{eq:cDAhyper}
	\cD_\mu A_i{}^{\alpha} = \partial_\mu A_i{}^{\alpha} - \frac{1}{2} \cV_{\mu \ph{j}i}^{\ph{\mu}j} A_j{}^{\alpha} + \Gamma_{\mu \ph{\alpha}\beta}^{\ph{\mu}\alpha} A_i{}^{\beta} - \zeta_I W^I_\mu t^\alpha_{\ph{\alpha}\beta} A_i{}^{\beta} \, ,
\end{equation}
where $\Gamma_{\mu \ph{\alpha}\beta}^{\ph{\mu}\alpha} $ is the $Sp(r=1)$ connection and
the generator of $Sp(r=1)=SU(2)$ is a traceless anti-Hermitian matrix 
$t^\alpha{}_{\beta}$ that can conveniently be taken as
\begin{equation}
\label{eq:SU2_Generators}
	t^\alpha{}_{\beta} = - \ii (\sigma_2)^\alpha{}_{\beta} \, , \qquad \Tr (t^2) = - 2 \, , \qquad \Omega_{\alpha\beta}t^\alpha{}_{\gamma} t^\beta{}_{\delta} \Omega^{\gamma \delta} = 2 \, .
\end{equation}
The parameters $\zeta_I$ are real and define the gauging of the hypermultiplet. They will later become the Fayet--Iliopoulos parameters of the Poincar\'e supergravity and define the $U(1)$ R-symmetry under which the spinor is charged. 

The bosonic Lagrangian of the compensating hypermultiplet, coupled to $n_v+1$ vector multiplets, can be written
\begin{align}
\label{eq:Compensating_cLH}
	\cL_H &= \chi_H \left(-\frac{1}{6}R + \frac{1}{2} D \right) - \frac{1}{2} \varepsilon^{ij} \Omega_{\alpha\beta} \cD_\mu A_i{}^{\alpha} \cD^\mu A_j{}^{\beta}  + 2 \Omega_{\alpha\beta} \zeta_I \zeta_J X_+^I X_-^J \varepsilon^{ij} A_i{}^{\alpha} t^\beta{}_{\gamma} t^\gamma{}_{\delta} A_j{}^{\delta}\nn \\
	&  - \frac{1}{2} \Omega_{\alpha\beta} \zeta_I Y^{I,ij} A_i{}^{\alpha} t^\beta{}_{\gamma} A_j{}^{\gamma}  + \cD^\mu \left( \frac{1}{2} \varepsilon^{ij} \Omega_{\alpha\beta} A_i{}^{\alpha} \cD_\mu A_j{}^{\beta} \right) \, ,
\end{align}
where we introduced the hyperK\"ahler potential
\begin{equation}
	\chi_H \equiv \frac{1}{2} \varepsilon^{ij} \Omega_{\alpha\beta} A_i{}^{\alpha} A_j{}^{\beta} \, ,
\end{equation}
and the explicit total derivative in \eqref{eq:Compensating_cLH} can be written as $\frac12\nabla^\mu\nabla_\mu\chi_H$ (in the K-gauge \eqref{Kgauge}). 
Also, for bosonic configurations, the supersymmetry transformation of the fermions is given by
\begin{equation}
\label{eq:SUSYTransformations_Hyper}
	\delta\zeta_\pm^\alpha = -\ii \slashed{\cD}A_i{}^\alpha\epsilon^i_\mp - 2 \zeta_I X_\mp^I t^\alpha{}_\beta A_i{}^\beta\epsilon^i_\pm + A_i{}^\alpha \eta^i_\pm\, .
\end{equation}
We couple the compensating hypermultiplet Lagrangian \eqref{eq:Compensating_cLH}
to superconformal invariants constructed from weight-two chiral and anti-chiral
multiplets, independent of the hypermultiplet compensator. Their coefficients can be absorbed
into the multiplets, so we may write
\begin{align}\label{Lgf}
\mathcal{L}  =& \ \cL_+ + \cL_- + \cL_H\,.
\end{align}
Here $\cL_\pm$ may be arbitrary sums of the corresponding invariants
\eqref{genactform}, including but not restricted to \eqref{Lpm}.
In particular, the difference $\cL_+-\cL_-$ considered in
section~\ref{subsec:ThetaTerms} is included by reversing the sign of the
anti-chiral multiplet. The supersymmetry results below do not depend on this choice of invariants. 

On smooth bosonic supersymmetric configurations, the hypermultiplet
scalar equations of motion follow from supersymmetry, as shown in
appendix~\ref{app:hypervanishing}, so the conditions required for closure
of its supersymmetry algebra are automatically satisfied.
With the total derivative included in \eqref{eq:Compensating_cLH},
these equations imply that $\cL_H$ vanishes pointwise.
We may therefore choose its equivariant completion to be zero on the
supersymmetric locus, as discussed further in
section~\ref{subsec:twoderiv_Spinors}. 
With this choice of equivariant completion, when we apply equivariant localization to the full action
	$\int_M \cL\,\vol_4$ with $\cL$ given by \eqref{Lgf}, the hypermultiplet
	compensator contributes zero at each fixed component. The fixed point
	part of the localized action therefore comes entirely from the chiral
	and anti-chiral contributions given in \eqref{bvabchiralgen1} and
	\eqref{bvabchiralgen2}, respectively. For the class of actions in
	section~\ref{specactionssec}, \eqref{genclocresult} and \eqref{Iboltagain}
	thus give the full nut and bolt contributions, respectively. 
These results hold before imposing
the D- and V-gauges (considered below) or eliminating auxiliary fields.
An off-shell construction using a tensor multiplet compensator is discussed in
section~\ref{sec:tensor}.

The hypermultiplet supersymmetry conditions imply 
	\begin{align}	\label{eq:LxiChiH}
		\cL_\xi \chi_H = -2 \lambda \chi_H\,,
	\end{align}
	as we show in appendix~\ref{app:hypervanishing}.
	Recall that $\cL_\xi g = 2\lambda g$, which together with the equation above implies $\cL_\xi( \chi_H g)=0$. If $\chi_H>0$ everywhere, which is equivalent to $A_i{}^\alpha$ being nowhere zero, $\chi_H$ provides a Weyl rescaling of the metric $g$, such that $\xi$ is a Killing vector of the rescaled metric.  

We now begin to gauge-fix the redundancies that are not present in the Poincar\'e theory. We have already imposed the K-gauge \eqref{Kgauge}, by gauge-fixing the special conformal transformations, and we further gauge-fix the $SU(2)_R$ and dilatation symmetry by imposing the ``V-gauge'' and ``D-gauge'' conditions
\begin{equation}
\label{eq:Gauge_Fixing_VD}
\begin{aligned}
\text{V-gauge:}\qquad & A_i{}^\alpha = \sqrt{\chi_H}\,\delta^\alpha_i\,,\\
\text{D-gauge:}\qquad & \chi_H = 2\kappa^{-2}\,
\end{aligned}
\end{equation}
where, as usual,
\begin{align}\label{newtonconstdef}
2\kappa^2=16\pi G_4\,,
\end{align} with $G_4$ the four-dimensional Newton constant.
The $SO(1,1)$ symmetry will be gauge-fixed later (see \eqref{teegauge}). 
For supersymmetric configurations, \eqref{eq:LxiChiH} and the D-gauge imply
\begin{align}\label{eq:KillingVector_DGauge}
\lambda=0\,,\qquad \nabla_{(\mu}\xi_{\nu)}=0\,.
\end{align}
We maintain this gauge throughout the remainder of this section, so $\xi$ is a Killing vector.

We next derive a constraint on the weights of the Killing vector
$\xi$ at a fixed point, similar to equations \eqref{b1pmb2},
\eqref{b1mpb2}.  The latter equations determine the lowest components of the Weyl squared and T-log multiplets (dressed by the spinor bilinears $S_\pm^2$) at a fixed point, in terms of weights. Similarly, \eqref{Rconstraint} below, determines 
 $\zeta_I X^I_\pm  S_\mp$,
the lowest component of the R-symmetry vector multiplet after gauging (dressed by $S_\mp$). 
In practice the constraint \eqref{Rconstraint} may be used in conjunction with the gluing rules and UV/IR relations for vector multiplets that were derived in section \ref{sec:glue}.

To derive \eqref{Rconstraint}, we use that for supersymmetric configurations $\delta\zeta^\alpha_\pm=0$, and after imposing the D- and V-gauges \eqref{eq:Gauge_Fixing_VD}, \eqref{eq:SUSYTransformations_Hyper} restricted to a fixed point of chirality $\pm$ implies 
\begin{align}\label{eq:HyperFixedPointEta}
	\bar\epsilon_{\pm j} \eta^i_\pm = S_\pm\zeta_IX^I_\mp t^i{}_j=\mp \frac{1}{2}\zeta_I\Psi^I_{(F)0}t^i{}_j\,,\qquad \text{at $\pm$ fixed point$\mskip2mu$,}
\end{align}
where $\Psi^I_{(F)0}\equiv  2(X_+^I S_- - X^I_- S_+)$ is the zero-form part of the
equivariantly closed form 
$\Psi^I_{(F)}$ in \eqref{fieldstrengthec}.
Inserting this into the definition of $\BilinearSU{i}{j}$ in \eqref{defMixedBilin} implies
\begin{align}	\label{ThetaFIzeroForm}
	\BilinearSU{i}{j}=-2\zeta_I\Psi^I_{(F)0}t^i{}_j\,,\qquad \text{at $\pm$ fixed point$\mskip2mu$.}
\end{align}
At two derivatives this relation holds everywhere on $M$, not only at fixed points. See the comment in section~\ref{sec:FIequivariance}. 
At a nut of chirality $\pm$, \eqref{LxiFP} and \eqref{ThetaFIzeroForm} then imply
\begin{align}	\label{dxiflatagain}
	(b_1\mp b_2)\gamma^{\bar{1}\bar{2}}\epsilon^i_\pm = 2\zeta_I \Psi^I_{(F)0}t^i{}_j\epsilon^j_\pm\,.
\end{align} 
Here we have chosen a local orthonormal frame $e^{\bar{a}}$ at the fixed point 
that diagonalizes the skew-symmetric matrix $\diff \xi^\flat$
in \eqref{dxiflatagain}, where recall that $\bar{1}$-$\bar{2}$ 
is rotated by $\partial_{\varphi_1}$, with $\xi$ being 
$b_1\partial_{\varphi_1}$ on this two-plane. Making use 
of the freedom to change basis so that $U^i{}_jt^j{}_k (U^{-1})^k{}_l = \ii (\sigma_3)^i{}_l$ and $\tilde{\epsilon}^k\equiv U^k{}_j\epsilon^j$, 
\eqref{dxiflatagain} implies
$(b_1\mp b_2) \gamma^{\bar 1\bar 2}\tilde\epsilon^i_\pm=  (2 \mskip2mu \zeta_I\Psi^I_{(F)0})(\ii \sigma_3)^i{}_j\tilde\epsilon^j_\pm$.  Choosing the diagonalizing frame appropriately, we may take $\tilde\epsilon^1_\pm$ and $\tilde\epsilon^2_\pm$ to be eigenvectors of $\gamma^{\bar1\bar2}$ with opposite eigenvalues $\pm\ii$.\footnote{For $b_1\mp b_2\neq0$ this follows from \eqref{dxiflatagain}. If $b_1\mp b_2=0$, that equation gives $\zeta_I\Psi^I_{(F)0}=0$, and residual frame rotations preserving $\diff\xi^\flat$ allow the same projections.} 
We deduce 
\begin{align}\label{Rconstraint}
	(b_1\mp b_2)&= 2\newkappa \mskip2mu \zeta_I \Psi^I_{(F)0} =\mp4\newkappa \zeta_IX^I_\mp S_\pm\qquad \text{at nut }\pm
	\, .
\end{align}
Here the sign $\newkappa=\pm1$ (which is independent of the chirality of the spinor) is by definition correlated with the projection conditions 
$\gamma^{\bar{1}\bar{2}}\tilde\epsilon^1_\pm = \ii\newkappa \tilde\epsilon^1_\pm$, 
which implies
$\gamma^{\bar{1}\bar{2}}\tilde\epsilon^2_\pm = -\ii\newkappa \tilde\epsilon^2_\pm$. 

Furthermore, we can obtain a constraint on the R-symmetry flux $\zeta_I\mathfrak{p}^I$ through a bolt $\Sigma_\pm$.
At a bolt the same fixed point argument applies with tangent weight $b_1=0$ and normal weight $b_2=b$, giving $\zeta_I\Psi^I_{(F)0}=\mp\varsigma b/2$ and $\Theta=\pm\varsigma b\mskip1mu t$.
Since $b\neq0$, the equivariant closure relations $\cD\Theta=0$ and $\diff(\zeta_I\Psi^I_{(F)0})=0$ imply $[\cV,t]=0$ on the bolt. Thus locally $\cV=vt$ and $R(\cV)=rt$, with $r=\diff v$ globally defined.
The invertible normalized compensator $f_i{}^\alpha=A_i{}^\alpha/\sqrt{\chi_H}$ induces an isomorphism $\operatorname{Ad}_f$ between the $SU(2)$ and $Sp(r=1)$ adjoint bundles.\footnote{The adjoint bundles are globally defined also when the ambient four-manifold is
non-spin, where the individual doublets may be projective.}
In their complexifications, the $+2\ii$ eigenspaces of $\operatorname{ad}_t$ define isomorphic line bundles.
In a local parallel frame for $\Gamma_\mu{}^\alpha{}_{\beta}$, the generator $t$ is constant, and \eqref{eq:cDAhyper} gives their respective curvatures as $\ii r$ and $-2\ii\zeta_I F^I$, where $F^I\equiv F^I(W)$. Here $\Gamma$ is flat because the single compensator's four-dimensional hyper-K\"ahler cone is flat \cite{deWit:1999fp}.
Their curvature classes therefore agree, giving $[r]=-2[\zeta_I F^I]$ in de Rham cohomology on the bolt. Hence
\begin{align}
	[\Tr(R(\cV)\Theta)] =\pm4 \varsigma b  [ \zeta_I F^I]\,\qquad \text{in $H_\text{dR}^2(\Sigma_\pm)\mskip2mu$}.
\end{align}
Finally, \eqref{eq:SU2BoltClass} gives an expression for the left hand side of the equation above, and we get
\begin{align}
	 [\zeta_I F^I]=\varsigma \pi \big[c_1(\cT)\mp c_1(\cN)\big]\,\qquad \text{in $H_\text{dR}^2(\Sigma_\pm)\mskip2mu$.}
\end{align}
Integrating this cohomology equation over the bolt $\Sigma_\pm$, which is compact without boundary, gives
\begin{align}\label{rsymmfluxcond_ConformalSUGRA}
	\zeta_I\mathfrak{p}^I = \frac{\varsigma}{4}\int_{\Sigma_\pm}\big[ c_1(\cT)\mp c_1(\cN)\big]\,.
	\end{align} 

To obtain the Poincar\'e theory, we must also eliminate the remaining
auxiliary fields using their equations of motion from \eqref{Lgf}.
At two derivatives this reduction is carried out in
section~\ref{subsec:twoderiv}. For higher-derivative theories, however,
the Weyl-squared and T-log invariants introduce derivatives of fields
that are auxiliary at two derivatives, for example through the
derivatives of $T^\pm_{ab}$ in \eqref{weylsqchiraldecomp} and $R(A)$
in \eqref{eq:T-comp}. Their elimination must therefore generally be
performed perturbatively, order by order in the derivative expansion
\cite{Mohaupt:2000mj}. This issue also arises with a tensor multiplet
compensator. Special simplifications are available for fully
supersymmetric configurations \cite{LopesCardoso:2000qm} and for
particular four-derivative minimal theories
\cite{Charles:2015eha,Bobev:2021oku}.

We do not pursue the general higher-derivative reduction here. In
sections~\ref{subsec:twoderiv}--\ref{subsec:ThetaTerms}, we consider
two-derivative theories and recover the Poincar\'e supergravity results
of \cite{BenettiGenolini:2024lbj,BenettiGenolini:2024xeo}. We return to
four-derivative minimal gauged supergravity in
section~\ref{subsec:fourderivsgf}.

\subsection{Two-derivative theory: action}\label{subsec:twoderiv}

To recover two-derivative Poincar\'e supergravity, we consider \eqref{Lgf} without any Weyl-squared or T-log multiplets. 
That is, we take $\mathcal{L}_++\mathcal{L}_-=\mathcal{L}_{2\partial +}+\mathcal{L}_{2\partial -}$ with 
$\mathcal{L}_{2\partial\pm}$ given in \eqref{twoandfourstuff} (and we now drop the hat on $\mathcal{F}^\pm(X^I_\pm)$).
This describes an interacting theory of the Weyl multiplet, $n_v+1$ vector multiplets and a hypermultiplet. After gauge-fixing the
special conformal symmetries \eqref{Kgauge} and the $SU(2)_R$ and dilatation symmetries, as in \eqref{eq:Gauge_Fixing_VD} above, we find
the supersymmetric Lagrangian 
\begin{align}\label{Lgf_2Der}
\mathcal{L}_{{\rm gf}, 2\partial}  &= \ -\frac{1}{6} R \left( N + 2\kappa^{-2} \right) - N_{IJ} \cD^\mu X^J_+ \cD_\mu X_-^I \nonumber\\
	& -  \frac{1}{4}\mathcal{F}^+_{IJ} \hat{F}^{I-}_{ab} \hat{F}^{J- ab} -  \frac{1}{4} \mathcal{F}^-_{IJ} \hat{F}^{I+}_{ab} \hat{F}^{J+ab} + \frac{1}{8} \mathcal{F}^-_I \hat{F}^{I-}_{ab} T^{- ab} + \frac{1}{8} \mathcal{F}^+_I \hat{F}^{I+}_{ab} T^{+ ab} \nonumber\\
	& + \frac{1}{32}\mathcal{F}^+ T^+_{ab}T^{+ ab} + \frac{1}{32}\mathcal{F}^- T^-_{ab}T^{- ab} +\frac{1}{8} N_{IJ}\varepsilon_{ik}\varepsilon_{jl}Y^{I ij}Y^{Jkl} \nonumber \\
	& + D \left( - N + \kappa^{-2} \right) - \kappa^{-2} \varepsilon^{ij} \varepsilon_{kl} \left( \frac{1}{2} \cV_{\mu \ph{k}i}^{\ph{\mu}k} + \zeta_I W^I_\mu t^k_{\ph{k}i} \right) \left( \frac{1}{2} \cV_{\ph{\mu l}j}^{\mu l} + \zeta_J W^{J\mu} t^l_{\ph{\beta}j}  \right) \nn \\
	& - 8 \kappa^{-2} \zeta_I \zeta_J X_+^I X_-^J - \kappa^{-2} \varepsilon_{i k} \zeta_I Y^{I,ij} \,  t^k{}_{j} 
	+ \cD^\mu \left( \cF^+_I \cD_\mu X^I_- + \cF^-_I \cD_\mu X^I_+ \right)  \, .
\end{align}
Here, we have introduced the shorthand notation
\begin{align}
	N_{IJ} &\equiv \cF^+_{IJ} + \cF^-_{IJ} \, , \qquad \qquad N \equiv N_{IJ}X^I_+ X^J_- = \cF^+_I X^I_- + \cF^-_I X^I_+ \, , \nn \\
	\hat{F}^{I \pm} &\equiv F^{I\pm} - \frac{1}{4} X^I_\pm T^\pm \, ,
\end{align}
where $F^{I\pm}=F^I(W)^\pm$, and recall that 
\begin{equation}
	\cD_\mu X^I_\pm = ( \partial_\mu \pm A_\mu ) X^I_\pm \, .
\end{equation}

From this Lagrangian we obtain the following algebraic equations of motion for the auxiliary fields:
\begin{align}\label{eq:2Ders_aux}
	& Y^{Iij}: &\qquad  Y^I_{ij} &= 4 \kappa^{-2} N^{-1|IJ}\zeta_J \varepsilon_{ik}t^k_{\ph{k}j} \, , \nn\\
	& A_\mu: &\qquad A_\mu &= - \frac{1}{2 N} N_{IJ} \left( X^I_- \partial_\mu X^J_+ - X^J_+ \partial_\mu X^I_- \right) \equiv \ii\cA_\mu \, ,\nn \\
	& T^\pm_{ab}: &\qquad 0 &= \hat{F}^{I\pm}_{ab} N_{IJ}X^J_\pm \quad \Leftrightarrow \quad  T^\pm_{ab} = 4 \frac{ N_{IJ} X^I_\pm }{ N_{KL} X^K_\pm X^L_\pm } F^{J\pm}_{ab} \, ,\nn \\
	& \cV^{\ph{\mu}i}_{\mu\ph{i}j}:&\qquad \cV^{\ph{\mu}i}_{\mu\ph{i}j} &= - 2 \zeta_I W^I_\mu \, t^i{}_{j} \, .
\end{align}
The equation of motion for $Y^{I,ij}$ fixes $Y^{I,ij}$ in terms of the moment map on the quaternionic manifold of the hypermultiplets (here, just the FI parameters). The equation for the $SO(1,1)$ gauge field  $A_\mu$ defines the composite connection $\cA_\mu$ on the manifold parametrized by the scalars in the vector multiplets. The equation for $T^\pm_{ab}$ is related to the graviphoton, and finally, the equation for 
the $SU(2)$ gauge field $\cV^{\ph{\mu}i}_{\mu\ph{i}j}$ describes the embedding of the $U(1)_R$ symmetry in the $SU(2)$. These are all algebraic equations for the fields themselves (without any boundary terms). Therefore, we can solve them and substitute back into the action with impunity to obtain 
\begin{align}\label{Lgf_2Der_2}
\mathcal{L}_{{\rm gf}, 2\partial}  &= -\frac{1}{6} R \left( N + 2\kappa^{-2} \right) - N_{IJ} \cD^\mu X^I_+ \cD_\mu X_-^J + \frac{1}{2\kappa^2} \cV \nn \\
	&- \frac{1}{4} \cI_{IJ} F^I_{ab}F^{Jab} + \frac{\ii}{4} \cR_{IJ} F^I_{ab} (*F)^{Jab} + D \left( - N + \kappa^{-2} \right) \nn \\
	&+ \cD^\mu \left( \cF^+_I \cD_\mu X^I_- + \cF^-_I \cD_\mu X^I_+ \right) \, ,
\end{align}
where we have introduced the following notation
\begin{align}
\label{eq:2Ders_Quantities_Embedding_Variables}
	\cV &= - 8 \zeta_I \zeta_J \left( \kappa^{-2} N^{-1|IJ} + 2 X^I_+ X^J_- \right) \,, \nn \\
	\cI_{IJ} &= \frac{1}{2} \left( N_{IJ} - \frac{ N_{PI} X^P_+  N_{MJ} X^M_+ }{ N_{KL} X^K_+ X^L_+ } - \frac{ N_{PI} X^P_- N_{MJ} X^M_- }{ N_{KL} X^K_- X^L_- } \right) \, , \nn \\
	\cR_{IJ} &= \frac{\ii}{2} \left( \cF^-_{IJ} - \cF^+_{IJ} - \frac{ N_{PI} X^P_+  N_{MJ} X^M_+ }{ N_{KL} X^K_+ X^L_+ } + \frac{ N_{PI} X^P_- N_{MJ} X^M_- }{ N_{KL} X^K_- X^L_- } \right)  \, .
\end{align}
Notice that in \eqref{Lgf_2Der_2}, $D$ acts as a Lagrange multiplier for the ``projection condition'' on the manifold of the scalars in the vector multiplets: 
\begin{equation}
\label{eq:D_EOM}
	1 = \kappa^2 N = \kappa^2 ( \cF^+_I X^I_- + \cF^-_I X^I_+ ) \, .
\end{equation}

The scalars $X^I_\pm$ parametrize an embedding space (which in Lorentzian signature would be K\"ahler) with a cone structure acted upon by a scaling symmetry, and the $D$ equation of motion \eqref{eq:D_EOM} selects a representative. It is useful to introduce coordinates $(y_\pm, z^i_\pm)$ adapted to this structure, which will also play the role of the physical scalars and allow us to make contact with \cite{BenettiGenolini:2024lbj}:
\begin{equation}
\label{eq:2Ders_EmbeddingCoordinates}
	X^I_+ = y_+ \, Z^I_+(z_+) \, , \qquad X^I_- = y_- \, Z^I_-(z_-) \, , 
\end{equation}
where $Z^I_\pm$ define the embedding of the physical scalars $\{ z^i_\pm\}$, with $i= 1, \dots, n_v$. After some algebraic manipulations (following the Lorentzian case reviewed in e.g. \cite{fvpbook}), the scalar kinetic term takes the form of a cone 
\begin{equation}
\label{eq:2Ders_ScalarKineticTerm_v1}
	- N_{IJ} \cD^\mu X^I_+ \cD_\mu X^J_- = - \frac{1}{4N} (\dd N)^2 + N \, \cG_{ij}(z_+, z_-) (\partial_\mu z^i_+)(\partial^\mu z^j_-)  \, , 
\end{equation}
where
\begin{align}
	\cG_{ij} (z_+, z_-) &\equiv \frac{\partial \ }{\partial z^i_+}  \frac{\partial \ }{\partial z^j_-} \cK( z_+, z_-) \, , \nn \\ 
	\cK( z_+, z_-) &\equiv - \log \left[ Z^I_+(z_+) N_{IJ}(z_+, z_-) Z^J_-(z_-) \right] \, .
\end{align}

As mentioned above, $N$ transforms linearly under dilatations, and the constraint \eqref{eq:D_EOM} selects a surface in the embedding manifold \eqref{eq:2Ders_ScalarKineticTerm_v1}, giving an expression for $y_+y_-$ in terms of $\{ z^i_\pm\}$, namely
\begin{equation}
	y_+ y_- = \frac{1}{\kappa^2} \e^\cK \, .
\end{equation}
The function $\cK$ is the Euclidean analogue of the K\"ahler potential. Indeed, note that the split in \eqref{eq:2Ders_EmbeddingCoordinates} is not uniquely defined: we may redefine
\begin{equation}\label{redundancycond}
	y_\pm' = y_\pm \e^{ f_\pm(z_\pm) } \, , \qquad (Z'_\pm)^I = Z^I_\pm \e^{- f_\pm(z_\pm) } \, , 
\end{equation}
with real $f_\pm(z_\pm)$, in which case the function $\cK(z_+, z_-)$ transforms as
\begin{equation}\label{eq:KahlerPotentialTransformation}
\begin{split}
	\cK'(z_+, z_-) &= \cK(z_+, z_-) + f_+(z_+) + f_- (z_-) \, , 
\end{split}
\end{equation}
which is the real analogue of a K\"ahler transformation. The redefinition \eqref{redundancycond} leaves $X^I_\pm$ unchanged, and hence also the composite connection $\cA_\mu$ defined in \eqref{eq:2Ders_aux}. In these coordinates it is
\begin{equation}
\label{eq:Scalars_U1_GaugeField_v2}
	\cA_\mu = - \frac{\ii}{2} \left[ \frac{\partial \cK}{\partial z^i_+} \partial_\mu z^i_+ - \frac{\partial \cK}{\partial z^i_-} \partial_\mu z^i_- - \partial_\mu \log \frac{y_+}{y_-} \right] \, .
\end{equation}
The curvature $\dd\cA$ is related to $\cG_{ij}$ via
\begin{equation}
	\dd\cA = \ii \cG_{ij} \, \dd z^i_+ \wedge \dd z^j_- \, ,
\end{equation}
(in Lorentzian signature, this would be the K\"ahler--Hodge condition). We can introduce covariant derivatives via
\begin{equation}
\label{eq:Scalars_covD_Z}
	\nabla_{i_\pm} Z^I_\pm \equiv \frac{\partial Z^I_\pm}{\partial z^i_\pm} + \frac{\partial \cK}{\partial z^i_\pm} Z^I_\pm \, , \qquad \nabla_{i_\mp} Z^I_\pm \equiv \frac{\partial Z^I_\pm}{\partial z^i_\mp} = 0 \, . 
\end{equation}
We now fix the $SO(1,1)$ R-symmetry by imposing the ``T-gauge''
\begin{equation}\label{teegauge}
\begin{aligned}
\text{T-gauge:}\qquad & y_+ = y_- \equiv y\\
& \Rightarrow \quad y^2 = \frac{1}{\kappa^2}\e^{\cK}\,, \qquad X^I_\pm = \frac{1}{\kappa}\e^{\cK/2} Z^I_\pm\,.
\end{aligned}
\end{equation}
Restoring this gauge after the redefinition \eqref{redundancycond} and the associated shift \eqref{eq:KahlerPotentialTransformation} of $\cK$ requires an $SO(1,1)$ transformation. The resulting transformations are the Euclidean analogue of K\"ahler transformations and act on the gauge-fixed fields as
\begin{align}
(X'_\pm)^I = \e^{\mp(f_+-f_-)/2}X^I_\pm\,,\qquad
\cA'_\mu = \cA_\mu - \frac{\ii}{2}\partial_\mu(f_+-f_-)\,.
\end{align}

From the expressions in \eqref{eq:2Ders_Quantities_Embedding_Variables}, transforming to the embedding coordinates $Z^I_\pm$ using \eqref{eq:2Ders_EmbeddingCoordinates}, and using the covariant derivatives \eqref{eq:Scalars_covD_Z}, we find the relation
\begin{equation}
	N^{-1|IJ} = \frac{1}{2}\cI^{-1|IJ} + \kappa^2 ( X^I_+ X^J_- + X^I_- X^J_+) = \e^\cK ( - \nabla_{i+} Z^I_+ \cG^{ij} \nabla_{j-} Z^J_- + Z^I_+ Z^J_- ) \, .
\end{equation}
From this, again using the expression \eqref{eq:2Ders_Quantities_Embedding_Variables} for the scalar potential, we obtain
\begin{equation}
\label{eq:ScalarPotential_v1}
	\cV = 8 \frac{1}{\kappa^2} \e^\cK  \left( \nabla_{i+}W_+ \cG^{ij} \nabla_{j-}W_- - 3 W_+ W_- \right) \, , \qquad W_\pm \equiv \zeta_I Z^I_\pm \, .
\end{equation}

At this point, in order to compare with \cite{BenettiGenolini:2024lbj},
we can rescale and relabel the scalars, gauge fields and FI parameters.
That is 
\begin{align}
\label{eq:BlackCoffeeConventions}
	F_{ab}^I &\to \frac{1}{\kappa\sqrt{2}} F_{ab}^I \, , & \quad \zeta_I &\to \frac{\kappa}{2\sqrt{2}} \zeta_I \,, \nn \\
	(Z^I_+, Z^I_-) &\to (X^I , \widetilde{X}^I) \, , &\quad ( z^i_+, z^i_-) &\to (z^i, \widetilde{z}^{\tilde{i}}) \, , \nn \\
	(\cF^+, \cF^-) &\to (\ii \cF, - \ii \widetilde{\cF}) \,, &\quad (X^I_+, X^I_-) &\to \frac{1}{\kappa} ( L^I, \widetilde{L}^I) \,, \nn \\
	N_{IJ} &\to - N_{IJ} \equiv + \ii ( \cF_{IJ} - \widetilde{\cF}_{IJ} ) \,, & & 
\end{align} 
and on the right hand side $\kappa$ is as in \eqref{newtonconstdef} (and not $\kappa^{\text{there}}=-\varsigma^{\text{here}}$ of \cite{BenettiGenolini:2024lbj}).
\emph{To highlight the different conventions, in this section equations marked with ${}^\star$ follow the conventions of \cite{BenettiGenolini:2024xeo,BenettiGenolini:2024lbj} $($i.e. the right hand side of \eqref{eq:BlackCoffeeConventions}$)$ rather than those of sections \ref{confsugra} and \ref{locaction}.}
Doing this rescaling leads to the Lagrangian
\begin{align}\label{Lgf_2Der_3}
\mathcal{L}_{{\rm gf}, 2\partial}  &= - \frac{1}{2\kappa^2} \Bigg[ R - 2 \, \cG_{i\tilde{j}} (\partial_\mu z^i)(\partial^\mu \tilde{z}^{\tilde{j}} ) - \cV + \frac{1}{4} \cI_{IJ} F^I_{ab}F^{Jab} - \frac{\ii}{4} \cR_{IJ} F^I_{ab} (*F)^{Jab}  \nn \\
\eqstar
	& \qquad \qquad \ \  - 2 \cD^\mu \left( \ii \cF_I(L) \cD_\mu \widetilde{L}^I - \ii \widetilde{\cF}_I(\widetilde{L}) \cD_\mu L^I \right) \Bigg] \, ,
\end{align}
with
\begin{align}
\label{eq:2Ders_Quantities_Embedding_Variables2}
	\cV &= \zeta_I \zeta_J \e^\cK  \left( \nabla_{i}X^I \cG^{i\tilde{j}} \nabla_{\tilde{j}} \widetilde{X}^J - 3 X^I \widetilde{X}^J \right) \,, \nn \\
	\cI_{IJ} &= \frac{1}{2\ii} \left( - \cF_{IJ} + \widetilde{\cF}_{IJ} + \ii \frac{ N_{PI} X^P N_{MJ} X^M }{ N_{KL} X^K X^L } + \ii \frac{ N_{PI} \widetilde{X}^P N_{MJ} \widetilde{X}^M }{ N_{KL} \widetilde{X}^K \widetilde{X}^L } \right) \, , \nn \\
\eqstar
	\cR_{IJ} &= \frac{1}{2} \left( \widetilde{\cF}_{IJ} + \cF_{IJ} + \ii \frac{ N_{PI} X^P N_{MJ} X^M }{ N_{KL} X^K X^L } - \ii \frac{ N_{PI} \widetilde{X}^P N_{MJ} \widetilde{X}^M }{ N_{KL} \widetilde{X}^K \widetilde{X}^L }  \right) \, , 
\end{align}
and the scalars are constrained by 
\begin{equation}
\label{eq:D_EOM_2}
\eqstar
	\ii = \e^{\cK} \left( \frac{\partial \widetilde{\cF}(\widetilde{X})}{\partial \widetilde{X}^I} X^I - \frac{\partial \cF(X)}{\partial X^I} \widetilde{X}^I \right)  \, .
\end{equation}

This now matches the Lagrangian of the Euclidean theories described in \cite{BenettiGenolini:2024lbj};  more precisely, it describes a subclass thereof. As mentioned at the beginning of section \ref{confsugra}, when going to Euclidean signature one should in principle double the degrees of freedom, so that, for instance, the $n$ physical complex scalars $(z^i, \overline{z}^{\overline{i}})$ in the Lorentzian theory become $2n$ independent complex scalars $(z^i, \widetilde{z}^{\tilde{i}})$ in the Euclidean theory. However, for various reasons, many of the computations performed in \cite{BenettiGenolini:2024lbj} were carried out for a ``real'' section of such a complexified theory, where the following reality conditions and restriction on the prepotential were imposed:
\begin{align}
\label{eq:Reality_Condition}
g_{\mu\nu} &\in \mathbb{R}\,,  &\qquad A_\mu^I &\in \mathbb{R}\,, &\qquad z^i, \tz^{\tilde{i}} &\in \mathbb{R}\, , \nn \\
\cA &\in \ii \mathbb{R} \, , &\qquad L^I, \tL^I &\in  \mathbb{R} \, , &\qquad \cG^{\tilde{i} j}, \cG^{i\tilde{j}} &\in \mathbb{R} \, , \nn \\
\tilde\epsilon &=\epsilon^c\equiv - \cC^{-1} \epsilon^* &\Rightarrow \bar{\tilde\epsilon} &=\epsilon^\dagger \, , \nn \\
\eqstar
\mathcal{F} &\in \ii\R \, , &\qquad \tcF(\tX) &= - \cF(\tX)\,.
\end{align}
The spinor conjugations in \eqref{eq:Reality_Condition} use the conventions of \cite{BenettiGenolini:2024lbj}: we may take $C_{\rm there}=C_{\rm here}\gamma_5$, and the bar denotes Majorana conjugation, $\overline{\psi}_{\rm there}=\psi^T C_{\rm there}$. The matrix $C_{\rm here}$ and the Hermitian conjugation used elsewhere are defined in appendix~\ref{app:spinors}.
The field reality conditions agree with those of \cite{deWit:2017cle}. However, that real Euclidean theory permits two independent real functions $\cF^\pm$. For the comparison with \cite{BenettiGenolini:2024lbj}, we additionally impose the last relation in \eqref{eq:Reality_Condition}, which translates via \eqref{eq:BlackCoffeeConventions} to
\begin{equation}
\label{eq:RealityCondition_Conformal}
	\cF^- (Z_-) = \cF^+ (Z_-) \, .
\end{equation}

\subsection{Two-derivative theory: polyforms}
\label{subsec:twoderiv_Spinors}

Having established the map between the fields of Euclidean conformal supergravity and the Poincar\'e supergravity discussed in \cite{BenettiGenolini:2024lbj}, we can now look at the polyforms introduced in section \ref{sec:eqclosedresults}. To do so, we should first relate the spinors and their bilinears in the two formulations. Compared to Poincar\'e supergravity, the supersymmetry transformations of conformal supergravity also contain a spinor parameter $\eta^i$ for S-supersymmetry. One way of finding the relation between $\eta^i$ and $\epsilon^i$ after the gauge-fixing and the elimination of the auxiliary fields is to look at the supersymmetry variation of the fermions in the hypermultiplet \eqref{eq:SUSYTransformations_Hyper}. The conditions \eqref{eq:Gauge_Fixing_VD} and \eqref{eq:2Ders_aux} imply that $A_i{}^\alpha$ are covariantly constant, $\cD_\mu  A_i{}^\alpha=0$, so \eqref{eq:SUSYTransformations_Hyper} reduces to an algebraic relation 
\begin{equation}
\label{eq:GaugeFixingS_Spinors}
	\eta^i_\pm = 2 \, \zeta_I X^I_\mp \, t^i{}_j \epsilon^j_\pm \, .
\end{equation}

Next,
we find that after inserting \eqref{eq:Gauge_Fixing_VD}, \eqref{eq:2Ders_aux} and \eqref{eq:GaugeFixingS_Spinors}, the vanishing of the variation of the gravitino \eqref{susyweylmult} becomes
\begin{align}
	0 &= \nabla_\mu \epsilon^i + \frac{\ii}{2} \cA_\mu \, \gamma_5 \epsilon^i - \zeta_I W^I_\mu \, t^i{}_j \epsilon^j - \ii \gamma_\mu \zeta_I \left( X^I_+ \, \mathbb{P}_- + X^I_- \, \mathbb{P}_+ \right) t^i{}_j \epsilon^j \nn\\
	& \ \ \ - \frac{\ii}{4} \kappa^2 \, \cI_{IJ} F^J_{ab} \gamma^{ab} \gamma_\mu \left( X^I_+ \, \mathbb{P}_- + X^I_- \, \mathbb{P}_+ \right) \epsilon^i \, .
\end{align}
Here we used that $\cI_{IJ}$, defined in \eqref{eq:2Ders_Quantities_Embedding_Variables}, satisfies
\begin{equation}
	\cI_{IJ} X^J_\pm = - \frac{N}{2} \, \frac{N_{PI}X^P_\mp}{ N_{KL} X^K_\mp X^L_\mp } \, , 
\end{equation}
and inserted the value of $N$ fixed by the projection condition \eqref{eq:D_EOM}. We also introduced the chirality projection operators $\mathbb{P}_\pm \equiv \frac{1}{2} ( 1 \pm \gamma_5 ) $.
We can then define a Dirac spinor by $\epsilon \equiv \epsilon^1 + \ii \epsilon^2$, and with the choice \eqref{eq:SU2_Generators}, after the rescaling and relabelling \eqref{eq:BlackCoffeeConventions}, we find that $\epsilon$ satisfies the generalized Killing spinor equation
\begin{align}\label{gfkseqtwoderiv}
	0 &= \nabla_\mu \epsilon + \frac{\ii}{2} \cA_\mu \, \gamma_5 \epsilon - \frac{\ii}{2} A^R_\mu \, \epsilon + \frac{1}{2\sqrt{2}} \gamma_\mu \e^{\cK/2} \zeta_I \left( X^I \, \mathbb{P}_- + \widetilde{X}^I \, \mathbb{P}_+ \right) \epsilon \nn \\
	\eqstar
	& \ \ \ - \frac{\ii}{4\sqrt{2}} \cI_{IJ} F^J_{ab} \gamma^{ab} \gamma_\mu \left( L^I \, \mathbb{P}_- + \widetilde{L}^I \, \mathbb{P}_+ \right) \epsilon \, ,
\end{align}
where $A^R_\mu \equiv \frac{1}{2} \zeta_I W^I_\mu$. This matches the equation satisfied by the Dirac spinor $\epsilon$ in the Euclidean formulation of Poincar\'e supergravity given in equation (2.23) of \cite{BenettiGenolini:2024lbj}. 

On the real section \eqref{eq:Reality_Condition}, $\widetilde{\epsilon}=\epsilon^c$, so only one independent Dirac spinor is needed. 
We can now relate the bilinears defined in \cite{BenettiGenolini:2024lbj} in terms of $\epsilon$ to those introduced in section \ref{subsec:SpinorBilinears} in terms of $\epsilon^i_\pm$:
\begin{align}
	S &\equiv \overline{\epsilon}\epsilon = S_+ + S_- \,, \nn \\ 
	P &\equiv \overline{\epsilon}\gamma_5\epsilon = S_+ - S_- \, , \nn \\
	\xi^\flat_{\rm there} &\equiv - \ii \overline{\epsilon} \gamma_{(1)} \gamma_5 \epsilon = \xi^\flat_{\rm here} \, , \nn \\
	K &\equiv \overline{\epsilon} \gamma_{(1)} \epsilon = 2\ii ( \cK_{+1}{}^2 - \cK_{+2}{}^1 ) = 2\ii ( \cK_{-1}{}^2 - \cK_{-2}{}^1 )   \, .
\end{align}
Moreover, the rank two bilinear $U \equiv \ii \overline{\epsilon} \gamma_{(2)} \epsilon$ of \cite{BenettiGenolini:2024lbj} is related via
\begin{equation}
	U^\pm = \BilinearTwo_{\mp 2}{}^1 - \BilinearTwo_{\mp 1}{}^2 \, ,
\end{equation}
consistently with the Hodge duality properties observed in \eqref{eq:Bilinears_WithIndices_Hodge}. We can now compute $\dd\xi^\flat$ substituting in \eqref{dxifllatappendix}
\begin{equation}
\label{eq:dxiflat_gf}
\eqstar
	\dd \xi^\flat = - \sqrt{2} \zeta_I \left( L^I \, U^+  - \widetilde{L}^I \, U^-\right) - \sqrt{2} \cI_{IJ} \left( C^I \, F^{J-} - \widetilde{C}^I F^{J+} \right) \, ,
\end{equation}
where 
\begin{equation}
\eqstar
	C^I \equiv L^I (S-P) \, , \qquad \widetilde{C}^I \equiv \widetilde{L}^I (S+P) \, ,
\end{equation}	
which matches equation (2.27) of \cite{BenettiGenolini:2024lbj}.

Recalling that $\xi$ is Killing by \eqref{eq:KillingVector_DGauge}, we now turn to the equivariantly closed forms \eqref{fieldstrengthec} associated with each vector multiplet in conformal supergravity. 
After gauge-fixing and the rescaling \eqref{eq:BlackCoffeeConventions}, we find that \eqref{fieldstrengthec}
becomes 
\begin{equation}
\label{eq:VectorPolyform_GaugeFixed}
\eqstar
	\kappa\sqrt{2}\Psi^I_{(F)} \rvert_{\rm gf} = F^I + \sqrt{2} [L^I (S-P) - \widetilde{L}^I (S+P)] \, .
\end{equation}
Up to the overall factor, this precisely matches the equivariantly closed forms associated to each vector multiplet in Poincar\'e supergravity given in equation (2.33) of \cite{BenettiGenolini:2024lbj}.

We next apply the gauge-fixing and auxiliary field elimination of
section~\ref{subsec:twoderiv} to the sum of the chiral and anti-chiral
polyforms \eqref{eqclosedactwo}: $\Psi=\Psi^++\Psi^-$. The auxiliary equations are those of the
full action \eqref{Lgf}, including the hypermultiplet compensator.
On bosonic supersymmetric configurations, appendix~\ref{app:hypervanishing}
shows that $\cL_H$, with the total derivative included in
\eqref{eq:Compensating_cLH}, vanishes pointwise, so we may choose its equivariant completion to be zero.
The top component is then $\Psi_4=\cL_{{\rm gf},2\partial}\,\vol_4$, with the Lagrangian in \eqref{Lgf_2Der_3}.
After the rescaling \eqref{eq:BlackCoffeeConventions} and using the trace of the Einstein equation, we obtain
\begin{align}\label{psiplustotalder}
	\kappa^2 \, \Psi_4 \rvert_{\cF}  &= - \frac{1}{2} \cV \, \vol - \frac{1}{4} \cI_{IJ} F^I \wedge * F^J + \frac{\ii}{4} \cR_{IJ} F^I \wedge F^J \nn \\
\eqstar
	& \qquad \qquad + \cD^\mu \left[ \ii \cF_I (L) \cD_\mu \widetilde{L}^I - \ii \widetilde{\cF}_I (\widetilde{L}) \cD_\mu L^I \right] \, \vol \, .
\end{align} 
The lower components follow from the same gauge-fixing and rescaling of \eqref{eqclosedactwo}:
\begin{align}
	\kappa^2 \, \Psi_2 \rvert_{\cF} &= \frac{1}{\sqrt{2}}\left[ \left( - \ii \cR_{IJ} - \left( \frac{1}{2} + \ii\widetilde{\cF}_K(\widetilde{L}) L^K \right) 2\cI_{IJ} \right) \widetilde{C}^I - 4 \ii \cF(L) \cI_{IJ} 2 S_- \widetilde{L}^I  \right] F^{J+} \nonumber \\
	& \ \ \ + \frac{1}{\sqrt{2}} \left[  \left( \ii \cR_{IJ} - \left( \frac{1}{2} - \ii\cF_K(L) \widetilde{L}^K \right) 2 \cI_{IJ} \right) C^I + 4 \ii \widetilde{\cF}(\widetilde{L}) \cI_{IJ} 2 S_+ L^I \right] F^{J-} \nonumber \\
	& \ \ \ - \sqrt{2} \, \zeta_J \left( N^{-1|IJ}\ii \cF_I(L) U^{+} -  N^{-1|IJ}\ii\widetilde{\cF}_I(\widetilde{L}) U^{-} \right) \, , \nonumber \\
\eqstar
	 \kappa^2 \, \Psi_0 \rvert_{\cF} &= \ii \e^{\cK} \left( \cF(X) ( S - P )^2 + \widetilde{\cF}(\widetilde{X}) (S+P)^2 \right) \, .
\end{align}
These expressions do not coincide with the components of the equivariant completion $\Phi$ of the on-shell action in equation~(2.38) of \cite{BenettiGenolini:2024lbj}. However, the two polyforms differ by an equivariantly exact term:
\begin{align}\label{eq:GaugeFixedPolyformExactness}
\kappa^2\Psi\rvert_{\cF}
&=\Phi-\ii\,\dd_\xi\Big[
 *\big(\cF_I(L)\cD\widetilde L^I
 -\widetilde{\cF}_I(\widetilde L)\cD L^I\big)
 +\cR_{IJ}L^I\widetilde L^J\,\xi^\flat\Big]\,.
\eqstar
\end{align}
In components, this reads
\begin{align}
\kappa^2\Psi_4\rvert_{\cF}
&=\Phi_4-\ii\,\dd*\big(\cF_I(L)\cD\widetilde L^I
 -\widetilde{\cF}_I(\widetilde L)\cD L^I\big)\,,\nn\\
\kappa^2\Psi_2\rvert_{\cF}
&=\Phi_2-\ii\,\dd\big(\cR_{IJ}L^I\widetilde L^J\,\xi^\flat\big)
+\ii\,\xi\hook*\big(\cF_I(L)\cD\widetilde L^I
 -\widetilde{\cF}_I(\widetilde L)\cD L^I\big)\,,\nn\\
\kappa^2\Psi_0\rvert_{\cF}
&=\Phi_0+\ii\cR_{IJ}L^I\widetilde L^J\,\lVert\xi\rVert^2\,.
\label{eq:GaugeFixedZeroFormDifference}
\eqstar
\end{align}
To verify the two-form relation, contract the self-dual and anti-self-dual parts of each side separately with $\xi$, using the scalar supersymmetry relations and Fierz identity (C.6), (C.8), together with the special geometry identities (C.15), (C.18) of \cite{BenettiGenolini:2024lbj}. The contractions agree and determine each part uniquely wherever $\xi\neq0$. For the non-trivial Killing vector considered here, this set is dense, and the identity extends across the fixed  point sets by smoothness.

The polyform in brackets in \eqref{eq:GaugeFixedPolyformExactness} is smooth and globally defined in the same electric/prepotential frame as the action, allowing the usual K\"ahler patching. Its explicit form shows that the zero-forms agree at all fixed sets and the pulled-back two-forms agree on bolts. Thus the two polyforms give identical nut and bolt contributions to the BVAB integral.

In section \ref{specactionssec} we applied the BVAB theorem to compute the contribution from the fixed point set to the integral of $\Psi_4$, finding \eqref{genclocresult} and \eqref{Iboltagain} for nuts and bolts, respectively. We now express these contributions in the variables of \cite{BenettiGenolini:2024lbj} to recover their result (3.33).  
An important ingredient is the relation between the weights and the spinor bilinears and scalars associated with the
R-symmetry given in \eqref{Rconstraint}.
The following expressions in terms of $u_\pm^I$ apply when $\zeta_JX_\mp^J\neq0$ at each fixed component of chirality $\pm$. This holds automatically at bolts; exceptional nuts with $b_1\mp b_2=0$ must instead be evaluated using the undivided expression \eqref{genclocresult}, specialized to the two-derivative prepotential. Under this assumption, \eqref{Rconstraint} rewrites the nut contributions as 
\begin{align}
	I^{\rm nuts} 
	&= \pi^2 \sum_{\mathrm{nuts} \mp} \pm \frac{(b_1\pm b_2)^2 }{b_1b_2}  \cF^\pm  \left( \frac{ X^I_\pm}{ \zeta_J  X^J_\pm }  \right) \nn \\
	&= \frac{8\pi^2}{\kappa^2} \sum_{\mathrm{nuts} \mp} \pm \frac{(b_1\pm b_2)^2 }{b_1b_2}  \cF^\pm  \left( u^I_\mp  \right) \, ,
\end{align}
where we defined the following combinations at the fixed sets
\begin{equation}
\label{eq:upm}
	u_\pm^I \equiv \frac{\kappa}{2\sqrt{2}} \frac{ X^I_\mp}{\zeta_J X^J_\mp} \,.
\end{equation}
Similarly, we can use \eqref{Rconstraint} in the contribution from the bolts \eqref{Iboltagain}, setting $b_1= 0$ and $b_2\equiv b$ (so that the weight at a bolt$_\mp$ is related to the bilinears and the scalar fields by $b= \pm 2 \varsigma \, \zeta_I \Psi^I_{(F)0}$) to obtain
\begin{align}
	I^{\rm bolts} &= \frac{8\pi^2}{\kappa^2} \sum_{\text{bolts $\Sigma_\mp$} } \Bigg[\kappa \sqrt{2} \varsigma \, \mathfrak{p}^I(\Sigma_\mp) \frac{\partial \cF^\pm}{\partial X^I_\pm }  \left( u_\mp \right) \mp  \cF^\pm  \left( u_\mp \right) \int_{\Sigma_\mp} c_1(\mathcal{N})\Bigg] \nn \\
	&= \frac{8\pi^2}{\kappa^2} \sum_{\text{bolts $\Sigma_\mp$} } \Bigg[\kappa \sqrt{2} \varsigma \, \mathfrak{p}^I(\Sigma_\mp) \frac{\partial \ }{\partial u^I_\mp } \cF^\pm \left( u_\mp \right) \mp  \cF^\pm  \left( u_\mp \right) \int_{\Sigma_\mp} c_1(\mathcal{N})\Bigg]\,.
\end{align}

We can now apply the changes and rescaling \eqref{eq:BlackCoffeeConventions}, and for consistency impose the reality condition \eqref{eq:RealityCondition_Conformal}. We can first check that
after rescaling as in \eqref{eq:BlackCoffeeConventions}, the relation \eqref{eq:RealityCondition_Conformal} indeed becomes eq. (3.2) of \cite{BenettiGenolini:2024lbj}, after identifying $\varsigma^{\rm here}$ with $-\kappa^{\rm there}$. Moreover, when applied to the nuts and bolts expressions above, we find the total
fixed point contribution can be written
\begin{align}
\label{eq:IFP_GaugeFixed_Rescaled}
	I^{\rm FP} &= \frac{8\pi^2}{\kappa^2} \Bigg[ \sum_{\mathrm{nuts} \pm} \mp \frac{(b_1 \mp b_2)^2 }{b_1b_2}  \ii\cF  \left( u_\pm  \right) \nn \\
\eqstar
	& \quad \quad + \sum_{\text{bolts $\Sigma_\pm$} } \Bigg( - \kappa^{\rm there} \, \mathfrak{p}^I_{\rm there}(\Sigma_\pm) \frac{\partial }{\partial u^I_\pm } \ii \cF \left( u_\pm \right) \pm  \ii\cF  \left( u_\pm \right) \int_{\Sigma_\pm} c_1(\mathcal{N})\Bigg) \Bigg]\,,
\end{align}
where $u^I_\pm$ defined above coincide with those defined in (3.14) of \cite{BenettiGenolini:2024lbj}.

In \cite{BenettiGenolini:2024lbj}, the BVAB boundary term for $\Phi$ cancels against the sum of the Gibbons--Hawking--York term, supersymmetry-preserving holographic counterterms and scalar Legendre transform in the boundary limit. Using the conformal bulk Lagrangian 
associated with $\Psi$ instead shifts both the bulk integral and its BVAB boundary term by the integrated total derivative in \eqref{eq:GaugeFixedPolyformExactness}. To obtain the same renormalized action, one must therefore subtract this integrated total derivative from the usual holographic boundary action. The BVAB boundary term for $\Psi$ then cancels against these adjusted boundary terms, yielding \eqref{eq:IFP_GaugeFixed_Rescaled}. The analogous boundary cancellation in higher-derivative theories remains conjectural, as discussed below \eqref{bvabchiralgen2}. 

Note that \eqref{eq:IFP_GaugeFixed_Rescaled} is written in terms of scalars and bilinears evaluated at the fixed point set, in the bulk of the spacetime $M$. In a holographic context, we want to express the gravitational free energy as a function of boundary data on $\partial M$ and topology of $M$. In order to relate $u_\pm$ to the boundary data, we rely on the UV/IR relations derived in section \ref{sec:glue} and also discussed in detail in \cite{BenettiGenolini:2024xeo,BenettiGenolini:2024lbj}.  

Finally, applying the rescalings \eqref{eq:BlackCoffeeConventions} to the bolt flux constraint \eqref{rsymmfluxcond_ConformalSUGRA} derived in section~\ref{subsec:hyper} gives \cite{BenettiGenolini:2019jdz, BenettiGenolini:2024lbj}
\begin{align}
\label{rsymmfluxcond}
\eqstar
\zeta_I\mathfrak{p}^I_{{\rm there}, \pm} = -{\kappa^{\rm there}} \int _{\Sigma_\pm} [ c_1(\cT)\mp c_1(\cN)   ]\,.
\end{align}
Explicit examples of how to utilise the UV/IR relations and \eqref{rsymmfluxcond} 
 are discussed in \cite{BenettiGenolini:2024xeo, BenettiGenolini:2024hyd, BenettiGenolini:2024lbj}.
We also note here that for the two-derivative STU model, with prepotential 
$\ii\mathcal{F}^\text{there}=2\sqrt{X^0 X^1 X^2 X^3}$ the fluxes are quantized
\begin{align}
\eqstar
\mathfrak{p}^I_{{\rm there}} = \frac{1}{4\pi}\int _{\Sigma} F^I_{{\rm there}} \in\mathbb{Z}\,,
\end{align}
in order to uplift on $S^7$ to smooth solutions.

\subsection{Additional terms in the two-derivative action}
\label{subsec:ThetaTerms}

Until now we have considered a Lagrangian that is the sum of supersymmetric Lagrangians of a chiral and anti-chiral multiplet, 
$\mathcal{L}_++\mathcal{L}_-=\mathcal{L}_{2\partial +}+\mathcal{L}_{2\partial -}$ with 
$\mathcal{L}_{2\partial\pm}$ given in \eqref{twoandfourstuff},
 with the addition of the hypermultiplet compensator $\mathcal{L}_H$. However, since the chiral and anti-chiral multiplets are associated to equivariantly closed polyforms individually, we can also consider their difference,
$\mathcal{L}_{\rm diff} =\mathcal{L}_{2\partial +}-\mathcal{L}_{2\partial -}$, given by 
{\begin{align}\label{Ldifference}
	\mathcal{L}_{\rm diff}  &= \frac{1}{8} \left( \mathcal{F}^+_{IJ} - \cF^-_{IJ} \right) \Big[ - 8 \, \cD^\mu X^I_+ \cD_\mu X^J_- + \varepsilon_{ik}\varepsilon_{jl}Y^{I ij}Y^{Jkl} - F^I_{ab}F^{Jab}  \nonumber \\
	& \qquad \qquad  + F^{I+}_{ab}X^J_+ T^{+ab} + F^{I-}_{ab}X^J_- T^{-ab} - \frac{1}{8} X^I_+ X^J_+ T^+_{ab}T^{+ab} - \frac{1}{8} X^I_- X^J_- T^-_{ab}T^{-ab} \Big] \nn \\
	& \ \ \  - 2\ii  \left( \frac{1}{6}R + D \right) \cR_{IJ} X^I_- X^J_+ + \frac{1}{8} N_{IJ} F^I_{ab} (*F^J)^{ab} \nonumber \\
	& \ \ \  + \cD^\mu \left( \cF^+_I \cD_\mu X^I_- - \cF^-_I \cD_\mu X^I_+ \right) \, ,
\end{align}}
where we have used
\begin{equation}
	2\ii \cR_{IJ} X^I_- X^J_+ = \cF^+_I X^I_- - \cF^-_I X^I_+ \, .
\end{equation}

Generically, adding this Lagrangian with an arbitrary coefficient to the gauge-fixed two-derivative Lagrangian \eqref{Lgf_2Der} would break the Lorentzian reality conditions, unless the coefficient is imaginary as for the $\theta$ term in \eqref{eq:L_2Ders_WithThetaTerm} below, since in Lorentzian signature the chiral and anti-chiral multiplets are related by complex conjugation. Moreover, the additional terms would modify the equations of motion and the gauge-fixing procedure described so far.

There is one noteworthy exception: in the context of minimal gauged supergravity,
the above Lagrangian simplifies considerably. For convenience of the reader, we note here the choices that take the results of the previous sections to Poincaré two-derivative minimal gauged supergravity in the conventions of \cite{BenettiGenolini:2019jdz}. In the language and context of conformal supergravity described in sections \ref{confsugra} and \ref{locaction}, this is the theory of a single vector multiplet and a hypermultiplet defined by the homogeneous function $\cF^+(X_+) = 2 (X^0_+)^2$, with $X^0_+ = X^0_-$, so that the reality condition \eqref{eq:RealityCondition_Conformal} imposes $\cF^-(X_-) = 2 (X^0_-)^2$. The condition \eqref{eq:D_EOM} fixes $X^0_\pm = \frac{1}{2^{3/2}\kappa}$. We also fix the conformal supergravity FI parameter $\zeta_0 = \g\sqrt{2}\kappa$, where $\g$ is a positive constant and so:
\begin{align}\label{eq:Fpm_Minimal}
\cF^\pm(X_\pm)=2 (X^0_\pm)^2\,,\qquad X^0_\pm = \frac{1}{2^{3/2}\kappa}\,,\qquad \zeta_0 = \g\sqrt{2}\kappa\,.
\end{align}
Since $\cK\equiv 0$, we find that $Z^0_\pm = 2^{-3/2}$, and the scalar potential \eqref{eq:ScalarPotential_v1} is $\cV = - 6 \g^2$.
The matrices describing the gauge field contributions \eqref{eq:2Ders_Quantities_Embedding_Variables} are $\cI_{00} = - 4$ and $\cR_{00} = 0$.
Altogether, the gauge-fixed Lagrangian \eqref{Lgf_2Der_2} becomes 
\begin{align}
\label{eq:L_2Ders_Minimal_Silly}
	\cL_{{\rm gf}, 2\partial}\rvert_{\rm minimal} &= - \frac{1}{2\kappa^2} \left( R + 6\g^2 \right) + F^0_{ab}F^{0ab} \, .
\end{align}
To match \cite{BenettiGenolini:2019jdz}, one then rescales (and relabels) the gauge field according to \eqref{eq:BlackCoffeeConventions}
\begin{align}
\label{eq:L_2Ders_Minimal}
\eqstar
	\cL_{{\rm gf}, 2\partial}\rvert_{\rm minimal} &= - \frac{1}{2\kappa^2} \left( R + 6\g^2 - F^2 \right) \, . 
\end{align}
The resulting theory has an $AdS_4$ vacuum with radius $\g^{-1}$. 

Restricting \eqref{Ldifference} to minimal gauged supergravity, after the map \eqref{eq:BlackCoffeeConventions}, gives 
\begin{equation}\label{diffellsminimal}
\eqstar
	\cL_{\rm diff} \rvert_{\rm minimal} = \frac{1}{2 \kappa^2} F_{ab} (*F)^{ab} = \frac{1}{\kappa^2} * (F \wedge F) \, .
\end{equation}
Since the term is topological, it doesn't affect the equations of motion solved around \eqref{eq:2Ders_aux}. This means that it is consistent to consider an arbitrary combination of \eqref{eq:L_2Ders_Minimal} and \eqref{diffellsminimal}:
\begin{equation}
\label{eq:L_2Ders_WithThetaTerm}
\eqstar
	(\cL_{{\rm gf},2\partial} + \ii \theta\cL_{\rm diff} )\rvert_{\rm minimal} = - \frac{1}{2\kappa^2} ( R + 6\g^2 - F^2) + \frac{\ii\theta}{\kappa^2} * (F \wedge F) \, .
\end{equation}
This theory has an on-shell action that is associated to the following equivariantly closed polyform constructed from conformal supergravity
\begin{align}
\label{eq:2Ders_On-Shell_WithThetaTerm}
	\kappa^2 \left( \Psi_{{\rm sum}} + \ii \theta \, \Psi_{{\rm diff}} \right) &= 
	(3 \g^2 \, \vol + F \wedge *F)
	+ (S \, F - P \, *F + \g U) - SP\nonumber\\
	&+\ii \theta\Big[ F \wedge F +(S \, *F - P \, F + \g \, *U)+\frac{1}{2}(S^2 + P^2) \Big] \,.
	\eqstar
\end{align}

The difference polyform $\kappa^2\Psi_{\rm diff}$, constructed from the (anti-)chiral forms \eqref{eqclosedactwo}, can similarly be compared with $2\kappa^2\Psi_{(F)}^2$, built from the vector multiplet polyform \eqref{fieldstrengthec}. In minimal gauged supergravity,
\begin{equation}
\eqstar
	\sqrt{2}\kappa\Psi_{(F)} = F - P \quad \Rightarrow \quad 2\kappa^2\Psi_{(F)}^2 = F \wedge F - 2 \, P F + P^2 \, .
\end{equation}
The two polyforms differ by an equivariantly exact term. Indeed, \eqref{eq:dxiflat_gf} gives
\begin{equation}
\eqstar
	\dd_\xi \xi^\flat = -  2 ( \g * U + S \, *F + P \, F ) - (S^2 - P^2) \, ,
\end{equation}
and so we have $\kappa^2\Psi_{\rm diff} = 2\kappa^2\Psi_{(F)}^2 - \frac{1}{2} \dd_\xi \xi^\flat$.
Thus $\kappa^2\Psi_{\rm diff}$ and $2\kappa^2\Psi_{(F)}^2$ agree in equivariant cohomology and give the same fixed point contributions to the BVAB integral.

This relation is also the $\theta$-dependent part of \eqref{eq:GaugeFixedPolyformExactness}. Including the $\theta$ term amounts to $\cF^\pm\to(1\pm\ii\theta)\cF^\pm$. For this deformation of the minimal theory, the covariant scalar derivatives vanish and $\cR_{00}=4\theta$, $L^0\widetilde L^0=1/8$, while $\Phi$ acquires $\ii\theta(F-P)^2$. The right hand side of \eqref{eq:GaugeFixedPolyformExactness} therefore reduces to $-\frac{\ii\theta}{2}\dd_\xi\xi^\flat$, reproducing the relation above.

The complex action \eqref{eq:L_2Ders_WithThetaTerm} was introduced in \cite{Choi:2020baw} (see also \cite{Bobev:2021oku}) 
and is relevant for the holographic study of $d=3$ SCFTs obtained by wrapping M5-branes on $\Sigma_3$ \cite{Gauntlett:2000ng}. Indeed, the $\theta$ term in the action arises when reducing $D=11$ supergravity on $S^4$ bundles over a hyperbolic three-manifold $\Sigma_3$ down to minimal gauged supergravity \cite{Donos:2010ax,Choi:2020baw,Genolini:2021qbi}. The $\theta$ coefficient is proportional to the (gravitational) Chern--Simons invariant of $\Sigma_3$ so that the on-shell action is proportional to a topological invariant, namely the complex hyperbolic volume of $\Sigma_3$. 
The on-shell action \eqref{eq:L_2Ders_WithThetaTerm} was localized in \cite{Genolini:2021qbi} using the methods introduced in \cite{BenettiGenolini:2019jdz}. Here we can see that the action and the localization result arises naturally when embedded in conformal supergravity and then using the BVAB theorem. Interestingly, when applying the BVAB theorem to the polyform \eqref{eq:2Ders_On-Shell_WithThetaTerm}, in order to be able to set to zero the contribution of the conformal boundary, we need to supplement the holographic renormalization counterterms that were used in \cite{BenettiGenolini:2019jdz, BenettiGenolini:2024lbj} with an additional boundary term for the Abelian gauge field. This is needed in order to preserve supersymmetry when taking the cut-off spacetime, and to make the result consistent with the action of $SL(2,\Z)$ on the dual SCFT \cite{Genolini:2021qbi}.
As in the comparison below \eqref{eq:IFP_GaugeFixed_Rescaled}, the conformal construction supplies the fixed point data, while identifying them with the full on-shell action uses this boundary prescription.

\subsection{Four-derivative theories gauge-fixed}\label{subsec:fourderivsgf}

Finally, we consider the four-derivative actions introduced in section \ref{sec:fourderivative}, and for simplicity we restrict to minimal gauged supergravity.
For metric and graviphoton fields satisfying the two-derivative equations, the auxiliary field values \eqref{eq:2Ders_aux} obtained in section~\ref{subsec:twoderiv} also solve the higher-derivative equations for the extra superconformal fields \cite{Bobev:2020egg,Bobev:2021oku}. We use this consistent solution branch when evaluating \eqref{2and4derivs}.
In the resulting Poincar\'e theory of the metric and graviphoton, \cite{Genolini:2021urf} showed that all supersymmetric solutions of the four-derivative equations are supersymmetric solutions of the two-derivative theory. This allowed them to extend the two-derivative on-shell action formula of \cite{BenettiGenolini:2019jdz} to four derivatives, confirming the conjecture of \cite{Bobev:2021oku}. 
We now show how to recover this result from our general formalism.

The fixed point set contributions to the on-shell action before gauge-fixing are given in \eqref{genclocresult2} and \eqref{eq:FourDerivatives_Bolts_v1}.  
For minimal gauged supergravity we have \eqref{eq:Fpm_Minimal}.
We also use \eqref{Rconstraint} which implies at a nut$_\mp$ we have
{$(b_1\pm b_2)=\pm2\varsigma\mathfrak{g}S_\mp$}. If we set $a_\mathbb{W}=\alpha_1/32$ and
$w' a_\mathbb{T}=\alpha_2$ then for nuts we immediately find
\begin{align}\label{genclocresult2min}
	I_\pm^\text{nuts} &=\sum_{\text{nuts  $\mp$}}
	\pm \frac{\pi }{2G_4\mathfrak{g}^2}\frac{(b_1\pm b_2)^2}{4b_1b_2}
		\mp 8\pi^2\alpha_1\frac{(b_1\mp b_2)^2}{b_1 b_2}
	\pm 8\pi^2\alpha_2\frac{(b_1\pm b_2)^2}{b_1 b_2}
	\,.
\end{align}
Similarly, for bolts setting $b_1=0$ and $b_2=b$ in \eqref{Rconstraint} we have 
$b=2\varsigma\mathfrak{g}S_\mp$. We can also eliminate $\mathfrak{p}^0$ from the bolt expression, by using
the constraint on the R-symmetry flux given in \eqref{rsymmfluxcond_ConformalSUGRA}, which for minimal gauged supergravity and
bolts$_\mp$ implies
\begin{align}
\label{rsymmfluxcond_ConformalSUGRA_Minimal}
 \mathfrak{p}^0_{\mp} =\frac{ \varsigma}{4\sqrt{2}\kappa \g} \int _{\Sigma_\mp} [  c_1(\cT) \pm c_1(\cN)] \, .
\end{align}
Using these results in \eqref{eq:FourDerivatives_Bolts_v1} then gives 
\begin{align}\label{blipbolts}
I^\text{bolts}_\pm &= \sum_{\text{bolts $\Sigma_\mp$}} \Bigg\{
 \frac{\pi}{2G_4\mathfrak{g}^2} \int_{\Sigma_\mp}\Big[\frac{1}{2}c_1(\mathcal{T})\pm \frac{1}{4}c_1(\mathcal{N})\Big]\nn \\
&\qquad +16\pi^2(\alpha_1+\alpha_2)\int_{\Sigma_\mp}c_1(\mathcal{T})
 \mp8\pi^2(\alpha_1-\alpha_2)\int_{\Sigma_\mp}c_1(\mathcal{N})\Bigg\}\,.
\end{align}
The expressions \eqref{genclocresult2min} and \eqref{blipbolts} agree with the four-derivative result of \cite{Genolini:2021urf} after setting $\g^2=L^{-2}$.

\section{Tensor multiplets}\label{sec:tensor}

In the last section we explained how hypermultiplets can be used as compensator multiplets in order to
obtain Poincar\'e supergravity theories. An alternative procedure uses tensor multiplets, also called linear multiplets.
In contrast to hypermultiplets, the tensor multiplets realise conformal supersymmetry off-shell which means
that supersymmetry is manifest, facilitating the construction of higher-derivative theories.

We first construct equivariantly closed forms for the tensor multiplet
and its BF coupling to a vector multiplet. These polyforms have recently
been derived in Lorentzian signature using a superform approach
\cite{Galli:2026lsl}. We then use a tensor multiplet as a compensator,
rederive the constraint \eqref{Rconstraint}, and show that its BF
Lagrangian and equivariant completion vanish on supersymmetric
configurations satisfying the compensator $G_\pm$- and $E$-equations.
Finally, in section~\ref{sec:FIequivariance} we discuss the role of the FI parameters in the equivariant structure. 

\subsection{Equivariantly closed forms}\label{sec:tensorequivariant}

The bosonic and fermionic field content of a tensor multiplet is given by \cite{deWit:2017cle}
\begin{align}
\text{Tensor multiplet:}\quad \{ L^{ij}, E_{\mu\nu}, G_\pm\}\,,\quad \{\varphi^i\}\, .
\end{align}
Here $L^{ij}=L^{(ij)}$ is an $SU(2)$ triplet satisfying
$(L^{ij})^*=L_{ij}\equiv\varepsilon_{ik}\varepsilon_{jl}L^{kl}$.
The matrix $L^i{}_j\equiv L^{ik}\varepsilon_{kj}$ is anti-Hermitian
and traceless; we also write $L_i{}^j\equiv\varepsilon_{ik}L^{kj}$.
The two-form $E$ and the scalars $G_\pm$ are real, and $\varphi^i$
is a symplectic Majorana spinor. The tensor gauge transformation is 
$E\to E+\dd a$, with one-form parameter $a$,
and the
gauge-invariant field strength is $H=\dd E$ locally.
The Weyl and $SO(1,1)$ weights can be found in table 4 of \cite{deWit:2017cle}.

For a bosonic configuration, the supersymmetry transformation of the fermion in the tensor multiplet
is 
\begin{align}\label{tensorino}
 \delta\varphi^i_\pm = -\ii\varepsilon_{jk}\slashed{D}L^{ij}\epsilon^k_\mp
 \pm \ii\slashed{H}\epsilon^i_\mp+G_\pm\epsilon^i_\pm
 +2L^{i}{}_k\eta^k_\pm\,,
\end{align}
where $\slashed{H}\equiv\frac{1}{3!}H_{\mu\nu\rho}\gamma^{\mu\nu\rho}$ and
$D_\mu L_{ij}=(\nabla_\mu-2b_\mu)L_{ij}-\mathcal V_\mu{}^k{}_{(i}L_{j)k}$.
On supersymmetric configurations, as shown in
appendix~\ref{sec:tensorappb}, we can define the polyform
\begin{align}\label{equivariantcompletionH}
 \Psi^H=H+2\ii L^{i}{}_j\cK_{+i}{}^j
       =H+2\ii L^{i}{}_j\cK_{-i}{}^j\,,
\end{align} 
which is equivariantly closed, $\dd_\xi\Psi^H=0$.
The second equality in \eqref{equivariantcompletionH} uses \eqref{eq:Identity_cKs}.

The Lagrangian four-form for coupling the tensor multiplet to a vector multiplet in
Euclidean signature is given locally by the BF-type expression \cite{deWit:2017cle}:
\begin{align}\label{LBF}
 \mathcal L_{\rm BF}[\mathbb V,T]\,\vol_4
 =\left(X_+G_++X_-G_--\tfrac12Y^{ij}L_{ij}\right)\vol_4
  +E\wedge F(W)\,,
\end{align}
where $F(W)=\dd W$ is the field strength for the vector multiplet $\mathbb V$,
with bosonic fields $(X_\pm,W_\mu,Y^{ij})$ as in \eqref{vectorcomponents}.\footnote{In \eqref{LBF}
we have corrected the sign of the term involving the $SU(2)_R$ triplet
scalars given in \cite{deWit:2017cle}, as per the footnotes in section~\ref{confsugra}.}

It is useful to first isolate the part independent of the gauge
potentials and its two-form completion:
\begin{align}\label{eq:BF_GaugeInvariantPolyform}
 \Phi^{(\mathrm{GI})}\equiv{}&
 \left(X_+G_++X_-G_--\tfrac12Y^{ij}L_{ij}\right)\vol_4
 +2\left(X_+L^i{}_j\Upsilon_{-i}{}^j
          +X_-L^i{}_j\Upsilon_{+i}{}^j\right)\,.
\end{align}
With $\Psi_{(F)}=F(W)+\Psi_{(F)0}$ and
$\Psi_{(F)0}=2(X_+S_--X_-S_+)$ as in \eqref{fieldstrengthec},
the identities in appendix~\ref{sec:tensorappb} give
\begin{align}\label{eq:BF_RelativeIdentity}
 \dd_\xi\Phi^{(\mathrm{GI})}=-\Psi^H\wedge\Psi_{(F)}\,,
 \qquad \dd_\xi\big(\Psi^H\wedge\Psi_{(F)}\big)=0\,.
\end{align}
These relations use supersymmetry alone, without field equations or
a global choice of tensor potential.\footnote{If $M$ admits an
equivariant five-dimensional filling with equivariantly closed extensions
of $\Psi^H$ and $\Psi_{(F)}$, this relation supplies relative equivariant
data, as in~\cite{BenettiGenolini:2026cdw}. Boundary fixed points would
require additional treatment: the localization formula in that reference
assumes that the vector field is nowhere zero on the boundary.}

For the global BF completion, we now
assume $[H]=0\in H^3_\mathrm{dR}(M)$ and take $E$ to be globally defined.
Equivariant closure of $\Psi^H$ implies $\mathcal L_\xi H=0$.
We further assume that $E$ can be chosen with $\mathcal L_\xi E=0$.
Then $\dd(\xi\hook E+\Psi^H_1)=0$.
Assuming that the de Rham class of this one-form vanishes, we define
a global function $\sigma$ by
\begin{align}\label{susygaugeeone}
 \dd\sigma\equiv\xi\hook E+\Psi^H_1\,.
\end{align}
Equivalently, $\dd_\xi(E+\sigma)=\Psi^H$, so $E+\sigma$ is
a global equivariant potential for $\Psi^H$.
Since $\xi\hook\Psi^H_1=0$, we also have
$\mathcal L_\xi\sigma=0$.
Under $E\to E+\dd a$, with $\mathcal L_\xi a=0$,
the function transforms as $\sigma\to\sigma-\xi\hook a$
up to an additive constant. A choice with $\sigma=0$, when possible,
is called the \emph{supersymmetric gauge for $E$}.\footnote{Smooth
gauge transformations preserve the relative values of $\sigma$ on
distinct fixed components. A global supersymmetric gauge therefore
requires these constants to agree.}

The identity \eqref{eq:BF_RelativeIdentity} then gives the closed
BF completion directly:
\begin{align}\label{equivarianttensor}
 \Psi_{\rm BF}\equiv{}&{\color{black}\Phi^{(\mathrm{GI})}
                  +(E+\sigma)\wedge\Psi_{(F)}}\nn\\
 ={}&\mathcal L_{\rm BF}\,\vol_4
 +\left[2\left(X_+L^i{}_j\Upsilon_{-i}{}^j
              +X_-L^i{}_j\Upsilon_{+i}{}^j\right)
        +E\Psi_{(F)0}+\sigma F(W)\right]\nonumber\\
& +\sigma\Psi_{(F)0}\,,
\end{align}
satisfying $\dd_\xi\Psi_{\rm BF}=0$.
In particular, $\Psi_{{\rm BF},0}=\sigma\Psi_{(F)0}$
vanishes in a supersymmetric gauge for $E$. The compensator
vanishing result below instead follows from supersymmetry together with
the equations of motion.

On a patch with an invariant vector potential,
$\mathcal L_\xi W=0$, we may also use the locally equivariantly
closed form
\begin{align}\label{PsiHA}
 \Psi_{\rm HW}\equiv{}&\Psi_{\rm BF}
                -\dd_\xi(W\wedge E+\sigma W)\nn\\
 ={}&\left(X_+G_++X_-G_--\tfrac12Y^{ij}L_{ij}\right)\vol_4
       -H\wedge W
       +2\left(X_+L^i{}_j\Upsilon_{-i}{}^j
              +X_-L^i{}_j\Upsilon_{+i}{}^j\right)\nn\\
 &-\Psi^H_1\wedge W
       +E\left(\Psi_{(F)0}+\xi\hook W\right)
       +\sigma\left(\Psi_{(F)0}+\xi\hook W\right)\,.
\end{align}
The polyform $W\wedge E+\sigma W$ in \eqref{PsiHA} is invariant under $\xi$.
Since $\dd_\xi^2=-\mathcal L_\xi$, subtracting its $\dd_\xi$ derivative preserves equivariant closure.
This change is globally equivariantly exact provided this polyform is globally defined. In supersymmetric gauges for both $E$ and $W$,
\eqref{PsiHA} reduces to the form obtained in Lorentzian signature
in \cite{Galli:2026lsl}. Since the supersymmetric gauge for $W$
is generally singular at fixed sets, we will use \eqref{equivarianttensor}
for localization.

\subsection{Tensor multiplet compensator}\label{sec:tensorcomp}

We now take a single tensor multiplet as compensator, with
\begin{align}
\ell\equiv\sqrt{L^{ij}L_{ij}}>0\,.
\end{align}
To construct its Lagrangian using the BF coupling \eqref{LBF}, we first
build an off-shell composite vector multiplet $\mathbb V(T)$ from the
tensor multiplet \cite{deWit:2006gn}. Its bosonic fields are
$(X^{\rm T}_\pm,W^{\rm T}_\mu,Y^{{\rm T}\,ij})$, corresponding to
\eqref{vectorcomponents}. In the K-gauge \eqref{Kgauge}, we choose
their normalization so that their expressions in our Euclidean conventions are 
\begin{align}\label{eq:TensorCompositeFields}
 X^{\rm T}_\pm&=\ell^{-1}G_\mp\,,\nn\\
 F_{\rm T}&=\dd W^{\rm T}
 =\dd\left(2\ell^{-1}*H-\ell^{-1}\mathcal V^i{}_jL_i{}^j\right)
 +\ell^{-3}L^{ij}\varepsilon^{kl}\dd L_{ik}\wedge\dd L_{jl}\,,\nn\\
 Y^{\rm T}_{ij}&=-\frac{2}{\ell}\left[
 \cD^\mu\cD_\mu L_{ij}+\left(-\frac{1}{3} R+D\right)L_{ij}\right]
 +\frac{2L_{ij}}{\ell^3}\left(
 G_+G_-+\frac1{3!}H_{\mu\nu\rho}H^{\mu\nu\rho}\right)\nn\\
 &\quad
 +\frac{2L^{kl}}{\ell^3}\left[
 \cD_\mu L_{ik}\cD^\mu L_{jl}
 -2\varepsilon_{k(i}\cD_\mu L_{j)l}(*H)^\mu\right]\,.
\end{align}
Here $\cD_\mu L_{ij}=\partial_\mu L_{ij}
-\mathcal V_\mu{}^k{}_{(i}L_{j)k}$, since $b_\mu=0$.
The full field strength $F_{\rm T}$ is gauge-invariant and specifies
$W^{\rm T}$ locally; the separate terms in the  expression given depend
on the local $SU(2)$ frame.

Substituting $\mathbb V(T)$ for the vector multiplet in \eqref{LBF}
gives the improved tensor multiplet Lagrangian. We define it by the
BF density itself,
\begin{align}\label{eq:TensorBFDefinition}
 \mathcal L_T\,\vol_4
 \equiv\mathcal L_{\rm BF}[\mathbb V(T),T]\,\vol_4\,,
\end{align}
where, locally, 
\begin{align}\label{eq:TensorBulkLagrangian}
 \mathcal L_T\,\vol_4
 ={}&\left[\frac{1}{3!\ell}H_{\mu\nu\rho}H^{\mu\nu\rho}
       +\ell^{-1}G_+G_-
       -\frac{1}{2\ell}\cD_\mu L_{ij}\cD^\mu L^{ij}
       +\ell\left(-\frac13R+D\right)\right]\vol_4\nn\\
 &-\ell^{-1}\mathcal V^i{}_jL_i{}^j\wedge H
  +\ell^{-3}L^{ij}\varepsilon^{kl}E\wedge\dd L_{ik}\wedge\dd L_{jl}\nn\\
 &+\dd\left[-*\dd\ell
       +E\wedge\left(2\ell^{-1}*H
             -\ell^{-1}\mathcal V^i{}_jL_i{}^j\right)\right]\,.
\end{align}
The three-form in the last line need not be globally defined, since
it depends on the local $SU(2)$ frame. We use the BF definition
\eqref{eq:TensorBFDefinition}, \eqref{eq:TensorBulkLagrangian} with the total derivative, in all
equivariant forms below. 

We now add the BF coupling to the FI combination of vector multiplets, 
\begin{align}\label{Lcompensator}
 \mathcal L_{\rm comp}\,\vol_4
 ={}&\mathcal L_T\,\vol_4
 +\alpha\left[\zeta_I\left(X^I_+G_++X^I_-G_-
                   -\tfrac12Y^{Iij}L_{ij}\right)\vol_4
                   +E\wedge\zeta_I F^I\right]\nn\\
 ={}&\mathcal L_{\rm BF}[\mathbb V_{\rm eff},T]\,\vol_4\,,
\end{align}
where $\alpha$ is a constant whose normalization is fixed below, and
\begin{align}\label{eq:TensorEffectiveMultiplet}
 \mathbb V_{\rm eff}\equiv\mathbb V(T)+\alpha\zeta_I\mathbb V^I\,.
\end{align}
This coupling leaves the
tensor multiplet neutral under the vector gauge transformations,
with covariant derivative as above. We may add
\eqref{Lcompensator} to the chiral actions of section~\ref{locaction};
in the following, these are assumed to have no additional dependence
on the tensor multiplet.

For gauge fixing, we use the dilatation symmetry to make $\ell$
constant and choose the local $SU(2)$ frame so that
\begin{align}\label{Lgauge}
 L^i{}_j=\frac{\ell}{\sqrt2}\mskip2mu t^i{}_j\,,\qquad \text{constant $\ell$}\,,
\end{align}
where $t^2=-1_{2\times2}$ and $\mathrm{Tr}(t^2)=-2$.
This leaves the $U(1)$ subgroup generated by $t$ unfixed.
At two derivatives the $D$-equation gives $N=\ell$, so
$\ell=\kappa^{-2}$ gives the Einstein term $-R/(2\kappa^2)$,
in agreement with section~\ref{subsec:twoderiv}.

The equation of motion for $G_\pm$ using \eqref{Lcompensator} sets
\begin{align}\label{GEOM}
 G_\mp=-\alpha\ell\mskip2mu\zeta_I X^I_\pm\,.
\end{align}
Returning to the tensorino equation \eqref{tensorino}, we examine it
at a fixed point of $\pm$ chirality. Since $\epsilon^i_\mp=0$, we obtain
\begin{align}
 \text{At fixed point $\pm$:}\qquad
 \eta^i_\pm
 =\frac{1}{\sqrt2\ell}G_\pm t^i{}_j\epsilon^j_\pm
 =-\frac{\alpha}{\sqrt2}\zeta_I X^I_\mp t^i{}_j\epsilon^j_\pm\,,
\end{align}
where we used \eqref{Lgauge} and then \eqref{GEOM}.
Substituting into \eqref{dxifllatappendix} gives
\begin{align}
 (\dd\xi^\flat|_\pm)^\mp
 =\mp\sqrt2\alpha\zeta_I X^I_\mp t^i{}_j\Upsilon_{\pm i}{}^j\,.
\end{align}
Matching the normalization of the FI parameters to the
hypermultiplet fixed point relation \eqref{eq:HyperFixedPointEta} fixes
\begin{align}
 \alpha=-2\sqrt2\,.
\end{align}
The derivation of the weight constraint \eqref{Rconstraint}
then proceeds as for the hypermultiplet.

Here and below, the label ``eff'' denotes components of the
effective vector multiplet $\mathbb V_{\rm eff}$ defined in
\eqref{eq:TensorEffectiveMultiplet}, with the sum taken componentwise.
The equation of motion for $E$ from \eqref{Lcompensator} is
$F_{\rm eff}=F_{\rm T}+\alpha\zeta_I F^I=0$.
Writing $v\equiv-\mathcal V^i{}_j t^j{}_i$, in the gauge
\eqref{Lgauge} it becomes
\begin{align}\label{Vtensorgauge}
 0=F_{\rm eff}
 =\dd\left(2\ell^{-1}*H-\frac{v}{\sqrt2}
                   +\alpha\zeta_I W^I\right)\,.
\end{align}
Thus the relation between the residual $U(1)$ connection and the FI
gauge field includes the $*H$ term and determines the connections only
up to a closed one-form. At two derivatives the remaining
$\mathcal V$-equations set $H=0$ and $\cD L^{ij}=0$, locally
recovering \eqref{eq:2Ders_aux} up to residual gauge transformations
and flat connection data. Higher-derivative terms generally modify
the $\mathcal V$-equations, so $H=0$ cannot be imposed in general.

Finally, consider the full compensator contribution to localization.
Equations \eqref{GEOM}, \eqref{Vtensorgauge}, together with
\eqref{eq:TensorCompositeFields}, give
\begin{align}\label{eq:TensorEffectiveEquations}
 X^{\rm eff}_\pm=\ell^{-1}G_\mp+\alpha\zeta_I X^I_\pm=0\,,
 \qquad F_{\rm eff}=0\,.
\end{align}
The composite vector multiplet is supersymmetric whenever the tensor
and Weyl multiplets are supersymmetric. Its effective gaugino equation
\eqref{vmsusytransf} therefore reduces to
\begin{align}
 0=\delta\Omega^{i}_{\pm,\rm eff}
   =\varepsilon_{kj}Y_{\rm eff}^{ik}\epsilon^j_\pm\,.
\end{align}
Contracting with $\bar\epsilon_{l\pm}$ and using the scalar bilinear
identity in \eqref{eq:hyperbilinearequations} yields
$S_\pm\varepsilon_{kl}Y_{\rm eff}^{ik}=0$.
Hence $Y_{\rm eff}^{ij}=0$ wherever the supersymmetry spinor is
non-zero, and everywhere by continuity, as in
appendix~\ref{app:hypervanishing}.

Every component of the BF density and its completion
\eqref{equivarianttensor}, evaluated with $\mathbb V_{\rm eff}$,
therefore vanishes: 
\begin{align}\label{eq:TensorCompensatorVanishing}
 \mathcal L_{\rm comp}=0\,,\qquad
 \Psi_{\rm comp}=0\,.
\end{align}
This holds on bosonic supersymmetric configurations satisfying the
$G_\pm$- and $E$-equations, for any $\sigma$ in the global construction
of section~\ref{sec:tensorequivariant}.
The pointwise statement uses the BF representative specified in
\eqref{eq:TensorBFDefinition}.
Consequently the compensator gives no nut or bolt contribution, and
the fixed point contributions come from the chiral Lagrangians
$\mathcal L_\pm$ of section~\ref{locaction}.

The hypermultiplet compensator of section~\ref{subsec:hyper}
is an on-shell representation; its scalar equations of motion, and
hence the pointwise vanishing of $\cL_H$, follow from supersymmetry
(appendix~\ref{app:hypervanishing}). The tensor multiplet's supersymmetry
algebra closes off shell, but the vanishing result \eqref{eq:TensorCompensatorVanishing}
additionally uses the $G_\pm$- and $E$-equations. Under these assumptions,
its explicitly constructed BF equivariant completion vanishes, whereas
for the hypermultiplet we choose the zero completion on the supersymmetric
locus.

\subsection{Fayet--Iliopoulos parameters and equivariance}
\label{sec:FIequivariance}

For both choices of compensating multiplet, the FI parameters $\zeta_I$ enter through the moment map of a gauged isometry, which becomes constant after gauge-fixing (as reviewed in e.g. \cite{deWit:1999fp,fvpbook,Lauria:2020rhc}).
In this section we follow the moment map through the construction of section~\ref{confsugra}.
This clarifies the origin of the form taken by the R-symmetry polyforms after gauge-fixing, and why the field strengths and their duals behave differently.
We restrict our considerations to the two-derivative theory with the hypermultiplet compensator, though we add comments on the tensor multiplet where it clarifies the picture.

As introduced in section \ref{subsec:hyper}, the scalars $A_i{}^\alpha$ of the compensator hypermultiplet parametrize a flat hyperK\"ahler cone. 
Its complex structures are rotated by the $SU(2)$ R-symmetry, which acts on the index $i$, while the $U(1)$ generated by $t$ acts on the index $\alpha$ and preserves them. The moment map of this $U(1)$ is the triplet
\begin{align}\label{eq:CompensatorMomentMap}
\mu_{ij}=A_i{}^\alpha\Omega_{\alpha\beta}t^\beta{}_\gamma A_j{}^\gamma\,,
\end{align}
and the covariant derivative \eqref{eq:cDAhyper} gauges the isometry with the combination $\zeta_IW^I$ of the vector multiplet gauge fields. 
In the tensor multiplet formulation of section~\ref{sec:tensorcomp}, the compensator is neutral under the vector multiplet gauge transformations, and the FI parameters enter instead through the BF coupling \eqref{Lcompensator}. There $L^{ij}$, fixed by \eqref{Lgauge}, plays the role of the moment map, and the tensor multiplet can be viewed as the current multiplet of the gauged symmetry, with the moment map as its lowest component and $*H$ as the current.

The V- and D-gauges \eqref{eq:Gauge_Fixing_VD} freeze $A_i{}^\alpha=\sqrt{\chi_H}\,\delta_i^\alpha$ and identify the two indices, relating the $U(1)$ and $SU(2)$.
In particular, in this gauge $\mu_{ij}=2\kappa^{-2}\varepsilon_{ik}t^k{}_j$ is constant.
Via the equations of motion, \eqref{eq:2Ders_aux}, it determines the composite R-symmetry connection $\cV=-2\zeta_IW^I\,t$ and the auxiliary fields $Y^I_{ij}=2N^{-1|IJ}\zeta_J\,\mu_{ij}$; via the hyperino equation, it determines \eqref{eq:GaugeFixingS_Spinors}, $\eta^i_\pm=2\zeta_IX^I_\mp t^i{}_j\epsilon^j_\pm$.
Thus, the gauged $U(1)$ acts as an R-symmetry, and the supersymmetry parameters become charged under $\zeta_IW^I$.

The mixed bilinears \eqref{defMixedBilin}, which define the lift of $\xi$ to the R-symmetry bundles in section~\ref{sec:WeylEquivariant}, are built from $\epsilon^i$ and $\eta^i$, so they are determined everywhere on spacetime. 
In particular, using $\bar\epsilon_{j\pm}\epsilon^i_\pm=\frac12S_\pm\delta_j{}^i$ from \eqref{eq:hyperbilinearequations}, we find $\bar\epsilon_j\gamma_5\eta^i=-\frac12\zeta_I\Psi^I_{(F)0}\,t^i{}_j$, and since $t$ is traceless
\begin{align}\label{eq:ThetaGlobal}
\BilinearConf=\BilinearSO=0\,,\qquad \BilinearSU{i}{j}=-2\zeta_I\Psi^I_{(F)0}\,t^i{}_j\,.
\end{align}
This extends \eqref{ThetaFIzeroForm} from the fixed point set to all of $M$. 
In the Poincar\'e formulation, $\bL_\xi\epsilon^i=0$ then corresponds to equation~(3.9) of \cite{BenettiGenolini:2024lbj}, which states that the spinorial Lie derivative of the Killing spinor along $\xi$ is an R-symmetry rotation whose parameter involves both the FI-weighted combination of the gauge moment maps and the contraction of the R-symmetry gauge field with $\xi$. Combining \eqref{eq:ThetaGlobal} with $R(\cV)=-2\zeta_I F^I(W)t$ then gives 
\begin{align}\label{eq:PsiSUFI}
\PsiSU=-2\zeta_I\Psi^I_{(F)}\,t\,.
\end{align}
The equivariant $SU(2)$ curvature is therefore the FI-weighted combination of the equivariant curvatures of the vector multiplets.

This identification has a geometric origin. 
On the hypermultiplet scalar manifold, the hyperK\"ahler forms $\omega_{ij} \equiv  \Omega_{\alpha\beta}\,\dd A_i{}^\alpha\wedge\dd A_j{}^\beta$ and the moment maps \eqref{eq:CompensatorMomentMap} combine into an equivariantly closed class $\omega_{ij}-\zeta_I\Lambda^I\mu_{ij}$, where $\Lambda^I$ are the coordinates on the Lie algebra of the gauge group $G=U(1)^{n_v+1}$. 
The constant FI parameters themselves define an element of
$(\mathrm{Lie}\mskip1mu(G)^*)^G\cong H^2_G(\mathrm{pt};\mathbb R)$. 
On spacetime, the equivariant curvatures $\Psi^I_{(F)}=F^I(W)+\Psi^I_{(F)0}$ of \eqref{fieldstrengthec} describe the lift of $\xi$ to the gauge bundles. 
The equivariant extension of the Chern--Weil map then substitutes $\Lambda^I\to\Psi^I_{(F)}$ and pulls the class back along the compensator. 
Since $\cD_\mu A_i{}^\alpha = 0$, the pullback of $\omega_{ij}$ vanishes and $\mu_{ij}$ is constant, so
\begin{equation}
\omega_{ij}-\zeta_I\Lambda^I\mu_{ij}\ \longmapsto\ - \zeta_I\Psi^I_{(F)}\,\mu_{ij}= - 2\kappa^{-2}\zeta_I\Psi^I_{(F)}\,\varepsilon_{ik}t^k{}_j\,,
\end{equation}
which, after identifying the two indices due to the gauge-fixing, is proportional to \eqref{eq:PsiSUFI}. 
Its two-form part is proportional to $R(\cV)$, and its zero-form part to $\Theta$. The latter is therefore a product of two moment maps: that of the gauged isometry on the hyperK\"ahler cone, reduced to the FI parameters, and those of $\xi$ on the gauge bundles, the bilinears $\Psi^I_{(F)0}$. The equivariant closure of $\PsiSU$ is guaranteed by supersymmetry, \eqref{eq:WeylEquivariantClosure}, and the Chern--Weil map explains its form after gauge-fixing. 
Two consequences were used earlier. At a nut, \eqref{eq:PsiSUFI} together with \eqref{LxiFP} gives the constraint \eqref{Rconstraint} on the weights, and inverting it produces the overall inverse powers of the FI parameters in the localized action, as in \eqref{genclocresult2min}. On a bolt, the cohomological counterpart of \eqref{eq:PsiSUFI} is the relation $[r]=-2[\zeta_IF^I]$ that gives \eqref{rsymmfluxcond_ConformalSUGRA}.

Finally, the gauging breaks electric-magnetic duality, because it singles out the electric frame defined by $\zeta_I$. Consequently, $F^I$ and their duals $G_I$ behave differently.
Each $F^I$ has the equivariant completion \eqref{fieldstrengthec} off-shell: $\diff F^I=0$ is a Bianchi identity, and $\Psi^I_{(F)0}$ is the moment map of the lift of $\xi$ to the gauge bundle, which exists because the supersymmetry spinors are invariant under the lifted action, \eqref{LxiEpsilonZero}. The $G_I$ are closed only on-shell, where the Maxwell equations express the conservation of the current of the gauged symmetry, and the equivariant version of these equations involves the equivariant extension of that current. 
At two derivatives the current vanishes on supersymmetric backgrounds (as above), but its equivariant extension does not, since its lowest component is the constant moment map.

In the hypermultiplet formulation, this is visible in \eqref{appblemma}. The term $-\ii Y^{ik}\varepsilon_{kj}\cK_{+i}{}^j$ appears with the same sign in both relations, so it cancels in their difference, giving \eqref{fieldstrengthec} for any $Y^{ij}$, and doubles in their sum, given at the end of appendix~\ref{app:vectors}. 
On-shell, $Y^{ij}$ is the moment map described above, and the contraction with $t$ turns $\cK_{+i}{}^j$ into the one-form bilinear $K$ of section~\ref{subsec:twoderiv_Spinors}.

In the tensor multiplet formulation, varying $W^I$ in the BF coupling $\alpha\zeta_IE\wedge F^I$ of \eqref{Lcompensator} sources the equation for $G_I$ with $\alpha\zeta_IH$. At two derivatives $H=0$, but in the gauge \eqref{Lgauge} the polyform \eqref{equivariantcompletionH} is $\Psi^H=\Psi^H_1=-\frac{\ell}{\sqrt2}K\neq0$. 

Note that in both formulations the obstruction is
proportional to $\zeta_I$. In the hypermultiplet
formulation this can be seen by applying
\eqref{eq:scalar bilinear general chiral} to the
weight one chiral multiplets with bottom components
$\cF^\pm_I$: adding the two relations gives a term
proportional to $N_{IJ}Y^{Jij}$, which by
\eqref{eq:2Ders_aux} is proportional to $\zeta_I$. 
Consequently, linear combinations $v^I G_I$ with
constant $v^I$ satisfying $v^I\zeta_I=0$ admit
equivariant completions constructed locally from the
supergravity fields. 

In contrast, in ungauged supergravity $Y^{ij}$ vanishes on-shell, and both $F^I$ and $G_I$ have local equivariant completions, in agreement with \cite{Galli:2026lsl,Bobev:2026ije}; with charged hypermultiplets, the charged matter in the Maxwell equation similarly prevents the action polyform from splitting into two equivariantly closed forms \cite{BenettiGenolini:2024kyy}.
If $K=\diff y$, a completion of $G_I$ exists but involves $y$, which is proportional to the function $\sigma$ of \eqref{susygaugeeone} with $E=0$; in minimal gauged supergravity this is the electric potential of \cite{BenettiGenolini:2019jdz}, which is a priori only locally defined. Consequently, the magnetic fluxes $\mathfrak{p}^I$
are determined by fixed point data through the gluing
rules of section~\ref{sec:glue}, while electric charges
in the directions for which the obstruction does not
vanish also require boundary data.

These steps can be most easily seen in minimal gauged supergravity. In the conventions of section~\ref{subsec:ThetaTerms}, with \eqref{eq:Fpm_Minimal}, both $\g$-dependent terms of the Killing spinor equation come from the moment map: the gravitino charge $-\ii\g A_\mu\epsilon$ from $\cV=-2\zeta_0W^0t$, and the term $\frac12\g\gamma_\mu\epsilon$ from $\eta=\g\,t\,\epsilon$. 
As mentioned above, the gauge field curvature and its dual behave differently, as they satisfy, respectively \cite{BenettiGenolini:2019jdz}
\begin{equation}
\label{eq:MinimalDualObstruction}
\eqstar
	\diff_\xi(F-P) = 0 \, , \qquad \diff_\xi(*F+S) = -\g K \, .
\end{equation}
The obstruction comes from the term $\frac12\g\gamma_\mu\epsilon$, which cancels in $\partial_\mu P$ and combines in $\partial_\mu S$: this is the minimal case version of the $Y$-term mechanism.
We can also rewrite the on-shell polyform \eqref{eq:2Ders_On-Shell_WithThetaTerm} of \cite{BenettiGenolini:2023kxp} with a different regrouping, to make the compensation of the obstruction \eqref{eq:MinimalDualObstruction} clearer
\begin{align}\label{eq:MinimalSumDecomposition}
\kappa^2\Psi_{\rm sum}&=(F-P)\wedge(*F+S)+\g\,(U+3\g\,\vol)\,, \nn\\
\eqstar
\diff_\xi(U+3\g\,\vol)&=(F-P)\wedge K\,.
\end{align}
Finally, \eqref{eq:PsiSUFI} becomes $\PsiSU=-2\g(F-P)\,t$, so at a nut of chirality $\pm$, where $P^2=S^2$, one has $\Tr\Theta^2=-8\g^2S^2=-2(b_1\mp b_2)^2$; inverting this relation produces the factor $1/\g^2$ in \eqref{genclocresult2min}.

\section{Examples}\label{sec:examples}

In this section we illustrate our general results with two holographic
applications to higher-derivative supergravity. We first
consider the supersymmetric $\Omega\mathbb H^4$ background,
for which the higher-derivative action was evaluated directly
in \cite{Hristov:2022plc}. We show that the same result
follows immediately from our localization formula, using
only the data at a single nut. We then turn to the
gravitational dual of ABJM theory, and use the higher-derivative prepotential to evaluate the contributions from
bolts. We compare these with the large $N$ expansion of
the ABJM partition function on smooth Seifert manifolds.

\subsection{$\Omega\mathbb H^4$ background}\label{sec:omega}
The $\Omega\mathbb H^4$ background of~\cite{Martelli:2011fu} is a
supersymmetric solution of two-derivative minimal gauged supergravity,
with a hyperbolic metric and an anti-self-dual graviphoton instanton.
Hristov~\cite{Hristov:2022plc} embedded it in conformal supergravity with
vector multiplets and a gauged compensating hypermultiplet, and evaluated
its higher derivative off-shell action directly. We first give the
background and outline this calculation, before recovering the answer
simply from our general fixed point formula. We use our conventions
throughout: the FI parameters of \cite{Hristov:2022plc} are $g_I=2\zeta_I$, while our Weyl-squared and T-log lowest
components are $64$ and $2$ times those of~\cite{Hristov:2022plc},
respectively. We also correct the normalization of the vector
potentials and tensor field given in \cite{Hristov:2022plc}, as explained below.

Take $b_1,b_2>0$, $r\geq0$, $0\leq\theta\leq\pi/2$ and
$\varphi_1,\varphi_2$ of period $2\pi$. The metric is the maximally symmetric metric on $\mathbb H^4$:
\begin{align}\label{eq:OmegaMetric}
 \diff s^2&=\frac{\diff r^2}{1+r^2/L^2}
 +r^2\big(\diff\theta^2+\cos^2\theta\,\diff\varphi_1^2
                    +\sin^2\theta\,\diff\varphi_2^2\big)\,,
\end{align}
and we choose an orientation $\diff r\wedge\diff\varphi_1\wedge\diff\theta
\wedge\diff\varphi_2$. In a gauge regular at the origin and both axes,
the vector potentials are
\begin{align}\label{eq:OmegaPotential}
 W^I=LX^I\Bigg[&\left(1-\frac{b_1+b_2\sqrt{1+r^2/L^2}}{\sqrt\Xi}\right)
 \diff\varphi_1
 +\left(1-\frac{b_2+b_1\sqrt{1+r^2/L^2}}{\sqrt\Xi}\right)
 \diff\varphi_2\Bigg]\,,
\end{align}
where
 \begin{align}
 \Xi(r,\theta)&=\big(b_1+b_2\sqrt{1+r^2/L^2}\big)^2\sin^2\theta
 +\big(b_2+b_1\sqrt{1+r^2/L^2}\big)^2\cos^2\theta\,.
\end{align}
Choosing a flat compensator frame with $t=\ii\sigma_3$ and the D- and V-gauges
\eqref{eq:Gauge_Fixing_VD}, the remaining bosonic fields are
\begin{align}\label{eq:OmegaFields}
 &X_+^I=X_-^I=X^I=\text{constant}\,,\qquad
 2\zeta_I X^I=L^{-1}\,,\nn\\
 &F^I=\diff W^I=\tfrac14X^I T^-\,,\qquad T^+=0\,,\qquad
 Y^I_{ij}=\frac{2\ii X^I}{L}\varepsilon_{ik}(\sigma_3)^k{}_j\,,\nn\\
 &\cV^i{}_j=-2\ii\zeta_IW^I(\sigma_3)^i{}_j\,,\qquad
 A_i{}^\alpha=\sqrt{2}\kappa^{-1}\delta_i{}^\alpha\,,\qquad
 D=A_\mu=b_\mu=0\,.
\end{align}
This is the background summarized in (2.58) of~\cite{Hristov:2022plc},
translated to our conventions as above and with the normalization of $W^I$ and $T^-$
corrected.\footnote{This correction is already required in the
conventions of~\cite{Hristov:2022plc}: the Killing spinor equation contains
$g_IW^I/2$, so matching the graviphoton coupling in~\cite{Martelli:2011fu}
requires doubling the $W^I$ and $T^-$ given in (2.53) and (2.51),
respectively, including the $T^-$ repeated in (2.58). This is independent
of the convention changes above. Our potential \eqref{eq:OmegaPotential}
also includes the flat shift $LX^I(\diff\varphi_1+\diff\varphi_2)$ to give
a regular gauge.}
Together, \eqref{eq:OmegaMetric}--\eqref{eq:OmegaFields}
define an off-shell  supersymmetric configuration for any constants $X^I$
satisfying the supersymmetry constraint $2\zeta_I X^I=L^{-1}$.
The supersymmetry vector is
$\xi=b_1\partial_{\varphi_1}+b_2\partial_{\varphi_2}$; it has a single
negative chirality nut at $r=0$ on $M\cong\mathbb R^4$.
The tensor determined by \eqref{eq:OmegaFields} is anti-self-dual and obeys
\begin{align}\label{eq:OmegaTensorNorm}
 (T^-)^2\equiv T^-_{ab}T^{-ab}=\frac{64(b_1^2-b_2^2)^2}{L^2\Xi^2}\,.
\end{align}

The T-log multiplet is
constructed from the weight one multiplet with lowest component
$2\zeta_I X_\mp^I$. On this background,
$A_+|_{\mathbb W^2_+}=(T^-)^2$,
$A_-|_{\mathbb W^2_-}=0$, and $A_\pm|_{\mathbb T_\pm}=2/L^2$.
As in~\cite{Hristov:2022plc}, we take a common function $\cF$ defining
the chiral and anti-chiral prepotentials:
\begin{align}\label{eq:OmegaPrepotential}
 \cF^\pm\big(X_\pm^I,A_\pm|_{\mathbb W^2_\pm},A_\pm|_{\mathbb T_\pm}\big)
 =\sum_{m,n\geq0} F^{(m,n)}(X_\pm^I)
 (A_\pm|_{\mathbb W^2_\pm})^m(A_\pm|_{\mathbb T_\pm})^n\,.
\end{align}
Here $F^{(m,n)}$ has degree $2(1-m-n)$ in $X^I$; the values of
$\cF^+$ and $\cF^-$ on the background need not coincide.

The hypermultiplet compensator Lagrangian vanishes on this
supersymmetric background, $\cL_H=0$, as discussed in
section~\ref{subsec:hyper}.
Substituting the above results into
\eqref{Lgf}, with $\cL_\pm$ given by \eqref{Lpm}, gives the
following form of (3.34) of~\cite{Hristov:2022plc}:
\begin{align}\label{eq:LOmegaH4}
 \cL\big|_{\Omega\mathbb H^4}
 &=\left(\frac{12}{L^2}+\frac{(T^-)^2}{32}\right)
 \sum_{n\geq0}\left(\frac2{L^2}\right)^n F^{(0,n)}\nn\\
 &\quad+\frac2{L^2}\sum_{m\geq1,\,n\geq0}
 \left(\frac2{L^2}\right)^n F^{(m,n)}
 (1-2m)(3-4m)\big[(T^-)^2\big]^m\,.
\end{align}
The coefficient functions are evaluated at the constant $X^I$.
The non-constant terms can be integrated using
\eqref{eq:OmegaTensorNorm}; the angular integral followed by the radial
integral gives, for every integer $m\geq1$,
\begin{align}\label{eq:TintHristov}
 \int_{\Omega\mathbb H^4}\big[(T^-)^2\big]^m\vol_4
 =\frac{2\pi^2\,64^m L^{4-2m}}{(2m-1)(4m-3)}
 \frac{(b_1-b_2)^{2m}}{b_1b_2(b_1+b_2)^{2m-2}}\,.
\end{align}
These integrals converge because $(T^-)^2=O(r^{-4})$ at infinity.

Only the constant term in \eqref{eq:LOmegaH4}, equal to
$3\cF(2X^I;0,8L^{-2})/L^2$, requires subtraction.
Hristov uses just the usual Gibbons--Hawking--York term and the volume and
intrinsic curvature counterterms, multiplied by this constant
prepotential factor. At a radial cut-off, his prescription (3.26)
becomes in our conventions 
\begin{align}\label{eq:OmegaBoundaryTerms}
 I_{\rm bdry}=-\int_{\partial M}\cF(2X^I;0,8L^{-2})
 \left(K-\frac2L{}-\frac L2R[h]\right)\vol_3\,.
\end{align}
Here $K=\nabla_\mu n^\mu$ for the outward unit normal and $R[h]$ uses
our curvature convention, so  $R[h]=6/r^2$ on the cut-off sphere.
The constant bulk term together with \eqref{eq:OmegaBoundaryTerms}
has limit $4\pi^2\cF(2LX^I;0,8)$.
Integrating the remaining terms using \eqref{eq:TintHristov} and
recombining the series by homogeneity then gives
\begin{align}\label{eq:IrenHristov}
 I^{\rm ren}_{\Omega\mathbb H^4}
 =\frac{4\pi^2}{b_1b_2}\cF\big((b_1+b_2)LX^I;
 64(b_1-b_2)^2,2(b_1+b_2)^2\big)\,.
\end{align}
This is the finite off-shell action in the boundary prescription
of~\cite{Hristov:2022plc}.

For the fixed point calculation using our techniques, the input is simply the existence
of this supersymmetric background on $\mathbb R^4$, its single
negative chirality nut with weights $b_1,b_2$, and the constant scalar
data in \eqref{eq:OmegaFields}. The hypermultiplet contributes zero,
as explained in section~\ref{subsec:hyper}.
At the nut, \eqref{Rconstraint} fixes the required scalar bilinear:
\begin{align}\label{eq:OmegaNutScalar}
 b_1+b_2=4\varsigma\zeta_I X^I S_-
 =\frac{2\varsigma}{L}S_-\,,\qquad
 S_-=\frac L2(b_1+b_2)\,,
\end{align}
where positivity fixes $\varsigma=+1$.
Our formula \eqref{genclocresult} with $w'=1$ therefore immediately gives
\begin{align}\label{eq:OmegaFixedPoint}
 I^{\rm FP}_{\Omega\mathbb H^4}
 &=\frac{16\pi^2}{b_1b_2}\cF\Big(\tfrac12(b_1+b_2)LX^I;
 16(b_1-b_2)^2,\tfrac12(b_1+b_2)^2\Big)\nn\\
 &=I^{\rm ren}_{\Omega\mathbb H^4}\,,
\end{align}
where the last equality follows by weighted homogeneity.
Thus the fixed point formula reproduces the dependence on the weights
and scalar parameters at every derivative order, without the component
substitution or integration above. In \eqref{fptplusbdy}, this agreement
means that the BVAB boundary contribution cancels against
\eqref{eq:OmegaBoundaryTerms}. In the round limit $b_1=b_2$, the
Weyl-squared argument vanishes and both results reduce to
$4\pi^2\cF(2LX^I;0,8)$.

\subsection{ABJM example}\label{sec:abjmex}
 We next apply our results to the gravitational dual of ABJM theory \cite{Aharony:2008ug}, which at two-derivatives is the STU model, with four vector multiplets labelled by $I=0,1,2,3$. Solutions of the STU model uplift on $S^7/\mathbb{Z}_k$ with $N$ units of seven-form flux to $D=11$ supergravity \cite{Cvetic:1999xp}, and the dual field theory is $d=3$, $U(N)_k\times U(N)_{-k}$ ABJM theory. 

An all-derivative prepotential for the four-dimensional effective theory was conjectured in \cite{Hristov:2022lcw}, motivated by results for the ABJM partition function \cite{Bobev:2022jte, Bobev:2022eus}. More recently, in \cite{BenettiGenolini:2026cyc}, we derived the corresponding localized gravitational action directly from M-theory, using relative equivariant localization of the eleven-dimensional action. On passing to the ensemble with fixed M2-brane charge, the result agrees precisely with the nut contribution \eqref{genclocresult} computed using the prepotential of \cite{Hristov:2022lcw}. This provides an eleven-dimensional derivation of the effective prepotential at the level of its localized fixed point contribution, without requiring an explicit higher-derivative dimensional reduction. We shall use this prepotential to evaluate the bolt contributions in the four-dimensional theory.

Absorbing the overall Newton constant into the prepotential, its expression in our conventions is
\begin{align}\label{ABJMhdPrepotential}
	\mathcal{F}=\frac{\sqrt{2k X^0 X^1 X^2 X^3}}{48\pi} \Bigg[ N-\frac{k}{24} - \frac{\frac{1}{16}{f_{\mathbb{W}^2}}(X) A|_{\mathbb{W}^2}+ \frac{2}{w'}f_{\mathbb{T}}(X) A|_{\mathbb{T}}}{48 k X^0 X^1 X^2 X^3}\Bigg]^{3/2}\,,
\end{align}
where
\begin{align}\label{fW2ABJM}
	f_{\mathbb{W}^2}(X) =& -2 \sum_{I<J} X^I X^J\,,\\
	f_{\mathbb{T}}(X) =& - \frac{(X^0+X^1-X^2-X^3)(X^0-X^1+X^2-X^3)(X^0-X^1-X^2+X^3)}{\sum_I X^I} \nn \\
	&+ \sum_I (X^I)^2\, .
	\label{fTABJM}
\end{align}
The expression in \eqref{ABJMhdPrepotential} specifies the Lorentzian prepotential.
In Euclidean signature the chiral and anti-chiral
prepotentials may in general be chosen independently.
Here we take $\mathcal{F}^+$ and $\mathcal{F}^-$ to have the
same functional form, obtained by continuation of the
Lorentzian theory, but evaluated on their respective
independent Euclidean arguments.

In our normalization we take the FI-parameters to be $\zeta_I = 1/8$ and we choose $\varsigma = +1$ in \eqref{Rconstraint}. We consider a single bolt $\Sigma_\mp$ where $\xi$ has normal weight $b$, and define
\begin{align}
	x^I \equiv b^{-1}S_\mp X^I_\pm\,.
\end{align}
Then the constraints \eqref{Rconstraint} and \eqref{rsymmfluxcond_ConformalSUGRA} become
\begin{align}
	\label{constraintsABJM}
	\sum_I x^I = 2\,,\qquad \sum_I \mathfrak{p}^I = 2 \int_{\Sigma_\mp}[ c_1(\mathcal{T})\pm c_1(\mathcal{N})]\,.
\end{align}

We can now evaluate the contribution of a single bolt \eqref{Iboltagain} to the localized action for the prepotential \eqref{ABJMhdPrepotential}. The functions \eqref{fW2ABJM} and \eqref{fTABJM} satisfy the algebraic relation
\begin{align}
	f_{\mathbb{W}^2}(x)+f_\mathbb{T}(x) = -\frac{8 x^0x^1x^2x^3}{\sum_I x^I}\sum_I\frac{1}{x^I}\,.
\end{align}
In the bolt contribution \eqref{Iboltagain}, the prepotential $\mathcal{F}$ and its derivatives are evaluated at $(x,16,w'/2)$. Thus it is useful to write 
\begin{align}
	\mathcal{F}(x,16,w'/2)=& \,\frac{\sqrt{2k x^0x^1x^2x^3}}{48\pi}\widehat{N}(x)^{3/2}\,,
	\end{align}
	where\footnote{We will see below that this shifted rank agrees
precisely with that appearing in the field theory result
of \cite{Hong:2024uns}.}
	\begin{align}
	\widehat{N}(x) \equiv&\,N-\frac{k}{24} + \frac{1}{6k\sum_I x^I}\sum_I\frac{1}{x^I}\,.
\end{align}
We can then calculate 
\begin{align}
	\frac{\partial \widehat{N}}{\partial x^I} = -\frac{1}{6k}\Bigg[\frac{1}{(\sum_J x^J)(x^I)^2}+\frac{\sum_J 1/x^J}{(\sum_J x^J)^2}\Bigg] \,.
\end{align}
Using this, and imposing $\sum_I x^I = 2$ after calculating all derivatives gives
\begin{align}
	\frac{\partial \mathcal{F}}{\partial X^I}\bigg|_{(x,16,w'/2)}= \frac{\sqrt{2k x^0x^1 x^2 x^3}}{48\pi}\Bigg[ \frac{\widehat{N}^{3/2}}{2 x^I}- \frac{\widehat{N}^{1/2}}{16 k}\Bigg( \frac{2}{(x^I)^2}+\sum_J \frac{1}{x^J}\Bigg)\Bigg]\,,
\end{align}
and henceforth $\widehat{N}=N-\frac{k}{24} + (12k)^{-1}\sum_I 1/x^I$. The two remaining derivatives are
\begin{align}
	\frac{\partial\mathcal F}{\partial A|_{\mathbb W^2}}
	\bigg|_{(x,16,w'/2)}
	&=-\frac{\sqrt{2kx^0x^1x^2x^3}}{48\pi}
	\frac{f_{\mathbb W^2}(x)}{512kx^0x^1x^2x^3}\widehat N^{1/2}\,,
	\nonumber\\
	\frac{\partial\mathcal F}{\partial A|_{\mathbb T}}
	\bigg|_{(x,16,w'/2)}
	&=-\frac{\sqrt{2kx^0x^1x^2x^3}}{48\pi}
	\frac{f_{\mathbb T}(x)}{16kw'x^0x^1x^2x^3}\widehat N^{1/2}\,.
\end{align}
Using all the results above, we find that the bolt contribution for a single bolt $\Sigma_\mp$ becomes
\begin{align}
	I_\pm^{\rm bolt}
	&=\frac{\pi\sqrt{2kx^0x^1x^2x^3}}3
	\Bigg\{\left[\frac12\sum_I\frac{\mathfrak p^I}{x^I}
	\mp\int_{\Sigma_\mp} c_1(\mathcal N)\right]\widehat N^{3/2}
	\nonumber\\
	&+\frac{\widehat N^{1/2}}{16k}
	\Bigg[-2\sum_I\frac{\mathfrak p^I}{(x^I)^2}
	-\left(\sum_I\frac1{x^I}\right)\left(\sum_J\mathfrak p^J\right)
	\nonumber\\
	&
	+\frac{f_{\mathbb W^2}(x)-f_{\mathbb T}(x)}{x^0x^1x^2x^3}
	\int_{\Sigma_\mp} c_1(\mathcal T)\mp\frac{f_{\mathbb W^2}(x)+f_{\mathbb T}(x)}{x^0x^1x^2x^3}
	\int_{\Sigma_\mp} c_1(\mathcal N)
	\Bigg]\Bigg\}\,.
	\label{ABJMsinglebolt}
\end{align}
To get this result, we used the constraint $\sum_I x^I=2$. 

We now focus on the case where $M$ is the total space of a complex line
bundle of degree $-p$ over a smooth Riemann surface $\Sigma_g$.
The dual ABJM theory is placed on the associated circle bundle at
the conformal boundary. The bilinear vector $\xi$ rotates the fibres of the line bundle, so its fixed point set is the zero section of the line bundle, which is isomorphic to $\Sigma_g$. We take the chirality of the spinor $\epsilon^i$ at the bolt to be negative.

We now evaluate \eqref{ABJMsinglebolt} for this geometry, and compare our answer with the field theory result in \cite{Hong:2024uns}, where the partition function of ABJM on a circle fibration over a smooth Riemann surface has been computed.
For a negative chirality bolt, the UV/IR relation \eqref{UVIR} gives
\begin{align}
	x^I=b^{-1}S_-X_+^I = \Delta^I + \ii \frac{2\pi}{b}\sigma^I\,.
\end{align}
The dictionary between our variables $x^I,\mathfrak{p}^I$ and field theory quantities used in \cite{Hong:2024uns} is 
\begin{align}\label{abjm:boltdictionary}
	x^I=2[\DeltaIFT]\,,\qquad\mathfrak{p}^I = 2\Big(\mathfrak{n}^I+p D^I-\frac{1}{2}p\nu_R\Big)\,.
\end{align}
The field theory quantities satisfy
\begin{align}	\label{eqABJMfieldQuantities}
	\DeltaIFT &= [\DeltaIFT]+ D^I\,,  & \sum_I \DeltaIFT  &= 2\nu_R\,, & \sum_I [\DeltaIFT]&=1\,,\nn\\
	\sum_I D^I &= 0\,,& \sum_I \mathfrak{n}^I &= 2-2g\,.
\end{align}
Here $D^I\in \mathbb{Z}$ and $\nu_R=1/2$ for a negative chirality bolt. 
For the integrals of Chern classes appearing in the bolt formula, we get
\begin{align}
	\int_{\Sigma_g}c_1(\mathcal{T})=2-2g\,, \qquad \int_{\Sigma_g}c_1(\mathcal{N})=-p\,.
\end{align}
Then the constraint on the fluxes in \eqref{constraintsABJM} becomes
\begin{align}
	\sum_I \mathfrak{p}^I = 4(1-g)-2p\,,
\end{align}
which is consistent with equations in \eqref{eqABJMfieldQuantities}. In terms of the field theory quantities, we then have
\begin{align}
	\widehat{N} = N- \frac{k}{24}+\frac{1}{24k}\sum_I \frac{1}{[\DeltaIFT]}\,.
\end{align}
This is precisely equation (3.20a) of \cite{Hong:2024uns}. We also introduce
\begin{align}
	\mathfrak c_I
	&\equiv\frac{(2-x^I)\prod_{J\ne I}(x^I+x^J)}{8x^0x^1x^2x^3}
	\nonumber\\*
	&=\frac{\big(\sum_{J\ne I}[\Delta^J_{\rm FT}]\big)
		\prod_{J\ne I}([\Delta^I_{\rm FT}]+[\Delta^J_{\rm FT}])}
	{8\prod_J[\Delta^J_{\rm FT}]}\,,
	\label{abjm:coefficients}
\end{align}
which is equation (3.20b) of \cite{Hong:2024uns}.
A useful algebraic identity is
\begin{equation}
	\frac{\mathfrak c_I}{x^I}
	=\frac1{4(x^I)^2}
	+\frac{\sum_{J<K}x^Jx^K}{4x^0x^1x^2x^3}
	-\frac18\sum_J\frac1{x^J}\,,
	\label{coefficientidentity}
\end{equation}
which holds after imposing $\sum_Ix^I=2$.

We can now write the bolt contribution \eqref{ABJMsinglebolt} fully in terms of field theory quantities. The coefficient multiplying $\widehat{N}^{3/2}$ is given by
\begin{align}
	\frac{1}{2}\sum_I \frac{\mathfrak{p}^I}{x^I}+p = \frac{1}{2}\sum_I \frac{\mathfrak{n}^I}{[\DeltaIFT]}-\frac{p}{2}\bigg( 2-\sum_I \frac{\DeltaIFT-\frac{1}{4}}{[\DeltaIFT]}\bigg)\,.
\end{align}
The coefficient multiplying $\widehat{N}^{1/2}$ is given by
\begin{align}
	\frac{1}{16k}\bigg[ -2&\sum_I \frac{\mathfrak{p}^I}{(x^I)^2}-\bigg(\sum_I\frac{1}{x^I}\bigg) \bigg(\sum_J \mathfrak{p}^J\bigg) \nn\\
	&+\frac{(2-2g)[f_{\mathbb{W}^2}(x)-f_\mathbb{T}(x)]+p[f_{\mathbb{W}^2}(x)+f_\mathbb{T}(x)]}{x^0x^1x^2x^3}\bigg]\nn\\
	=&\,-\frac{1}{2k}\sum_I \frac{\mathfrak{c}_I\mathfrak{n}^I}{[\DeltaIFT]}-\frac{p}{16 k}\sum_I \frac{\DeltaIFT-\frac{1}{4}}{[\DeltaIFT]^2}\,.
\end{align}
Thus we find that the bolt contribution of the negative chirality bolt for the geometry under consideration is
\begin{align}
	I^\text{bolt}_+ =\frac{2\pi\sqrt{2k\prod_{I}[\DeltaIFT]}}{3}\bigg\{& \sum_I \frac{\mathfrak{n}^I}{[\DeltaIFT]}\Big(\widehat{N}^{3/2}-\frac{\mathfrak{c}_I}{k}\widehat{N}^{1/2}\Big) \nn\\
	&-p\bigg[\bigg(2-\sum_I\frac{\DeltaIFT-\frac14}{[\DeltaIFT]}\bigg)\widehat{N}^{3/2}+\frac{1}{8k}\widehat{N}^{1/2}\sum_I \frac{\DeltaIFT-\frac14}{[\DeltaIFT]^2} \bigg]\bigg\}\,.
\end{align}
Both coefficients agree with those in equation~(3.25) of \cite{Hong:2024uns} for the free energy
$-\mathrm{Re}\log Z$, where $Z$ is the supersymmetric ABJM partition function. The logarithmic and $N$-independent terms
lie beyond this evaluation of the classical saddle. The exponentially suppressed
corrections are non-perturbative in $1/N$.

For a positive chirality bolt $\Sigma_+$ we take $\nu_R=-\tfrac12$, so
$\sum_I\DeltaIFT=-1$.
Consider the sector with $\sum_I[\DeltaIFT]=3$. Since
$[-\DeltaIFT]=1-[\DeltaIFT]$ for non-integer potentials, the reflected
potentials satisfy $\sum_I[-\DeltaIFT]=1$. By Eqs.~(3.32)--(3.33) of
\cite{Hong:2024uns}, the free energy at $(p,\boldsymbol{\Delta}_{\rm FT},\boldsymbol{\mathfrak n})$
is therefore given by minus the right hand side of equation~(3.25) at
$(-p,-\boldsymbol{\Delta}_{\rm FT},\boldsymbol{\mathfrak n})$.
In \eqref{ABJMsinglebolt}, changing chirality at fixed $x^I$ and $\mathfrak p^I$
reverses both terms proportional to $\int_{\Sigma_g}c_1(\mathcal N)=-p$.
Using the dictionary \eqref{abjm:boltdictionary} at the reflected arguments,
where $\nu_R=+\tfrac12$, we thus find that $I_-^{\rm bolt}$ reproduces the
$\widehat N^{3/2}$ and $\widehat N^{1/2}$ terms in $-\mathrm{Re}\log Z$
for the positive chirality bolt background. 

\section{Discussion}\label{sec:discusssion}

In this paper we have developed a systematic framework for equivariant localization in four-dimensional conformal supergravity, applicable to a broad class of higher-derivative theories.
 A remarkable feature of the construction is that the equivariant structure is determined entirely by supersymmetry, independently of the choice of action and without imposing any equations of motion. 
The construction also clarifies new aspects of the underlying geometry of supergravity: the mixed bilinears involving the $Q$- and $S$-supersymmetry parameters determine the lifts of the conformal Killing vector to the R-symmetry bundles, while the equivariant forms associated with the Weyl-squared and T-log multiplets are closely related to equivariant characteristic classes.

It would be interesting to develop a more systematic understanding of the supersymmetric descent underlying the construction of the equivariantly closed forms in this paper. In particular, while the component calculations can be quite involved, the resulting equivariant forms and their restrictions to the fixed point set are often remarkably simple.  A useful perspective on this construction is provided by the superform approach of \cite{Galli:2026lsl}.  A more geometrical understanding of the descent might also elucidate the relation between equivariant completions of Lagrangians that differ by total derivatives, as well as their relation to equivariant characteristic forms.

An important outstanding issue for applications of our results concerns the boundary contributions to the action, as discussed at the end of section~\ref{locaction}. In the context of two-derivative gauged supergravity, one way of interpreting the results of \cite{BenettiGenolini:2024lbj} is that supersymmetric equivariant localization provides a canonical way of integrating the on-shell action by parts, in which the resulting boundary contributions precisely cancel against the other boundary terms required in the action. The demonstration of this cancellation involved an explicit evaluation of the various terms, but its generality suggests that there should be a more direct way of understanding it. The formulation of the localization of the Euler characteristic in terms of relative equivariant cohomology, discussed in appendix~\ref{app:Euler}, provides a simple illustration of how a boundary term can be naturally incorporated into the equivariant construction itself. It would be particularly interesting to understand whether there is an analogous formulation of supersymmetric holographic renormalization, and whether this extends to higher-derivative theories.

One of the original motivations for developing equivariant localization in higher-derivative supergravity was to extend the applications of localization to precision holography, beyond the leading order in the large $N$ expansion. In this approach the effects of the underlying quantum theory are encoded, in part, in the higher-derivative couplings of an effective supergravity action. 
 A complementary approach uses relative equivariant localization \cite{BenettiGenolini:2026cdw,BenettiGenolini:2026cyc} to study quantum M-theory directly, with proposed prescriptions for perturbative contributions \cite{BenettiGenolini:2026kjy} and M2-brane instantons \cite{BenettiGenolini:2026gjn}.  In particular, this allows one to address contributions to observables, including logarithmic terms and non-perturbative corrections, which are not captured by evaluating a local higher-derivative action on a classical supersymmetric configuration.

The relation between these two approaches raises a number of interesting questions. As discussed in section~\ref{sec:examples}, the localized contribution of the conjectured all-derivative prepotential for the gravitational dual of ABJM theory can be recovered directly from M-theory. It would be interesting to understand more generally how the equivariant structures of lower-dimensional supergravity arise from localization in the underlying quantum theory. In particular, can the multiplet calculus and the associated equivariant forms that we have constructed be understood directly from the higher-dimensional theory, and what determines the class of supersymmetric observables for which a description in terms of a lower-dimensional effective action is sufficient?

Another interesting application of higher-derivative equivariant localization is to asymptotically flat black holes, as exemplified by the recent derivation of the OSV relation in \cite{Bobev:2026ije}. It would be very interesting to extend this to a quantum localization framework in the underlying string theory or M-theory, incorporating the contributions beyond the semi-classical evaluation of the higher-derivative action. More broadly, understanding the relation between the equivariant geometry of classical supergravity and the localization of quantum gravitational path integrals seems to be a particularly promising direction for future work.

\section*{Acknowledgments}
We thank Nikolay Bobev and Valentin Reys for helpful discussions.
This work was supported in part by STFC grants ST/X000575/1 and
ST/X000761/1, EPSRC grant EP/R014604/1, and SNSF Ambizione grant PZ00P2\_208666.  We acknowledge the use of ChatGPT and Claude in developing
some of the calculations, including those in appendix~\ref{app:Tlog}, in cross-checking results, and in editing the manuscript. 

\appendix

\section{Conventions and identities}\label{app:convids}

In this appendix we summarize various conventions used in the main text,
together with some useful identities.

In an orthonormal frame in $n$ Euclidean dimensions, we take
$\vol_n=e^1\wedge\cdots\wedge e^n$ and
$\varepsilon_{1\cdots n}=+1$.
Our Hodge star convention is
$(*\alpha)_{a_1\cdots a_{n-p}}
=\frac{1}{p!}\varepsilon_{a_1\cdots a_{n-p}}{}^{b_1\cdots b_p}
\alpha_{b_1\cdots b_p}$.
In particular, for a vector field $\xi$ in four dimensions, we have
$\xi\hook\vol_4=-*\xi^\flat$.
We use the same convention on
an oriented bolt $\Sigma$, with $\vol_\Sigma=e^1\wedge e^2$ and
$*_\Sigma e^1=-e^2$, $*_\Sigma e^2=e^1$.

\subsection{Spinors}\label{app:spinors}

We follow the same conventions as \cite{deWit:2017cle}, namely we take $\gamma_a=\gamma_a^\dagger$ to be Hermitian generators of Cliff$(4)$,
with $\{\gamma_a,\gamma_b\}=2\delta_{ab}$.
The chirality operator is $\gamma_5\equiv\gamma_{1234}$, which satisfies 
$\gamma_5^2=1$. 
The charge conjugation matrix $C$ satisfies
\begin{align}
\label{eq:EuclideanCliffordAlgebra_ChargeConjugation}
	\cC = - \cC^T \, , \quad \cC^\dagger = \cC^{-1}  \, , \quad \gamma_\mu^T = - \cC \gamma_\mu \cC^{-1} \, , \quad \epsilon^c \equiv - \cC^{-1} \epsilon^*\, .
\end{align}
The irreducible spinors we work with are a symplectic Majorana pair $\epsilon^i$, $i=1,2$, with the reality condition
\begin{equation}
	\epsilon^i = \varepsilon^{ij} \epsilon_j^c \, , \qquad \overline{\epsilon}_i = - \varepsilon_{ij} (\epsilon^j)^T \cC \, ,
\end{equation}
where $\epsilon_i^c\equiv-\cC^{-1}(\epsilon^i)^*$ and $\varepsilon_{ij}$ the Levi-Civita symbol and $\varepsilon_{12}=\varepsilon^{12}=1$. 
Here we use a bar to denote the Dirac conjugate, which is the Hermitian conjugate
$\overline{\epsilon}_i \equiv (\epsilon^i)^\dagger$.
Chiral projections of the spinors are denoted with a subscript $\pm$, so
\begin{equation}
	\epsilon^i = \epsilon^i_+ + \epsilon^i_- \, , \qquad \gamma_5 \epsilon^i_\pm = \pm \epsilon^i_\pm \, .
\end{equation}
Spinors are commuting, and for two symplectic Majorana pairs $\lambda^i$, $\zeta^i$, we have
\begin{equation}\label{commspinmajrel}
	\overline{\lambda}_i \gamma_{(r)} \zeta^j = t_r \, \varepsilon^{jk}\varepsilon_{il} \, \overline{\zeta}_k \gamma_{(r)} \lambda^l \, , 
\end{equation}
where $t_r$ defines the symmetry property of the rank $r$ element of the Clifford algebra:
\begin{equation}
	\gamma_{(r)}^T = t_r \, \cC \gamma_{(r)} \cC^{-1} \, , \qquad t_0 = t_3=t_4=+1\, , \ t_1 = t_2 = -1 \, .
\end{equation}
In particular
\begin{equation}
\label{eq:Symplectic_Majorana_Commutation}
	\overline{\lambda}_i \gamma_{(r)} \zeta^i = t_r \, \overline{\zeta}_i \gamma_{(r)} \lambda^i  \qquad \Rightarrow \qquad \overline{\lambda}_i \gamma_{(1)} \lambda^i = 0 \, , \quad \overline{\lambda}_i \gamma_{(2)} \lambda^i = 0 \, .
\end{equation}

\subsection{Covariant derivatives and curvatures}\label{app:randomstuff}
The derivative and curvature formulas in this subsection are given on bosonic backgrounds.
The covariant derivatives appearing in the supersymmetry variations for chiral multiplets
\eqref{chiralsusytfs} are given by 
\begin{align}\label{connectiondefs}
D_\mu A_\pm &= (\partial_\mu -w\, b_\mu \pm w \,A_\mu ) A_\pm \,,\nn\\
D_\mu F^\mp_{ab}& \, \equiv \,  \left[\nabla_\mu -(w+1)b_\mu \pm (w-1)A_\mu\right] F^\mp_{ab}\, ,\nn\\
D_\mu B_\pm^{ij} & \, \equiv \, \left[\partial_\mu -(w+1)b_\mu \pm (w-1)A_\mu\right] B^{ij}_\pm + 
\mathcal{V}_{\mu k}^{(i}B^{j)k}_\pm\, ,\nn\\
D_\mu T^\pm_{ab} & \, \equiv \, \left(\nabla_\mu - b_\mu \mp A_\mu\right)T^\pm_{ab}\, ,
\end{align}
where $\nabla_\mu$ is the ordinary covariant derivative for $\omega_\mu^{ab}$. 
The second derivative takes the form (see equations (B.2)--(B.3) of
\cite{deWit:2010za}):
\begin{align}\label{Dsquared}
	D_a D^c T_{cb}^\pm &= \e^{\mu}_{a} \left( \nabla_\mu D^cT_{cb}^\pm  - 2 b_\mu D^cT_{cb}^\pm \mp A_\mu D^cT_{cb}^\pm 
	- f_{\mu}{}^{c} T_{cb}^\pm \right) \, ,
\end{align}
where $f_\mu{}^a$ is given in \eqref{effexpression}.

Various conformally covariant curvatures are defined by 
\begin{align}\label{curvatures}
	R(\cV)_{\mu\nu}{}^{i}{}_{j} &= 2 \partial_{[\mu} \cV_{\nu]}{}^i{}_j + \cV_{[\mu}{}^i{}_k\cV_{\nu]}{}^k{}_j  \,,\nn \\
	R(A)_{\mu\nu} &= 2 \partial_{[\mu}A_{\nu]} \, , \nn\\
	R(M)_{\mu\nu}{}^{ab} &= -R_{\mu\nu}{}^{ab} - 4 f_{[\mu}{}^{[a}\e_{\nu]}{}^{b]} \nn \\
	&= -C_{\mu\nu}{}^{ab} + D \, \e_{[\mu}^{[a}\e_{\nu]}^{b]} + \varepsilon_{cd[\mu}{}^{[a}\e^{b]}_{\nu]} R(A)^{cd}
	- \frac{1}{8}T^-_{c[\mu}T^{+c[a}\e^{b]}_{\nu]} \,,
\end{align}
where $C_{\mu\nu}{}^{ab}$ is the Weyl tensor for
$\omega_\mu^{ab}$, $e^a_\mu$.
The superconformal curvature $R(M)$, and $\cR(M)$ below, are kept as in \cite{deWit:2017cle}, so that \eqref{weylsqchiraldecomp}, \eqref{modcurvatures}, \eqref{Weylsymmetry} and \eqref{Psi2Weyl} are unchanged; only their expressions in terms of the Riemann and Weyl tensors acquire a sign. Alternatively, one could also reverse the signs of $R(M)$ and $\cR(M)$, which would change these equations instead.
We also define the modified curvature:
\begin{align}\label{modcurvatures}
	\cR(M)_{ab}{}^{cd} &= R(M)_{ab}{}^{cd} + \frac{1}{32} \left( T^-_{ab}T^{+cd} + T_{ab}^+T^{-cd} \right) \, ,
\end{align}	 
which from \cite{deWit:2017cle} satisfies the following 
projection condition
\begin{align}\label{Weylsymmetry}
	\frac{1}{4}\varepsilon_{ab}{}^{ef}\varepsilon^{cd}{}_{gh}\cR(M)_{ef}{}^{gh} = 
	\cR(M)_{ab}{}^{cd}\, .
\end{align}

We use the standard conventions for the spin connection and for the Riemann tensor; both have the opposite sign to those of \cite{deWit:2017cle}:
\begin{align}
	\label{eq:app_Curvature}
	\nabla_\mu\epsilon^i&= (\partial_\mu{}+\frac{1}{4}\omega_\mu^{ab}\gammas_{ab})\epsilon^i\,,\nn\\
	R_{\mu\nu}^{\ph{\mu\nu}ab} &= \partial_\mu \omega_\nu^{\ph{\nu}ab} - \partial_\nu\omega_\mu^{\ph{\mu}ab} + \omega_\mu^{\ph{\mu}ac}\omega_{\nu c}^{\ph{\mu c}b} - \omega_\nu^{\ph{\nu}ac}\omega_{\mu c}^{\ph{\mu c}b} \, ,
\end{align}
and $R_\mu{}^a=R_{\mu\nu}^{\ph{\mu\nu}ab}e_b^\nu$, $R= R_\mu{}^ae_a^\mu$.
Here $\omega_\mu{}^{ab}$ is the standard spin connection for bosonic configurations in the K-gauge $b_\mu=0$, and $R_{\mu\nu}{}^{ab}$ is the standard Riemann tensor: the round sphere has positive curvature, and hyperbolic space $\mathbb{H}^4$ of radius $L$ has $R=-12/L^2$.

\section{Proof of bilinear relations}\label{app:eqclosedresults}

In this appendix we derive the bilinear relations used in
sections~\ref{sec:WeylEquivariant}, \ref{sec:eqclosedresults},
\ref{sec:FixedPointRestrictions} and \ref{sec:tensorequivariant}.
The Weyl multiplet variations determine the geometry of $\xi$ and the
mixed bilinears, while the chiral, vector and tensor multiplet variations
give the differential relations underlying our equivariantly closed forms.
We also show that, on bosonic supersymmetric configurations, the
hypermultiplet scalar equations of motion hold automatically and
$\cL_H$ in \eqref{eq:Compensating_cLH} vanishes pointwise, as used in
section~\ref{poincsec}.

\subsection{Weyl multiplet}
For the Weyl multiplet, we impose $\delta\psi^i_\mu=\delta\phi^i_\mu=\delta\chi^i=0$
using \eqref{susyweylmult} and \eqref{susyweylcomp}, and derive relations for
$\xi^\flat$ and the mixed bilinears \eqref{defMixedBilin}.

The scalar bilinear $\BilinearSO=-\bar\epsilon_i\eta^i$
is an R-symmetry singlet of Weyl weight zero, so its covariant
derivative reduces to an ordinary derivative and we have:
\begin{align}
	-\partial_\mu \BilinearSO = ({\cD_\mu}\bar\epsilon_{i})\eta^i+\bar\epsilon_i (\cD_\mu\eta^i)\,.
\end{align}
Using the supersymmetry conditions, we obtain
\begin{align}
	-\partial_\mu \BilinearSO &=\,-\frac{\ii}{32}T_{ab}\bar\epsilon_i\gamma_\mu\gamma^{ab}\eta^i-\frac{1}{32}D_\nu T_{ab}\bar\epsilon_i\gamma^\nu\gamma^{ab}\gamma_\mu\epsilon^i \nn\\
	&\quad+\frac{\ii}{8}R(\cV)_{ab}{}^i{}_j\bar{\epsilon}_i\gamma^{ab}\gamma_\mu\epsilon^j+\frac{\ii}{4}R(A)_{ab}\bar{\epsilon}_i\gamma^{ab}\gamma_\mu\gamma_5\epsilon^i\nn\\
	&=-\xi^\nu R(A)_{\nu\mu}\,.
\end{align}
Together with $\diff R(A)=0$, this implies that the polyform $\PsiSO = R(A)+\BilinearSO$ is equivariantly closed $\diff_\xi \PsiSO = 0$.

Next, we note that the covariant derivative of the bilinear $\BilinearSU{i}{j}$, which lives in the adjoint representation of $SU(2)$, is given by
\begin{align}
	(\cD_\mu \BilinearSU{}{})^i{}_j &= \partial_\mu \BilinearSU{i}{j}+\frac12 \cV^i_{\mu k} \BilinearSU{k}{j}-\frac12  \BilinearSU{i}{k}\cV^k_{\mu j} \nn \\
	&= 4\Big[(\cD_\mu\bar\epsilon_j)\gamma_5\eta^i+\bar\epsilon_j\gamma_5\cD_\mu\eta^i\Big]_\text{traceless}\,,
\end{align}
where the subscript `traceless' denotes the traceless part in the $i,j$ indices.
Similarly, using the supersymmetry conditions gives
\begin{align}
	(\cD_\mu \BilinearSU{}{})^i{}_j &= \Big[ \frac{\ii}{8}T_{ab}\bar\epsilon_j\gamma_5\gamma_\mu\gamma^{ab}\eta^i-\frac{1}{8}D_\nu T_{ab}\bar\epsilon_j\gamma_5\gamma^\nu\gamma^{ab}\gamma_\mu\epsilon^i \nn\\
	&\quad+\frac{\ii}{2}R(\cV)_{ab}{}^i{}_k\bar\epsilon_j\gamma_5\gamma^{ab}\gamma_\mu\epsilon^k+\ii R(A)_{ab}\bar{\epsilon}_j\gamma_5\gamma^{ab}\gamma_\mu\gamma_5\epsilon^i\Big]_\text{traceless}\nn\\
	&=\xi^\nu R(\cV)_{\nu\mu}{}^i{}_j\,.
\end{align}
Together with the Bianchi identity $\cD R(\cV)=0$, this implies that the $SU(2)$ adjoint valued polyform $\PsiSU = R(\cV)+\BilinearSU{}{}$ is covariantly equivariantly closed, $(\cD-\xi\lrcorner)\PsiSU=0$.

Next, starting with the definition of the one-form bilinear $\xi^\flat$ in \eqref{eq:QBilinears} and then using the supersymmetry variation in the Weyl multiplet \eqref{susyweylmult}, and its conjugate,
we find 
\begin{align}
	\label{eq:app_nablaxi_ConfSUGRA}
	\nabla_\mu \xi_\nu 	&= - \frac{1}{8} \left[ (S_++S_-) (* T)_{\mu\nu} + (S_+-S_-) T_{\mu\nu}  \right] - b_\mu \xi^\flat_\nu +  \overline{\epsilon}_i\gamma_{\mu\nu} \gamma_5 \eta^i \nonumber\\ & \quad -  g_{\mu\nu} \, \overline{\epsilon}_i \gamma_5 \eta^i\, .
\end{align}
Taking the symmetric part of this equation in the
gauge $b_\mu=0$, the terms containing $T$ and $\gamma_{\mu\nu}$ drop out. Using the definition of $\BilinearConf$ then gives the conformal Killing
equation \eqref{eq:ConformalKillingXi}.
Remaining in the gauge $b_\mu=0$ and anti-symmetrizing the indices in \eqref{eq:app_nablaxi_ConfSUGRA} gives
\begin{align}\label{dxifllatappendix}
	\dd\xi^\flat=-\frac{1}{2}S_+T^++\frac{1}{2}S_-T^-+2 \overline{\epsilon}_i\gamma_{(2)} \gamma_5 \eta^i\,.
\end{align}
This equation will be used in the next section.

Next, we will prove $\bL_\xi \epsilon^i=0$ for supersymmetric configurations. For that, we insert the expression for $\cD_\xi\epsilon^i$ that we get from $\delta\psi^i_\mu=0$ and the expression for $\diff \xi^\flat$ in \eqref{dxifllatappendix} into the definition of the Lie derivative \eqref{LxiEpsilonDef}. We obtain 
\begin{align}
	\bL_\xi \epsilon^i =& -\frac{\ii}{32}T_{ab}\xi_\mu\gamma^{ab}\gamma_\mu\epsilon^i  +\frac{\ii}{2}\xi^\mu\gamma_\mu \eta^i
	-\frac{1}{16}S_+T^+_{ab}\gamma^{ab}\epsilon^i\nn\\
	& +\frac{1}{16}S_-T^-_{ab}\gamma^{ab}\epsilon^i  + \frac{1}{4}(\bar{\epsilon}_j\gamma_{ab}\gamma_5\eta^j)\gamma^{ab}\epsilon^i
	-\frac12\BilinearConf \epsilon^i+\frac12\BilinearSU{i}{j}\epsilon^j+\frac12\BilinearSO\gamma_5\epsilon^i\,.
\end{align}
All terms containing $T$ combine to give zero, by a Fierz identity.
All remaining terms only contain bilinears and no fields, and they also combine to give zero, by a Fierz identity, which proves $\bL_\xi \epsilon^i=0$.

Similarly, we can compute $\bL_\xi \eta^i$ for supersymmetric configurations. We insert the expression we get for $\cD_\xi \eta^i$ from $\delta\phi^i_\mu=0$ and the expression for $\diff\xi^\flat$ in \eqref{dxifllatappendix} into the definition of the Lie derivative of $\eta^i$ in \eqref{LxiEtaDef}, and we get
\begin{align}
	\bL_\xi \eta^i=&-\ii \xi^\mu f_\mu{}^a \gamma_a\epsilon^i-\frac{1}{32}\xi^\mu D_\nu T_{ab}\gamma^\nu\gamma^{ab}\gamma_\mu\epsilon^i +\frac{\ii}{8}\xi^\mu R(\cV)_{ab}{}^i{}_j\gamma^{ab}\gamma_\mu \epsilon^j\nn\\
	&+\frac{\ii}{4}\xi^\mu R(A)_{ab}\gamma^{ab}\gamma_\mu \gamma_5\epsilon^i +\frac{1}{16}(-S_+T^+_{ab}+S_-T^-_{ab})\gamma^{ab}\eta^i+\frac{1}{4}(\bar\epsilon_j\gamma_{ab}\gamma_5\eta^j)\gamma^{ab}\eta^i\nn\\
	& +\frac{1}{2}\BilinearConf \eta^i+\frac{1}{2}\Theta^i{}_j\eta^j-\frac{1}{2}\BilinearSO \gamma_5\eta^i\,.	
\end{align}
We can also calculate the derivative of the conformal factor bilinear $\BilinearConf$, similarly to the bilinear of $\BilinearSO$ calculated above, and we find
\begin{align}
	\partial_\mu \BilinearConf =&\, \frac{\ii}{32}T_{ab}\bar\epsilon_i\gamma_\mu\gamma^{ab}\gamma_5\eta^i-\frac{1}{2}\etet1_\mu+f_\mu{}^a \xi_a 
	+\frac{1}{32}D_\nu T_{ab}\bar\epsilon_i\gamma_5\gamma^\nu\gamma^{ab}\gamma_\mu\epsilon^i\nn\\
	&-\frac{\ii}{8}R(\cV)_{ab}{}^i{}_j\bar\epsilon_i\gamma_5\gamma^{ab}\gamma_\mu\epsilon^j-\frac{\ii}{4}R(A)_{ab}\bar\epsilon_i\gamma_5\gamma^{ab}\gamma_\mu\gamma_5\epsilon^i\,.\label{eq:DerivativeLambda}
\end{align}
We can combine these expressions to show that 
\begin{align}\label{liederxietaint}
	\bL_\xi \eta^i +\ii(\partial_\mu\BilinearConf) &\gamma^\mu\epsilon^i = \Big[-\frac{1}{32} T_{bc}(\bar\epsilon_j\gamma_a\gamma^{bc}\eta^j)-\frac{\ii}{32}D_\nu T_{bc}(\bar\epsilon_j\gamma_a\gamma^{bc}\gamma^\nu\epsilon^j) \nn\\
	&-\frac{1}{8}R(\cV)_{bc}{}^j{}_k(\bar\epsilon_j\gamma_a\gamma^{bc}\epsilon^k)+\frac{1}{4}R(A)_{bc}(\bar\epsilon_j\gamma_a\gamma^{bc}\gamma_5\epsilon^j)\Big]\gamma^a\gamma_5\epsilon^i\,,
\end{align}
where we used the Fierz identity
\begin{align}
\ii\etet1_\mu\gamma^\mu\epsilon^i
&=\frac12(\bar\epsilon_j\gamma_{ab}\gamma_5\eta^j)\gamma^{ab}\eta^i
+\BilinearConf\eta^i+\BilinearSU{i}{j}\eta^j
-\BilinearSO\gamma_5\eta^i\,,\label{eq:FierzEtaEtaOneForm}
\end{align}
and also 
$f_{[\mu\nu]}=-\tfrac12(*R(A))_{\mu\nu}$ arising from \eqref{effexpression}.
The right hand side of \eqref{liederxietaint}
 can be written as $-\frac{3}{4}(\bar\epsilon_j\gamma_a\delta\chi^j)\gamma^{a}\gamma_5\epsilon^i $ 
and hence for a supersymmetric configuration we have shown that
\begin{align}
	\bL_\xi \eta^i +\ii(\partial_\mu\BilinearConf) \gamma^\mu\epsilon^i =0 \,.
\end{align}

Finally, the special conformal relation
\eqref{eq:SpecialConformalBilinear} follows by contracting
$\delta\chi^i=0$ with $\bar\epsilon_i\gamma_\mu\gamma_5$ and using the
result in \eqref{eq:DerivativeLambda}. The curvature of $A$ combines
with $f_{\mu\nu}\xi^\nu$ into $\xi^\nu f_{\nu\mu}$,
using the anti-symmetric part of $f$ as above.
The remaining terms are $-\tfrac12\etet1_\mu$, $\tfrac34D\xi_\mu$
and the two divergences of $T$ given in
\eqref{eq:SpecialConformalBilinear}.

\subsection{General chiral multiplets}
\label{app:genchiral}

We begin by 
 considering a chiral (respectively anti-chiral) multiplet $\Phi_\pm$ with arbitrary Weyl weight $w$. We consider a specific linear combination of the supersymmetry transformations appearing in
the Weyl multiplet \eqref{susyweylmult} and the chiral multiplet \eqref{chiralsusytfs}
that eliminates the $S$-supersymmetry parameter $\eta^i$, namely 
\begin{align}	\label{eq:eta inv spinor var Psi02}
	wA_\pm \delta\psi^i_{\mu\mp}+\frac{\ii}{2}\gamma_\mu \delta\Psi^i_\pm=&\, wA_\pm\Big(2\nabla_\mu \epsilon^i_\mp \mp  A_\mu \epsilon^i_\mp + \cV_{\mu}{}^i{}_{j}\epsilon^j_\mp+\frac{\ii}{16}T^\pm_{ab}\gamma^{ab}\gamma_\mu\epsilon^i_\pm \Big) \nonumber \\
	&+ \gamma_\mu \slashed{D}A_\pm\epsilon^i_\mp- \frac{\ii}{4}F^\mp_{ab}\gamma_\mu\gamma^{ab}\epsilon^i_\pm +\frac{\ii}{2} B^{ik}_\pm \varepsilon_{kj}\gamma_\mu \epsilon^j_\pm\,.
\end{align}
If we multiply this expression on the left by $\bar\epsilon_{i\mp}$ we obtain an expression that vanishes for supersymmetric configurations.
We can obtain another expression by taking the conjugate of \eqref{eq:eta inv spinor var Psi02} and then multiplying on the right
by $\epsilon_{\mp}^i$. We can then add these two expressions together and after using \eqref{twooneidentity} we are led to the bilinear equation
\begin{align}
	\label{eq:scalar bilinear general chiral}
	\diff\big( 2wA_\pm S_\mp\big) = \pm \xi \hook\Big( F^\mp +\frac{w}{4}A_\pm T^\pm\Big) - \ii B^{ik}_\pm \varepsilon_{kj}\mathcal{K}_{\mp i}{}^j + 2(w-1)S_\mp \diff A_\pm\,.
\end{align}
Notice that the terms involving $A_\mu$ and 
$\mathcal{V}_{\mu}{}^i{}_j$ have dropped out. 
Using the identity~\eqref{twooneidentity} and 
multiplying the above equation by  $(2S_\mp)^{w-1}$ we obtain
\begin{align}
	\pm\diff\big[A_\pm (2S_\mp)^w\big]=  \xi\hook\Big[ (2S_\mp)^{w-1}\Big(F^\mp+\frac{w}{4}A_\pm T^\pm\Big)-(2S_\mp)^{w-2}B^{ik}_\pm\varepsilon_{kj} \BilinearTwo_{\mp i}{}^j\Big]\,. 
\end{align}
These expressions are understood on $S_\mp>0$, or where they extend smoothly.
This precisely shows that $ \xi \hook\mskip1mu \Psi_2^\pm = \diff \Psi_0^\pm$, where 
$\Psi^\pm_2$, $\Psi^\pm_0$ were defined in equation~\eqref{eqclosedw} in the main text. 
Note this does not yet lead to an equivariantly closed polyform; we shall return to this 
in sections \ref{app:vectors} and \ref{app:chiraltwo} below.

Next, we return to the Weyl multiplet and the Weyl-squared multiplet. Squaring \eqref{dxifllatappendix} and restricting to a fixed point of $\xi$ where $\epsilon^i=\epsilon^i_\pm$, we get the equation 
\begin{align}
	(\diff\xi^\flat)_{ab}(\diff\xi^\flat)^{ab}=\frac{1}{4}S_\pm^2(T^\pm)^2+ 4(\bar\epsilon_{i\pm}\gamma_{ab}\eta^i_\pm)(\bar\epsilon_{j\pm}\gamma^{ab}\eta^j_\pm)\,.
	\end{align}
Using that the bottom component field of the Weyl-squared multiplet is $A_\mp|_{\bW^2_\mp}=(T^\pm)^2$ and the Fierz identity
\begin{align}	\label{eq:fierzEpsEtaTwoSquared}
	(\bar\epsilon_{i\pm}\gamma_{ab}\eta^i_\pm)(\bar\epsilon_{j\pm}\gamma^{ab}\eta^j_\pm) =4(\bar\epsilon_{i\pm}\eta^i_\pm)^2-8(\bar\epsilon_{i\pm}\eta^j_\pm)(\bar\epsilon_{j\pm}\eta^i_\pm)\, ,
\end{align}
together with the definition \eqref{defMixedBilin} of $\BilinearSU{}{}$ restricted to a fixed point, we get
\begin{align}
	\frac{1}{16}S_\pm^2A_\mp|_{\bW^2_\mp} = \frac{1}{4}(\diff\xi^\flat)_{ab}(\diff\xi^\flat)^{ab}+\frac{1}{2}\Tr(\Theta^2)\, .
\end{align}
This proves \eqref{WeylSquaredZeroSU2}.

To derive \eqref{dxieqappendix} and the T-log result \eqref{TlogZeroSU2}, we consider an arbitrary chiral multiplet $\Phi'_\mp$ of weight $w'$,
on a patch where $w'A'_\mp\ne0$.
The vanishing supersymmetry transformation $\delta \Psi'{}_\mp^i$ defined in \eqref{chiralsusytfs} gives an equation for
$\frac{1}{A'_\mp}\overline{\epsilon}_{i\mp}\gamma_{(2)}\delta \Psi'{}_\mp^i$ which after using
$\BilinearTwo_{\pm i}{}^{i}=0$ gives
\begin{align}	\label{eq:epsEtaChiral}
	2\bar\epsilon_{i\mp}\gamma_{(2)}\eta^i_\mp = -\frac{1}{w'A'_\mp}\Big[2S_\mp F'{}^\pm + B'{}^{ij}_\mp \varepsilon_{jk}\BilinearTwo_{\mp i}{}^k\mp 2 (DA'_\mp \wedge \xi^\flat)^\pm]\,.
\end{align}
Equation \eqref{dxifllatappendix} gives an expression for $(\diff\xi^\flat)^\pm$ in terms of $S_\pm T^\pm$ and $\bar\epsilon_{i\mp}\gamma_{(2)}\eta^i_\mp$, and using \eqref{eq:epsEtaChiral} this immediately leads to equation~\eqref{dxieqappendix}. 

Furthermore, squaring \eqref{eq:epsEtaChiral}, restricting to a fixed point where $\epsilon^i=\epsilon^i_\mp$ and using the Fierz identity \eqref{eq:fierzEpsEtaTwoSquared} together with the definition of $\BilinearSU{}{}$, we get
\begin{align}
	 &-2\Tr(\Theta^2)= \frac{1}{w'^2(A'_\mp)^2}\Big[4S_\mp^2 (F'{}^\pm)^2+4 S_\mp (F'{}^\pm)^{ab}\varepsilon_{jk}B'{}^{ij}_\mp(\BilinearTwo_{\mp i}{}^k)_{ab} \nonumber \\
	&{}\qquad\qquad\qquad+\varepsilon_{jk}B'{}^{ij}_\mp \varepsilon_{ml} B'{}^{nm}_\mp (\BilinearTwo_{\mp i}{}^k)_{ab}(\BilinearTwo_{\mp n}{}^l)^{ab}\Big]\,.  \label{eq:dxi squared giving T-log}
\end{align}
We next show that the right hand side of equation \eqref{eq:dxi squared giving T-log} is proportional to the bottom component field of a T-log multiplet, constructed out of the chiral multiplet $\Phi'_\mp$ we used above. For this we  construct 
a linear combination of supersymmetry transformations \eqref{chiralsusytfs} for the chiral multiplet, for  which $\eta^i$ drops out:
\begin{align}\label{eq:barry}
	0=\bar{\epsilon}_{i\mp} \Big\{\delta \Lambda'{}^i_\mp +\frac{1}{2w'A'_\mp} \Big[ (1+w')\varepsilon_{jk}B'{}^{ij}_\mp -\frac{1}{2}(1-w')(F'{}^\pm)_{ab}\gamma^{ab}\delta^i_k\Big]\delta\Psi'{}^k_\mp\Big\}\,.
\end{align}
We can then use the fact that all one-form bilinears $\mathcal{K}_{\mp i}{}^j$ vanish at fixed points where $\xi=0$; this simply
follows from the definition \eqref{eq:QBilinears} and that the spinor has a fixed chirality on the fixed point set. 
On the fixed point set, evaluating the right hand side 
of \eqref{eq:barry} using the transformations in \eqref{chiralsusytfs}  we  find
\begin{align}
	\mbox{On $\{\xi=0\}$:}\quad 	4F'{}^\pm_{ab}\varepsilon_{jk}B'{}^{ij}_\mp (\BilinearTwo_{\mp i}{}^k)^{ab} = &  \ 8w'A'_\mp C'_\mp S_\mp -  2(1+w')\varepsilon_{il}\varepsilon_{jk} B'{}^{ij}_\mp B'{}^{lk}_\mp S_\mp\nonumber\\&  -4(1-w')(F'{}^\pm)^2S_\mp\,,
\end{align}
which is an algebraic equation for the bilinears.
Furthermore, we can use the Fierz identity \eqref{beesquaredfierz} to write
\begin{align}
	\varepsilon_{jk}B'{}^{ij}_\mp \varepsilon_{ln}B'{}^{ml}_{\mp}(\BilinearTwo_{\mp i}{}^k)^{ab}(\BilinearTwo_{\mp m}{}^n)_{ab} &= 2 S_\mp^2 \varepsilon_{ik}\varepsilon_{jl}B'{}^{ij}_\mp B'{}^{kl}_\mp\,.
\end{align}
Using these last two equations above, we may rewrite equation \eqref{eq:dxi squared giving T-log} as
\begin{align}
	-2\Tr(\Theta^2) &= \frac{8}{w'}S_\mp^2\Bigg[ \frac{C'_\mp}{A'_\mp} -\frac{1}{4(A'_\mp)^2}\Big(\varepsilon_{ik}\varepsilon_{jl}B'{}^{ij}_\mp B'{}^{kl}_\mp-2(F'{}^\pm)^2\Big)\Bigg] \nn\\
	&= \frac{8}{w'}S_\mp^2A_\pm|_{\mathbb{T}_\pm}\,,
\end{align}
where $A_\pm|_{\mathbb{T}_\pm}$ is the bottom component field of the T-log multiplet constructed out of the chiral multiplet $\Phi'_\mp$ of Weyl weight $w'$. This proves \eqref{TlogZeroSU2}. 

\subsection[Vector multiplets]{\texorpdfstring{Vector multiplets}{Vector multiplets}} \label{app:vectors}
The results from the previous section hold for arbitrary chiral multiplets. We will now specialize to vector multiplets, which are constrained sums of chiral and anti-chiral multiplets of Weyl weight $w=1$. We will show that there exists an equivariantly closed polyform for the field strength $F(W)=\dd W$ of the gauge field $W$ in the vector multiplet.  

For vector multiplets the bilinear equation \eqref{eq:scalar bilinear general chiral} becomes 
\begin{align}\label{appblemma}
	\diff(2X_\pm S_\mp )=\pm\xi\hook \Big[F(W)^\mp -\frac{1}{4}X_\mp T^\mp+\frac{1}{4}X_\pm T^\pm\Big]-\ii Y^{ik}\varepsilon_{kj}\mathcal{K}_{+i}{}^j\, ,
\end{align}
where we have used the identity~\eqref{eq:Identity_cKs}. This then implies
\begin{align}
	\diff(2 X_+S_-- 2X_-S_+)=\xi\hook F(W)\,.
\end{align}
For vector multiplets, the Bianchi identity $\diff F(W)=0$ holds, which implies that the polyform 
\begin{align}
	\Psi_{(F)}=F(W)+2 (X_+S_--X_-S_+)\,
\end{align}
is equivariantly closed, so $\diff_\xi \Psi_{(F)}=0$. This is \eqref{fieldstrengthec} in the main text.

As an aside, we note that if we instead add the two expressions in \eqref{appblemma} we deduce that
\begin{align}
2\dd\big(X_+S_-+X_- S_+\big)& =\xi\hook\big(- *F(W)+\frac{1}{2}X_+T^+-\frac{1}{2}X_- T^-\big)\nonumber\\& \qquad -2\ii \varepsilon_{kj}Y^{ik}\mathcal{K}_{+i}{}^j\,.
\end{align}
We note that $\dd*F(W)\ne 0$, in general.
The term involving $Y^{ij}$ cancels in the difference of the two relations in \eqref{appblemma} but not in their sum, and its interpretation is discussed in section~\ref{sec:FIequivariance}. 

Using a prepotential, vector multiplets can be made into chiral multiplets with Weyl weight $w=2$ for which superconformally invariant Lagrangians exist.
In the next section, we will show that these Lagrangians multiplied by $\vol_4$ are the top-forms of equivariantly closed polyforms.

\subsection[\texorpdfstring{Chiral multiplets with $w=2$}{Chiral multiplets with w=2}]{\texorpdfstring{Chiral multiplets with $w=2$}{Chiral multiplets with w=2}}\label{app:chiraltwo}
For chiral multiplets $\Phi_\pm$ with Weyl weight $w=2$ there exist superconformally invariant Lagrangians,
\begin{align}
	\Psi^\pm_4 = \mathcal{L}_\pm\vol_4= \frac{1}{2}C_\pm \vol_4 \pm \frac{1}{16}A_\pm T^\pm \wedge T^\pm\,.
\end{align}
In this section, we will prove that for supersymmetric configurations $\xi\hook \Psi^\pm_4 =\diff \Psi_2^\pm$ holds, which together with the results in section~\ref{app:genchiral} implies that $\Psi^\pm = \Psi^\pm_4 + \Psi^\pm_2+\Psi^\pm_0$  in~\eqref{eqclosedactwo} is equivariantly closed. 

We will again consider $S$-supersymmetry invariant combinations of spinors, but this time we use the spinor $\Lambda^i_\pm$ in the chiral multiplet $\Phi_\pm$ together with the gravitino $\psi^i_{\mu\mp}$ in the Weyl multiplet, with variations in 
\eqref{chiralsusytfs}, \eqref{susyweylmult}, respectively. We find
\begin{align}\label{eq:larry}
	&\gamma_\mu\delta\Lambda^i_\pm + 3\ii B^{ij}_\pm \varepsilon_{jk} \delta\psi^k_{\mu\mp}+2 \ii (F^\mp)_{\mu}{}^\sigma\delta\psi^i_{\sigma\mp}=\nonumber  \\
	&\frac{\ii}{2}\gamma_\mu\gamma^{ab}\slashed{D}F^\mp_{ab}\epsilon^i_\mp + \ii \gamma_\mu\slashed{D}B^{ij}_\pm \varepsilon_{jk}\epsilon^k_\mp +  C_\pm \gamma_\mu \epsilon^i_\pm+\frac{\ii}{8}\gamma_\mu\big(\slashed{D}A_\pm T^\pm_{ab}+2 A_\pm \slashed D T^\pm_{ab}\big)\gamma^{ab}\epsilon^i_\mp \nonumber \\
	&+6\ii \varepsilon_{jk}B^{ij}_\pm \mathcal{D}_\mu\epsilon^k_\mp -\frac{3}{16}B^{ij}_\pm \varepsilon_{jk}T^\pm_{ab}\gamma^{ab}\gamma_\mu \epsilon^k_\pm  
	+4\ii (F^\mp)_\mu{}^\sigma \mathcal{D}_\sigma\epsilon^i_\mp - \frac{1}{8}(F^\mp)_\mu{}^\sigma T^\pm_{ab}\gamma^{ab}\gamma_\sigma\epsilon^i_\pm\,,
\end{align}
where
\begin{align}
	\mathcal{D}_\mu \epsilon^i_\pm \equiv \nabla_\mu \epsilon^i_\pm \pm \frac12 A_\mu \epsilon^i_\pm + \frac12 \mathcal{V}_{\mu }{}^i{}_j\epsilon^j_\pm\,.
\end{align}
The variations on the left hand side of \eqref{eq:larry} vanish on supersymmetric backgrounds, and taking the product of this equation with $\bar{\epsilon}_{i\mp}$ gives a bilinear equation. The $SU(2)$ and $SO(1,1)$ gauge fields $\mathcal{V}_{\mu}{}^j{}_i$ and $A_\mu$ which appear in the covariant derivatives of the spinors $\epsilon^i_\mp$ and the bosonic fields $F^\mp_{ab}$, $B^{ij}_\pm$, $A_\pm$ and $T^\pm_{ab}$ cancel exactly. The resulting bilinear equation is
\begin{align}
	C_\pm \xi^\flat = *\Big[& S_\mp \diff A_\pm \wedge T^\pm + 2 S_\mp A_\pm \diff T^\pm +4 \diff(S_\mp F^\mp)\pm \frac12 T^\pm \wedge (\xi\hook F^\mp) \nonumber \\
	&-2\diff(B^{ij}_\pm\varepsilon_{jk} \BilinearTwo_{\mp i}{}^k)-\frac{\ii}{2}B^{ij}_\pm \varepsilon_{jk}(\mathcal{K}_{\mp i}{}^k) \wedge T^\pm \Big]\,.
\end{align}
This can now be used to calculate the contraction of $\xi$ into $\Psi^\pm_4=\mathcal{L}_\pm\vol_4$, and we find 
\begin{align}
	\xi\hook \Psi_4^\pm =& -\frac{1}{2}C_\pm * \xi^\flat \pm \frac18 A_\pm(\xi\hook T^\pm)\wedge T^\pm \nonumber \\
	=&\,\diff \Big[ 2S_\mp \big( F^\mp +\frac{1}{2}A_\pm T^\pm\big) - B^{ij}_\pm \varepsilon_{jk} \BilinearTwo_{\mp i}{}^k\Big] \nn\\
	=&\,\diff \Psi^\pm_2\, ,
\end{align}
where the bilinear equation \eqref{eq:scalar bilinear general chiral} has been used, and $\Psi^\pm_2$ is the two-form defined for arbitrary chiral multiplets in equation \eqref{eqclosedw} with $w=2$. We have thus shown that the polyform $\Psi^\pm$ is equivariantly closed, $\diff_\xi \Psi^\pm=0$. 

\subsection{\texorpdfstring{Hypermultiplets}{Hypermultiplets}}
\label{app:hypervanishing}

We consider the single compensating hypermultiplet of
section~\ref{subsec:hyper}. We show that its scalar equations of motion 
are automatically satisfied for smooth bosonic
supersymmetric configurations, and hence that its Lagrangian $\cL_H$ in \eqref{eq:Compensating_cLH} vanishes pointwise.
We work in the K-gauge \eqref{Kgauge}, before imposing the D- and
V-gauges \eqref{eq:Gauge_Fixing_VD}, and keep all auxiliary fields.

The four-dimensional hyperK\"ahler cone is locally flat, so we may
choose a local parallel frame for its $Sp(1)$ connection, with
$t^\alpha{}_\beta$ constant. Equations~\eqref{eq:cDAhyper} and
\eqref{curvatures} give
\begin{equation}\label{eq:hypercommutator}
 [\cD_\mu,\cD_\nu]A_i{}^\alpha
 =-\frac12 R(\cV)_{\mu\nu}{}^j{}_i A_j{}^\alpha
  -\zeta_I F^I_{\mu\nu}t^\alpha{}_\beta A_i{}^\beta\,.
\end{equation}
To differentiate the hyperino equation \eqref{eq:SUSYTransformations_Hyper}, we also use the vanishing
gravitino variation \eqref{susyweylmult} in the form
\begin{equation}\label{eq:hypergravitinotrace}
 	\cD_\mu\epsilon_\pm^i
 =-\frac{\ii}{32}T^\mp_{ab}\gamma^{ab}\gamma_\mu\epsilon_\mp^i
  +\frac{\ii}{2}\gamma_\mu\eta_\mp^i\,,
 \qquad
 \slashed{\cD}\epsilon_\mp^i=2\ii\eta_\pm^i\,.
\end{equation}
Applying $\ii\slashed{\cD}$ to $\delta\zeta_\mp^\alpha$ in
\eqref{eq:SUSYTransformations_Hyper}, the terms proportional to
$(\cD_\mu A_i{}^\alpha)\gamma^\mu\eta_\mp^i$ cancel.
Using \eqref{eq:hypercommutator} and combining the remaining terms
with the hyperino and gaugino variations gives
\begin{align}\label{eq:hyperintegrability}
 \ii\slashed{\cD}\delta\zeta_\mp^\alpha&
 -\frac1{16}T^\mp_{ab}\gamma^{ab}\delta\zeta_\pm^\alpha
 -2\zeta_I X_\pm^I t^\alpha{}_\beta\delta\zeta_\pm^\beta
 -\zeta_I t^\alpha{}_\beta A_i{}^\beta\delta\Omega_\pm^{I i}
 \nonumber\\
 &\quad=\left[
 \cD^\mu\cD_\mu A_i{}^\alpha
 +4\zeta_I\zeta_J X_+^I X_-^J
       t^\alpha{}_\beta t^\beta{}_\gamma A_i{}^\gamma
 -\zeta_IY^{I,jk}\varepsilon_{ki}t^\alpha{}_\beta A_j{}^\beta
 \right]\epsilon_\pm^i
 \nonumber\\
 &\qquad\quad
 +A_i{}^\alpha\left(
 \ii\slashed{\cD}\eta_\mp^i
 -\frac14R(\cV)^\mp_{ab}{}^i{}_j\gamma^{ab}\epsilon_\pm^j
 -\frac1{16}T^\mp_{ab}\gamma^{ab}\eta_\pm^i\right).
\end{align}
This identity uses the vanishing gravitino variation.

The last bracket in \eqref{eq:hyperintegrability} is determined by the Weyl multiplet variations.
Equation~\eqref{effexpression} implies 
\begin{equation}\label{eq:hyperftrace}
	 f_\mu{}^a\gamma^\mu\gamma_a\epsilon_\pm^i
 =\left(-\frac16R-D\right)\epsilon_\pm^i
  \pm\frac12R(A)^\mp_{ab}\gamma^{ab}\epsilon_\pm^i\,.
\end{equation}
Taking $\frac{\ii}{2}\gamma^\mu\delta\phi_{\mu\mp}^i$ from
\eqref{susyweylcomp} and combining it with
$-\frac32\delta\chi_\pm^i$ from \eqref{susyweylmult}, the
derivatives of $T$ and the $R(A)$ terms cancel, giving
\begin{align}\label{eq:hyperweyltrace}
 &\ii\slashed{\cD}\eta_\mp^i
 -\frac14R(\cV)^\mp_{ab}{}^i{}_j\gamma^{ab}\epsilon_\pm^j
 -\frac1{16}T^\mp_{ab}\gamma^{ab}\eta_\pm^i
 \nonumber\\
 &\qquad\qquad\qquad=\left(-\frac16R+\frac12D\right)\epsilon_\pm^i
 -\frac32\delta\chi_\pm^i
 +\frac{\ii}{2}\gamma^\mu\delta\phi_{\mu\mp}^i\,.
\end{align}
Thus, setting the
fermion variations to zero in \eqref{eq:hyperintegrability},
\eqref{eq:hyperweyltrace}, we obtain
\begin{equation}\label{eq:hyperprojectedequation}
 \mathcal E_i{}^\alpha\epsilon_\pm^i=0\,,
\end{equation}
where 
\begin{align}\label{eq:hyperscalarequation}
 \mathcal E_i{}^\alpha\equiv{}&
 \cD^\mu\cD_\mu A_i{}^\alpha
 +\left(-\frac16R+\frac12D\right)A_i{}^\alpha
 \nonumber\\
 &+4\zeta_I\zeta_J X_+^I X_-^J
       t^\alpha{}_\beta t^\beta{}_\gamma A_i{}^\gamma
 -\zeta_IY^{I,jk}\varepsilon_{ki}t^\alpha{}_\beta A_j{}^\beta\,.
\end{align}
The equation $\mathcal E_i{}^\alpha=0$ is the hypermultiplet scalar
equation of motion arising from 
\eqref{eq:Compensating_cLH}: for compactly supported hypermultiplet variations, with the other fields fixed, we have
\begin{equation}\label{eq:hyperactionvariation}
I_H\equiv\int_M\cL_H\,\vol_4\,,
 \qquad  \delta I_H=\int_M\varepsilon^{ij}\Omega_{\alpha\beta}
            \delta A_i{}^\alpha\,\mathcal E_j{}^\beta\,\vol_4\,.
\end{equation}

Using \eqref{commspinmajrel} with $r=0$ and contracting
\eqref{eq:hyperprojectedequation} with $\bar\epsilon_{j\pm}$,
we obtain the bilinear relations
\begin{equation}\label{eq:hyperbilinearequations}
 \bar\epsilon_{j\pm}\epsilon_\pm^i
 =\frac12 S_\pm\delta_j{}^i\,,
 \qquad
 S_\pm\,\mathcal E_j{}^\alpha=0\,.
\end{equation}
At least one of $S_+$ and $S_-$ is positive wherever $\epsilon^i$
is non-zero. Moreover, on a connected component preserving a
non-trivial supersymmetry, the non-zero set of $\epsilon^i$ is dense.
Indeed, if $\epsilon^i$ vanished on an open set, the gravitino
equation would also give $\eta^i=0$ there. The gravitino and
composite connection equations form a homogeneous first-order system
for $(\epsilon^i,\eta^i)$, so uniqueness along curves would force
both to vanish on the entire component. Thus
\eqref{eq:hyperbilinearequations}, together with continuity through
any zeros of the spinor, implies
\begin{equation}\label{eq:hyperEzero}
 \mathcal E_i{}^\alpha=0\,.
\end{equation}
Thus the hypermultiplet scalar equations follow from supersymmetry.

The vanishing of the compensator Lagrangian $\cL_H$ in \eqref{eq:Compensating_cLH} now follows directly.
Indeed with the explicit total derivative in \eqref{eq:Compensating_cLH}, we have
the pointwise identity and its supersymmetric consequence:
\begin{equation}\label{eq:hyperdensityidentity}
 \cL_H=\frac12\varepsilon^{ij}\Omega_{\alpha\beta}
             A_i{}^\alpha\mathcal E_j{}^\beta=0\,.
\end{equation}
We also note that the total derivative in \eqref{eq:Compensating_cLH} is $\frac12\nabla^\mu\nabla_\mu\chi_H$, so after
the D-gauge \eqref{eq:Gauge_Fixing_VD} fixes $\chi_H$ to be constant, the Lagrangian density with this term omitted also vanishes pointwise.
On the supersymmetric locus we may consequently choose the
compensator's equivariant completion to be zero.

Finally, we derive \eqref{eq:LxiChiH} directly from the hyperino supersymmetry equation \eqref{eq:SUSYTransformations_Hyper}. We first calculate
\begin{align}
A_j{}^\beta\varepsilon^{ji}\Omega_{\beta\alpha}\bar\epsilon_{i\pm}\delta\zeta^\alpha_\pm
&=-\ii A_j{}^\beta\varepsilon^{ji}\Omega_{\beta\alpha}\bar\epsilon_{i\pm}\slashed{\cD}A_k{}^\alpha\epsilon^k_\mp
+\chi_H\bar\epsilon_{i\pm}\eta^i_\pm\,,
\end{align}
where we used $A_j{}^\beta\varepsilon^{ji}\Omega_{\beta\alpha}A_k{}^\alpha=\chi_H\delta^i{}_k$.
The gauging term vanishes by the scalar bilinear identity \eqref{eq:hyperbilinearequations} and the tracelessness of the gauging generator $t^\alpha{}_\beta$ defined in \eqref{eq:SU2_Generators}.
Setting $\delta\zeta^\alpha_\pm=0$ and subtracting the two chiralities gives
\begin{align}
0&=A_j{}^\beta\varepsilon^{ji}\Omega_{\beta\alpha}
\big(\bar\epsilon_{i+}\delta\zeta^\alpha_+-\bar\epsilon_{i-}\delta\zeta^\alpha_-\big)\nn\\
&=-\frac12\xi^\mu\partial_\mu\chi_H-\lambda\chi_H\,.
\end{align}
Here we used $\cK_{+i}{}^k-\cK_{-i}{}^k=-\frac{\ii}{2}\delta_i{}^k\xi^\flat$
and $\partial_\mu\chi_H=A_j{}^\beta\varepsilon^{ji}\Omega_{\beta\alpha}\cD_\mu A_i{}^\alpha$.
The latter identity uses the invariance of $\chi_H$ under the internal gauge groups and the K-gauge $b_\mu=0$.
This proves $\cL_\xi\chi_H=-2\lambda\chi_H$.

\subsection[Tensor multiplets]{\texorpdfstring{Tensor multiplets}{Tensor multiplets}}\label{sec:tensorappb}

We first establish the equivariant closure of the tensor field strength
polyform $\Psi^H$. We then prove \eqref{eq:BF_RelativeIdentity} for the
gauge-independent polyform $\Phi^{(\mathrm{GI})}$ and derive the BF
completion \eqref{equivarianttensor} using the global assumptions of
section~\ref{sec:tensorequivariant}.

First, we consider the following linear combination of supersymmetry transformations 
in the Weyl multiplet \eqref{susyweylmult} and the  tensor multiplet \eqref{tensorino}, which eliminates the $S$-supersymmetry parameter $\eta^i$, namely 
\begin{align}
	2\ii L^{i}{}_j\delta \psi_{\mu\mp}^j-\gamma_\mu \delta \varphi^i_\pm =&\, 2\ii L^{i}{}_j\Big( 2 \nabla_\mu \epsilon^j_\mp \mp A_\mu \epsilon^j_\mp + \mathcal{V}_\mu{}^j{}_k\epsilon^k_\mp + \frac{\ii}{16}T^\pm_{ab}\gamma^{ab}\gamma_\mu \epsilon^j_\pm\Big) \nn\\
	&+\ii \varepsilon_{kj}\gamma_\mu \slashed{D}L^{ik}\epsilon^j_\mp\mp \ii \gamma_\mu \slashed{H}\epsilon^i_\mp-G_\pm\gamma_\mu\epsilon^i_\pm\,.
\end{align}
We can multiply this equation on the left by $\bar{\epsilon}_{i\pm}\gamma_\nu$ and anti-symmetrize the $\mu$ and $\nu$ indices to get another equation, where the left hand side vanishes for supersymmetric configurations. Furthermore, taking the conjugate of the equation obtained this way and adding the two equations, we find the bilinear equation
\begin{align}
	\xi\lrcorner H = \diff(2\ii L^{i}{}_j\mathcal{K}_{+i}{}^j)=\diff(2\ii L^{i}{}_j\mathcal{K}_{-i}{}^j)\,.
\end{align}
With $\Psi^H_1\equiv 2\ii L^i{}_j\mathcal{K}_{+i}{}^j
=2\ii L^i{}_j\mathcal{K}_{-i}{}^j$, the Fierz identity
\begin{align}
	\xi\lrcorner\,\mathcal{K}_{\pm i}{}^j = \mp\ii S_+S_-\delta_i{}^j\,,
\end{align}
and $L^i{}_i=0$ then give $\xi\lrcorner\Psi^H_1=0$. Together with $\diff H=0$
and the differential relation above, this shows that the polyform
\begin{align}
\Psi^{H} = H + 2\ii L^{i}{}_j\cK_{+i}{}^j=H + 2\ii L^{i}{}_j\cK_{- i}{}^j\,,
\end{align}
also given in \eqref{equivariantcompletionH}, is equivariantly closed, $\diff_\xi \Psi^H=0$.

We next prove \eqref{eq:BF_RelativeIdentity} for the polyform
defined in \eqref{eq:BF_GaugeInvariantPolyform}. The $S$-supersymmetry
parameter $\eta^i$ cancels in the following combination of gravitino,
tensorino and gaugino variations:
\begin{align}
	3\ii  L^{i}{}_j (X_-\delta\psi^j_{\mu+}-X_+\delta\psi^j_{\mu-})+ \gamma_\mu (X_+\delta\varphi^i_+-X_-  \delta\varphi^i_-)+\frac{1}{2}L^{i}{}_j\gamma_\mu (\delta\Omega_+^j-\delta\Omega_-^j) \,.
\end{align}
On a supersymmetric configuration this vanishes. Contracting with
$\bar\epsilon_i$ and inserting \eqref{susyweylmult}, \eqref{vmsusytransf}
and \eqref{tensorino} gives the Hodge dual of the bilinear equation
\begin{align}\label{TensorVectorBilinear}
	\Big( X_+ G_+ +X_-G_--\frac{1}{2}Y^{ij}L_{ij}\Big)&\xi\lrcorner \vol_4-\Big( \Psi_{(F)0}H+ \Psi^H_1 \wedge F(W)\Big) \nn\\
	&=  \diff\Big(2 X_+ L^{i}{}_j \BilinearTwo_{-i}{}^j+2X_-L^{i}{}_j\BilinearTwo_{+i}{}^j\Big)\,.
\end{align}
Equation~\eqref{TensorVectorBilinear} is the degree three component
of \eqref{eq:BF_RelativeIdentity}. For the degree one component, the
Fierz identity 
\begin{align}
 L^{i}{}_j(\xi\lrcorner \BilinearTwo_{\pm i}{}^j)
 =\mp2\ii L^i{}_jS_\pm\mathcal K_{+i}{}^j
 =\mp S_\pm\Psi^H_1
\end{align}
gives
\begin{align}
 \xi\lrcorner\Phi^{(\mathrm{GI})}_2
 =2(X_+S_--X_-S_+)\Psi^H_1
 =\Psi_{(F)0}\Psi^H_1\,.
\end{align}
Together these establish $\diff_\xi\Phi^{(\mathrm{GI})}
=-\Psi^H\wedge\Psi_{(F)}$. The product on the right is equivariantly
closed because both factors are. These statements require neither field
equations nor a global tensor potential.

Under the global assumptions of section~\ref{sec:tensorequivariant},
\eqref{susygaugeeone} gives $\diff_\xi(E+\sigma)=\Psi^H$.
Since $E+\sigma$ is even, the Leibniz rule then gives
\begin{align}
 \diff_\xi\Big[\Phi^{(\mathrm{GI})}+(E+\sigma)\wedge\Psi_{(F)}\Big]
 =-\Psi^H\wedge\Psi_{(F)}+\Psi^H\wedge\Psi_{(F)}=0\,.
\end{align}
This proves the equivariant closure of the BF completion
\eqref{equivarianttensor}.

\section{Localization for bolts}\label{app:bolts}

In this appendix we give further details of the bolt contributions
in section~\ref{specactionssec}. We first obtain genus zero bolt
formulas by a limit of nut contributions, and then give direct
component proofs of the Weyl-squared and T-log relations
\eqref{WTbolt} for bolts of arbitrary genus.

\subsection{From nuts to bolts}\label{app:nutstobolts}

Consider a localization calculation with $\xi$ acting on a four-manifold
$M$ under the torus action assumptions of section~\ref{sec:BVAB}, and an invariant
two-sphere $S^2\subset M$. Suppose that $\xi$ acts non-trivially on $S^2$, so that
it fixes precisely two points, which we call the north ($N$) and south ($S$) pole.
We assume that these are isolated fixed points (nuts) in $M$.
The weights $b_i^N$, $b_i^S$, $i=1,2,$ at the poles can then be written as: 
\begin{align}\label{S2nutweights}
b_1^N&\equiv b\,,\qquad b_2^N =\varepsilon\,,\nn\\
b_1^S&=-\varepsilon\,,\qquad b_2^S=b+\varepsilon\mskip1mu p\,.
\end{align}
Here we have introduced the notation $p\equiv -\int_{S^2}c_1(\mathcal{N})$, 
so that the normal bundle of $S^2\subset M$ is $\mathcal{N}=\mathcal{O}(-p)\rightarrow 
S^2$. Further discussion of how to derive the weights \eqref{S2nutweights} 
may be found in  \cite{BenettiGenolini:2024hyd} (and see (4.13) of \cite{BenettiGenolini:2025icr}). In particular $\pm \varepsilon$ is the weight of $\xi$ on the tangent 
spaces to the north and south poles of $S^2$. We consider a smooth family
of supersymmetric configurations and their equivariant forms for which, as
$\varepsilon\rightarrow0$ with $b\neq0$ fixed, this two-sphere becomes a bolt
fixed point set. Notice that 
this bolt has a single chirality, and hence the spinor chiralities at its poles must 
be equal. We thus take both nuts to have the 
same chirality $\mp$ in what follows.\footnote{Poles of opposite chirality cannot approach a smooth connected bolt with a non-vanishing supersymmetry spinor.}

In this set-up one can derive the bolt formula \eqref{Iboltagain} for the actions $I_\pm$,
starting from the nut formula \eqref{genclocresult}, in the special 
case that the bolts are genus $g=0$ two-spheres, so that $\int_{S^2}c_1(\mathcal{T}) = 
2$. To see this, as an illustration let us focus on the localized contribution of the Weyl-squared 
equivariant form $\Psi^\pm|_{\mathbb{W}^2_\pm}$. The nuts, both of chirality $\mp$, at the north and south poles 
contribute 
\begin{align}
\sum_{a=N,S}\frac{(2\pi)^2}{b_1^ab_2^a}\Psi^\pm_0 |_{\mathbb{W}^2_\pm} = 
\sum_{a=N,S} \pm \frac{256\pi^2}{b_1^ab_2^a}(b_1^a\mp b_2^a)^2 
\stackrel{\varepsilon\rightarrow 0}{\longrightarrow} \pm 256\pi^2(-p \mp 4)\, ,
\end{align}
where we have used \eqref{weylsqchiraldecomp}, \eqref{eqclosedactwo}, \eqref{b1pmb2}, and the weights \eqref{S2nutweights}. 
On the other hand, in this limit we may instead use the general BVAB formula \eqref{genFP}, and equate:
\begin{align}\label{nuttobolt}
 \pm 256\pi^2(-p \mp 4) = \frac{2\pi}{b}\int_{S^2}\Psi^\pm_2|_{\mathbb{W}^2_\pm} 
\pm 256\pi^2 p\, ,
\end{align}
where the last term is the last term in \eqref{genFP}, 
$\Psi^\pm_0|_{\mathbb{W}^2_\pm} = \pm 64b^2$ at the bolt $S^2$. Rearranging \eqref{nuttobolt}
 gives
\begin{align}
\int_{S^2} \Psi^\pm_2|_{\mathbb{W}^2_\pm}  = -256 \pi b \Big[2 \mp \int_{S^2}c_1(\mathcal{N})\Big]\, ,
\end{align}
which is precisely the first formula in \eqref{WTbolt} in the genus $g=0$ case.  
A similar derivation holds for the T-log multiplet in \eqref{WTbolt} and also for a vector multiplet. For the latter, integrating the gauge field flux on the $S^2$ and using BVAB we deduce (see equation (8) of \cite{BenettiGenolini:2024hyd}) that 
\begin{align}
2\varepsilon\mskip1mu \mathfrak{p}^I(S^2)=\Psi_{(F)0}^I|_N-\Psi_{(F)0}^I|_S\,.
\end{align}
At a nut we have $S_\mp X^I_\pm|_{\mathrm{nut}\mp}=\pm\tfrac12 \Psi^I_{(F)0}|_{\mathrm{nut}\mp}$, and one can similarly recover the full bolt formula 
 \eqref{Iboltagain} for the actions $I_\pm$ by taking the $\varepsilon\rightarrow 0$ limit of the nut formula \eqref{genclocresult}.

\subsection{Equivariant form for Weyl-squared multiplet}\label{app:Weyl2}

In this subsection we analyse the equivariant form for the Weyl-squared multiplet $\mathbb{W}^2_\pm$ in more detail. This is given by substituting the component fields \eqref{weylsqchiraldecomp} for $\mathbb{W}^2_\pm$ into the general equivariantly closed form \eqref{eqclosedactwo} for a chiral multiplet of weight $w=2$. We focus on  
 evaluating the integral of the two-form $\Psi^\pm_2$ over a bolt fixed point set $\Sigma_\mp$ of chirality $\mp$. 

We first note that the curvature tensor $\cR(M)^{cd \mp}{}_{ab}$ appearing 
in $F^\mp_{ab}|_{\mathbb{W}^2_\pm}$ is defined in 
\eqref{curvatures}, \eqref{modcurvatures}, with the projection 
\begin{align}
\cR(M)^{cd \mp}{}_{ab}\equiv \cR(M)^{cd }{}_{ef}(\mathbb{P}^\mp)^{ef}_{ab}\, .
\end{align}
Here we have defined the operators
\begin{align}
(\mathbb{P}^\mp)^{ef}_{ab} \equiv \frac{1}{2}\Big(\delta^{[e}_{[a}\delta^{f]}_{b]}
\mp \frac{1}{2}\varepsilon^{ef}{}_{ab}\Big)\, ,
\end{align}
which project onto anti-self-dual/self-dual tangent space indices, so that 
for example
\begin{align}\label{Tprojections}
(\mathbb{P}^\mp)^{ef}_{ab}\mskip2mu T^\mp_{ef} = T^\mp_{ab}\, , \quad 
(\mathbb{P}^\mp)^{ef}_{ab}\mskip2mu T^\pm_{ef} =0\, .
\end{align}
On the other hand, the identity \eqref{Weylsymmetry}  together with \eqref{modcurvatures} allows us to write
\begin{align}\label{dropprojection}
T^\mp_{cd}\mskip2mu \cR(M)^{cd \mp}{}_{ab} = T^\mp_{cd}\mskip2mu \cR(M)^{cd}{}_{ab} = T^\mp_{cd}\mskip2mu R(M)^{cd}{}_{ab} + \frac{1}{32}
(T^\mp)^2 T^\pm_{ab}\, .
\end{align}
Substituting \eqref{weylsqchiraldecomp} into the general equivariantly closed form \eqref{eqclosedactwo}, the last term in \eqref{dropprojection} precisely cancels the $A_\pm T^\pm$ term in $\Psi^\pm_2$.
For the remaining term, contracting the $SU(2)$ indices in \eqref{weylsqchiraldecomp} gives
\begin{align*}
\left.B^{ij}_\pm\right|_{\mathbb{W}^2_\pm}\varepsilon_{jk}
=-16\,T^{\mp cd}R(\cV)_{cd}{}^i{}_k\,,
\end{align*}
where we used that $R(\cV)_{cd}{}^i{}_j$ is traceless. We therefore obtain the compact expression
\begin{align}\label{Psi2Weyl}
\Psi^\pm_2|_{\mathbb{W}^2_\pm} = 16 T^{\mp cd}\left[-S_\mp R(M)_{cdab}\mskip1mu e^a\wedge e^b
+ R(\cV)_{cd}{}^i{}_k \BilinearTwo_{\mp i}^{\ \ \ k}\right]\, .
\end{align}

We would now like to compute the bolt integral $\int_{\Sigma_\mp}\Psi^\pm_2|_{\mathbb{W}^2_\pm}$, to obtain the first equation in  \eqref{WTbolt}. 
At a bolt $\Sigma_\mp$ we have from \eqref{dxieqappendix} 
that $S_\mp T^\mp = \pm 2 (\diff\xi^\flat|_{\Sigma_{\mp}})^\mp$. On the other hand, 
we may choose a local orthonormal frame so that $e^1$, $e^2$ 
form a frame for the bolt $\Sigma_\mp$, with $e^3$, $e^4$ a frame for the normal directions. 
Recall that we write $\xi=b\mskip1mu \partial_{\varphi}$, where $\partial_{\varphi}$ 
rotates the $\R^2$ spanned by the $e^3$, $e^4$ directions with weight 1. It follows that in this frame
\begin{align}\label{dxiBoltMatrix}
\diff\xi^\flat = 2b\begin{pmatrix} 0 & 0 & 0 & 0 \\ 0 & 0 & 0 & 0 \\ 0 & 0 & 0 &1\\
0 & 0 & -1 & 0\end{pmatrix}\quad \Longrightarrow \quad 
S_\mp T^\mp = 2b\begin{pmatrix} 0 & -1 & 0 & 0 \\ 1 & 0 & 0 & 0 \\ 0 & 0 & 0 & \pm 1\\
0 & 0 & \mp 1 & 0\end{pmatrix}\, .
\end{align}
Using \eqref{curvatures} and the expression for $S_\mp T^\mp$ above, we find that the Weyl-squared two-form pulled back to a bolt $\Sigma_\mp$ is given by 
\begin{align}	\label{WeylSquaredTwoFormBolt}
	\Psi^\pm_2|_{\bW^2_\pm} =&\, -128b  (R_{1212}\mp R_{1234})e^1\wedge e^2 \nn\\
	& -128 b\Big(f_{11}+f_{22}+\frac{1}{2S_\mp}(R(\cV)_{12}{}^i{}_j\mp R(\cV)_{34}{}^i{}_j)(\BilinearTwo_\mp{}^j{}_i)_{12}\Big)e^1\wedge e^2\,.
\end{align}

We will now prove the first equation in  \eqref{WTbolt}. Our strategy is to first relate the Weyl-squared two-form restricted to a bolt to the two-form $\Tr(\PsiSU^2)_2=\Tr(2R(\cV)\Theta)$. Then we will show that in de Rham cohomology, this two-form restricted to a bolt is given by first Chern classes of bolt normal and tangent bundle, which gives the wanted expression for the integral of $\Psi^\pm_2|_{\bW^2_\pm}$.

For the rest of this section $a,b,c=1,2$ will denote bolt tangent indices, and $A,B,C,D=1,2,3,4$ will ambient frame indices. Furthermore, all equations on differential forms should be understood as pulled back to the bolt $\Sigma_\mp$.  First, we can use $\delta\phi^i_{\mu\pm}=0$ to get an expression for $\cD_a\eta^i_\pm$ which contracted with $\ii S_\mp^{-1}\bar\epsilon_{i\mp}\gamma^a$ gives
\begin{align}	\label{DetaContraction}
	\frac{\ii}{S_\mp} \bar\epsilon_{i\mp}\gamma^a\cD_a\eta^i_\pm =& \frac{1}{S_\mp}f_{aB}(\bar{\epsilon}_{i\mp}\gamma^a\gamma_B\epsilon^i_\mp)-\frac{1}{8S_\mp}R(\cV)_{CD}{}^i{}_j(\bar\epsilon_{i\mp}\gamma^a\gamma^{CD}\gamma_a\epsilon^j_\mp) \nn\\
	& - \frac{1}{4S_\mp} R(A)_{CD}(\bar\epsilon_{i\mp}\gamma^a\gamma^{CD}\gamma_a\gamma_5\epsilon^i_\mp)\,,
\end{align}
where we used that the term involving $\slashed{D}T^\pm$ in \eqref{susyweylcomp} vanishes because $\epsilon_\pm=0$ on $\Sigma_\mp$. 
We note the identities 
\begin{align}
	\qquad\sum_{a=1}^2\gamma^a\gamma^{12}\gamma_a&=-2\gamma^{12}\,,& \sum_{a=1}^2\gamma^{a}\gamma^{34}\gamma_a&=2\gamma^{34} \nn\\
	\qquad\sum_{a=1}^2\gamma^a\gamma^{bn}\gamma_a&=0\,,& \gamma^{34}\epsilon_\mp &= \pm \gamma^{12}\epsilon_\mp\,,
\end{align}
for $b=1,2$ and $n=3,4$. Using this to simplify \eqref{DetaContraction} gives
\begin{align}
	\frac{\ii}{S_\mp} \bar\epsilon_{i\mp}\gamma^a\cD_a\eta^i_\pm= f_{11}+f_{22}+\frac{1}{2S_\mp}\big( R(\cV)_{12}{}^i{}_j\mp R(\cV)_{34}{}^i{}_j\big)(\BilinearTwo_\mp{}^j{}_i)_{12}\,.
\end{align}
This is precisely the expression in the second line of \eqref{WeylSquaredTwoFormBolt}, so we have shown 
\begin{align}	\label{WeylTwoDeta}
	\Psi^\pm_2|_{\bW^2_\pm} = -128b\Big(R_{1212}\mp R_{1234} + \frac{\ii }{S_\mp}(\bar\epsilon_{i\mp}\gamma^{a}\cD_a\eta^i_\pm)\Big) e^1\wedge e^2\,.
\end{align}

On the other hand, the vanishing gravitino variation $\delta\psi^i_\mu=0$ implies the identity
\begin{align}	\label{DEpsBolt1}
 \ii\gamma_\mu\eta^i_\pm=	2\cD_\mu \epsilon^i_\mp \,,
\end{align} 
which implies
\begin{align}	\label{DetaCommut}
	 \frac{\ii}{S_\mp}\bar{\epsilon}_{i\mp}\gamma^{a}\cD_a\eta^i_\pm = \frac{4}{S_\mp}\bar{\epsilon}_{i\mp}\gamma^{12}\cD_{[1}\cD_{2]}\epsilon^i_\mp\,.
\end{align}
The commutator of two covariant derivatives acting on $\epsilon^i_\mp$, given in \eqref{cDsusySpinors}, gives 
\begin{align}	\label{commutatorcD}
	\cD_{[\mu}\cD_{\nu]}\epsilon_\mp^i=\frac18R_{\mu\nu}{}^{AB}\gamma_{AB}\epsilon^i_\mp \mp \frac14 R(A)_{\mu\nu}\epsilon^i_\mp+\frac14R(\cV)_{\mu\nu}{}^i{}_j\epsilon^j_\mp\,.
\end{align}
Inserting this into \eqref{DetaCommut}, we get
\begin{align}	\label{dEtaSU2}
	 \frac{\ii}{S_\mp}\bar{\epsilon}_{i\mp}\gamma^{a}\cD_a\eta^i_\pm = -R_{1212} \mp R_{1234} \mp \frac{1}{2b}\Tr(R(\cV)_{12}\Theta)\,.
\end{align}
Here we used that $\bL_\xi\epsilon^i=0$ implies $\bar\epsilon_{j\mp}\gamma^{12}\epsilon^i_\mp=\mp S_\mp (2b)^{-1}\BilinearSU{i}{j}$ on the bolt, using also the Fierz identity $\bar\epsilon_{j\mp}\epsilon^i_\mp=\frac12S_\mp\delta_j{}^i$ of \eqref{eq:hyperbilinearequations}.
Using this, the expression for the Weyl-squared two-form in \eqref{WeylTwoDeta} becomes 
\begin{align}	 
	\label{WeylSquared2formSU2}
	\Psi^\pm_2|_{\bW^2_\pm} &= \pm 64 \Tr(R(\cV)\Theta) \pm 256 b \, R_{1234}e^1\wedge e^2 \nn\\
	&=\pm 32\Big(2\Tr(R(\cV)\Theta){}+2 \Omega^{AB}(\diff\xi^\flat)_{AB}\Big)\,,
\end{align} 
where $\Omega^{AB}\equiv\tfrac12R_{\mu\nu}{}^{AB}\diff x^\mu\wedge\diff x^\nu$
is the curvature two-form of the Levi--Civita connection, with $R_{\mu\nu}{}^{AB}$ defined in \eqref{eq:app_Curvature}.  For convenience we also recall \eqref{WeylSquaredZeroSU2}, which holds at a fixed point where the supersymmetry spinor $\epsilon^i$ has chirality $\mp$, and we write it as 
\begin{align}	\label{WeylSquared0formSU2}
	\Psi^\pm_0|_{\bW^2_\pm}= \pm 32\Big[ \Tr(\Theta^2)+\frac{1}{2}(\diff\xi^\flat)_{AB}(\diff\xi^\flat)^{AB}\Big]\,.
\end{align}
Equations \eqref{WeylSquared2formSU2} and \eqref{WeylSquared0formSU2} will allow us to establish an equality of equivariant cohomology classes in appendix \ref{app:Euler}.

We will now relate $\Tr(R(\cV)\Theta)$ and thus $\Psi^\pm_2|_{\bW^2_\pm}$ to first Chern forms of bolt normal and tangent bundle. On the bolt we have $S_\mp \neq 0$, so the vector
\begin{align}\label{eq:qBoltDefinition}
	q_\mp^\mu= \frac{1}{S_\mp} \rho_\mp^\mu\,,
\end{align}
is well-defined there.
The Fierz identity \eqref{FierzMixOneForm} can then be written as
\begin{align}	\label{fierzRhoBolt}
	\eta^i_\pm = -\ii q_\mp^\mu \gamma_\mu\epsilon^i_\mp\,.
\end{align}
This implies that \eqref{DEpsBolt1} becomes
\begin{align}	\label{DEpsBolt2}
	\cD_\mu \epsilon^i_\mp = \frac{\ii}{2}\gamma_\mu\eta^i_\pm = \frac{1}{2}q^\nu_\mp\gamma_\mu\gamma_\nu\epsilon^i_\mp\,.
\end{align}
Recall that $\bL_\xi \epsilon^i =0$ and $\bL_\xi \eta^i=-\ii (\partial_\mu\lambda) \gamma^\mu \epsilon^i$, where the Lie derivatives are defined in \eqref{LxiEpsilonDef} and \eqref{LxiEtaDef}. Contracting $\nabla_{(\mu}\xi_{\nu)}=\lambda g_{\mu\nu}$ with a bolt tangent vector and using that $\xi$ vanishes identically along the bolt implies $\lambda=0$ there. Furthermore, on the bolt $\theta=\mp \lambda=0$, and the Lie derivative equations become 
\begin{align}	\label{LieBothBolt}
	\Big( \frac{1}{8}(\diff\xi^\flat)_{AB}\gamma^{AB}\delta^i{}_j+\frac{1}{2}\BilinearSU{i}{j}\Big)\epsilon^j_\mp & = 0\,,\nonumber\\ \Big( \frac{1}{8}(\diff\xi^\flat)_{AB}\gamma^{AB}\delta^i{}_j+\frac{1}{2}\BilinearSU{i}{j}\Big)\eta^j_\pm & =-\ii(\partial_\mu\lambda)\gamma^\mu\epsilon^i_\mp\,.
\end{align}
Combining \eqref{fierzRhoBolt} with the second equation of \eqref{LieBothBolt} and subtracting the first equation of \eqref{LieBothBolt} multiplied by $-\ii q^\mu_\mp\gamma_\mu$, the $\Theta$ terms cancel and we find the equation
\begin{align}
	[q_\mp^\mu (\diff\xi^\flat)_{\mu\nu}+ 2\partial_\nu \lambda]\gamma^\nu \epsilon^i_\mp = 0\,.
\end{align}
Squaring this equation and using $\epsilon^i_\mp\neq 0$ on $\Sigma_\mp$ gives
\begin{align}	\label{qIntoDXi}
	2\partial_\nu\lambda = -q_\mp^\mu (\diff\xi^\flat)_{\mu\nu} =-(q_\mp^\perp)^n(\diff\xi^\flat)_{n\nu}\,,
\end{align}
where $q^\perp_\mp$ is the bolt normal component of $q_\mp$, and we used that $\eqref{dxiBoltMatrix}$ implies that $\diff\xi^\flat$ annihilates the tangent directions.

Now we use Theorem 3.1 of \cite{Belgun:2011essential}, which states that connected components of the zero set of a conformal Killing vector are \textit{totally umbilical}. For a bolt, this means that the second fundamental form $\fund$ is given by
\begin{align}
	\fund_{ab}=g_{ab}H\,,
\end{align}
where $H$ is the \textit{mean curvature}, which is a section of the bolt normal bundle $N\Sigma_\mp$, and $a,b$ are bolt tangent frame indices. On a bolt, Lemma 2.3 of \cite{Belgun:2011essential}, together with total umbilicity, implies
\begin{align}
	2\partial_\nu\lambda = H^n (\diff\xi^\flat)_{n\nu}\,.
\end{align}
Together with \eqref{qIntoDXi} this implies $ (\diff\xi^\flat)^{\mu n}(q_\mp^\perp + H)_n=0$. The first equation in \eqref{dxiBoltMatrix} implies that the action of $\diff\xi^\flat$ on the normal components is invertible, so we conclude
\begin{align}
	q_\mp^\perp = -H\,.
\end{align}
This shows that the second fundamental form of a bolt is entirely determined by $q_\mp^\perp$, which is built from bilinears.

We now apply the covariant derivative $\cD_a$ in the bolt tangent direction to the Fierz identity \eqref{fierzRhoBolt}, and we find
\begin{align}
	\cD_a \eta^i_\pm =& -\ii (\nabla_a q_\mp)^B \gamma_B\epsilon^i_\mp- \ii q^B_\mp \gamma_B\cD_a\epsilon^i_\mp \nn\\
	=&  -\ii (\nabla_a q_\mp)^B \gamma_B\epsilon^i_\mp -\frac{\ii}{2}q_\mp^Bq_\mp^C\gamma_B\gamma_a\gamma_C\epsilon^i_\mp\,,
\end{align}
where we used that $q_\mp$ is uncharged under the $SU(2)$ and $SO(1,1)$ R-symmetries in the first equality, and for the second equality we inserted \eqref{DEpsBolt2}. Note that $\sum_{a=1}^{2}\gamma^a\gamma_b\gamma_a=0$ for $b=1,2$ and $\sum_{a=1}^{2}\gamma^a\gamma_n\gamma_a=-2\gamma_n$ for $n=3,4$, so contracting the above equation with $\ii S_\mp^{-1}\bar\epsilon_{i\mp}\gamma^a$ gives
\begin{align}	\label{NablaqEta}
	\frac{\ii}{S_\mp} \bar\epsilon_{i\mp}\gamma^a\cD_a\eta^i_\pm &= (\nabla_a q^{\parallel}_\mp)^a+(\nabla_a q^{\perp}_\mp)^a - |q_\mp^\perp|^2 \nn\\
	&= (\nabla^\Sigma_a q^\parallel_\mp)^a +|H|^2\,,
\end{align}
where $q^\parallel_\mp$ denotes the component of $q_\mp$ tangent to the bolt. For the second equality, we used $g(\nabla_a q^\perp_\mp,e^a)=-g(q^\perp_\mp,\nabla_a e^a)=-g(q^\perp_\mp,\fund_a{}^a)=-2g(q^\perp_\mp,H)=2|H|^2$. 
Thus \eqref{dEtaSU2} and \eqref{NablaqEta} imply 
\begin{align}
	\Tr(R(\cV)\BilinearSU{}{})= \mp 2b(R_{1212}+|H|^2\pm R_{1234})e^1\wedge e^2
\pm \diff_\Sigma\big[2b*_\Sigma(q^\parallel_\mp)^\flat\big]\,,
\end{align}
where $(q^\parallel_\mp)^\flat$ is the metric dual one-form.
Note that $q^\parallel_\mp$ is defined globally on $\Sigma_\mp$. The Gauss equation gives a relation between the ambient curvature, and the curvature $R^{\cT}$ built from covariant derivative $\nabla^\Sigma$ of the bolt tangent bundle, and we find 
\begin{align}
	R^{\cT}_{1212} = R_{1212}{}+|H|^2\,.
\end{align}
The Ricci equation gives a relation between the ambient curvature, and the curvature $R^{\cN}$ of the bolt normal bundle, and we find
\begin{align}
	R^{\cN}_{1234}= R_{1234}\,.
\end{align} 
In de Rham cohomology of  $\Sigma_\mp$, we have $[R_{1212}^{\cT}e^1\wedge e^2]=2\pi c_1(\cT)$ and $[R_{1234}^{\cN}e^1\wedge e^2]=2\pi c_1(\cN)$.
This means that in de Rham cohomology of the bolt $\Sigma_\mp$, we have
\begin{align} \label{SU2boltCoho}
	\big[ \Tr(R(\cV)\BilinearSU{}{})\big]=\mp 4\pi b\big(c_1(\cT)\pm c_1(\cN)\big)\,,
\end{align}
which together with \eqref{WeylSquared2formSU2} implies
\begin{align} 
	\big[\Psi^\pm_2|_{\bW^2_\pm}\big] = -256\pi b\big(c_1(\cT)\mp c_1(\cN)\big)\,.
\end{align}
Bolts are compact without boundary, so integrals of two-forms over a bolt only depend on their cohomology class, and we get 
\begin{align}
	\int_{\Sigma_\mp}\Psi^\pm_2|_{\bW^2_\pm} = -256\pi b \int_{\Sigma_\mp} [c_1(\cT)\mp c_1(\cN)]\,.
\end{align}
We have thus proven the first equation in \eqref{WTbolt}.

\subsection[Equivariant form for the T-log multiplet]{Equivariant form for the T-log multiplet}\label{app:Tlog}

We now prove the T-log identity \eqref{eq:TlogBoltRelation}, and hence
 the bolt relation \eqref{WTbolt}, for the conformal Killing vector of a
 supersymmetric configuration. The source multiplet $\Phi'_\pm$ is assumed
 supersymmetric, with a smooth nowhere-zero lowest component in a
 neighbourhood of the bolt. We do not impose any equations of motion.

The proof uses a local conformal gauge. Every point of the bolt is a
 non-isolated zero of $\xi$, so Theorem~1.2 of \cite{Belgun:2011essential}
 guarantees a neighbourhood with a conformally related metric for which
 $\xi$ is Killing. We implement this rescaling by a Weyl transformation
 of the full supergravity configuration, including the source multiplet
 and supersymmetry parameters, followed by a compensating K-transformation
 restoring $b_\mu=0$. The vector $\xi$, its zero set and the normal
 rotation parameter $b$ are unchanged.

We perform the component calculation in these local Killing gauges,
 reusing the same symbols for the transformed fields. At the end we
 verify that the resulting two-form identity, including the explicit
 one-form $\beta_\pm$, is conformally invariant. This returns the identity
 to the original supergravity metric and ensures agreement on overlaps.
 No globally Killing representative or compact torus assumption is needed
 for this bolt identity.

Consider a negative chirality bolt $\Sigma=\Sigma_-$, using the adapted
frame of \eqref{dxiBoltMatrix}, with $a=1,2$ tangent and $n=3,4$ normal
indices. We abbreviate $S=S_-$ and $q=q_-$, where $q_-$ is defined in
\eqref{eq:qBoltDefinition}. In the local Killing gauge, the bolt is
 totally geodesic and $q$ is tangent to it.  Throughout this subsection, the unprimed fields
$(A_-,B^{ij}_-,F^+_{AB},C_-)$ and $(\Psi_-^i,\Lambda_-^i)$
denote the bosonic and fermionic components of $\log\Phi'_-$,
respectively; primes label components of $\Phi'_-$ itself.
In particular, $A_-=\log|A'_-|$ on a real non-zero branch.  The logarithmic
transformation laws follow by differentiating the chiral multiplet
$(\Phi'_-)^s$ at $s=0$ \cite{Butter:2013lta}. In particular,
$\cD A_-=\diff A_--w'A$ in the K-gauge, and the first fermion variation
contains $2w'\eta_-^i$. It is useful to define
\begin{align}\label{eq:TlogBoltVariables}
\widetilde B^i{}_j&\equiv B_-^{ik}\varepsilon_{kj}-\frac{w'}S\Theta^i{}_j\,,
&y&\equiv\diff A_--w'A+w'q^\flat\,,\nn\\
p&\equiv F^+_{12}\,,
&z_A&\equiv\cD^B F^+_{BA}\,.
\end{align}
Here $A$ without a subscript is the $SO(1,1)$ connection. Derivatives of
$p$ below mean the corresponding components of covariant derivatives of
the full two-form $F^+$; in particular, normal derivatives are taken
before restriction to the bolt.

On the bolt, the lifted symmetry forces the mixed tangent--normal
components of $F^+$ and the normal components of $y$ to vanish.
Using $\Theta\epsilon_-=-b\gamma^{12}\epsilon_-$, the two source fermion
equations give
\begin{align}\label{eq:TlogSourceOnBolt}
\widetilde B=-\frac{2p}{b}\Theta\,,\qquad
C_-=\frac{w'b^2}{2S^2}\,.
\end{align}
The second identity also follows from \eqref{TlogZeroSU2}.
We will show that the required globally defined one-form is
\begin{align}\label{eq:TlogBoltOneForm}
\beta_- =8S z_a e^a+8Sp *_\Sigma q^\flat-4b *_\Sigma y\,.
\end{align}
All one-forms in this equation are pulled back to $\Sigma$, and
$*_\Sigma$ uses the convention stated in appendix~\ref{app:convids}.

The first step is to control the normal derivatives of the source
fields. Extend $q=\rho_-/S$ by the same bilinear formula to a
neighbourhood where $S\ne0$. Fierz identities give
$\epsilon_+=\ii\slashed\xi\epsilon_-/(2S)$ and
$\eta_-+\Theta\epsilon_-/(2S)=-\slashed\xi\slashed q\epsilon_-/(2S)$.
The shifted first fermion equation is therefore
\begin{align}\label{eq:TlogShiftedSource}
\left(\widetilde B^i{}_j-\frac12F^+_{AB}\gamma^{AB}\delta^i{}_j\right)
\epsilon_-^j
=2\ii\slashed y\epsilon_+^i
+\frac{2w'}S(\xi\cdot q)\epsilon_-^i\,.
\end{align}
Apply $\cD_n\cD^n$ to this equation and contract with
$S^{-1}\bar\epsilon_{i-}\gamma^{12}$. The last term has vanishing value
and first normal derivative at the bolt, while its second derivative
multiplies $\epsilon_-$ and drops out of this contraction. Using the
full gravitino and composite S-connection equations
\eqref{susyweylmult}, \eqref{susyweylcomp} to differentiate the spinors
gives
\begin{align}\label{eq:TlogNormalSource}
\frac1{2b}\Tr(\Theta\cD_n\cD^n\widetilde B)
-2\cD_n\cD^np+\frac{2b}S\nabla_n y^n
={}&4q\cdot\big(*_\Sigma z-\cD_\Sigma p-pq^\flat\big)
+\frac{4b}S q\cdot y\,.
\end{align}
Here $z$ denotes the tangential one-form $z_a e^a$. In obtaining this
identity we used the Weyl multiplet relations
$\cD_A S=S q_A$, $T^-_{12}=-2b/S$ and
$(\cD^B T^-_{Ba})e^a=(2b/S)*_\Sigma q^\flat$ on the bolt; the last
follows from \eqref{eq:SpecialConformalBilinear}.
The relations \eqref{eq:TlogSourceOnBolt} are imposed only after taking
normal derivatives.

We next compute the kinetic multiplet two-form. Its lowest component
is $C_-$, and its first fermion, to linear order in fermions, follows
from the highest-component transformation in (4.3) of
\cite{deWit:2017cle}:
\begin{align}\label{eq:TlogKineticFermion}
\Psi^i_+\big|_{\mathbb T_+}
={}&-2\ii\slashed D\Lambda_-^i
+6B_-^{ij}\varepsilon_{jk}\chi_+^k\nn\\
&
+\frac{\ii}{8}T^-_{AB}\gamma^{AB}\slashed D\Psi_-^i
-\frac{\ii}{8}\gamma^{AB}(\slashed D T^-_{AB})\Psi_-^i\,.
\end{align}
Vary this expression with an arbitrary positive chirality
Q-supersymmetry parameter and extract the $F^-$ and $B^{ij}_+$
combination in \eqref{eqclosedactwo}. The derivatives in
\eqref{eq:TlogKineticFermion} are fully supercovariant: their variations
include the Q- and S-transformations with parameters
$-\delta\psi_A/2$ and $-\delta\phi_A/2$, respectively. 
Keeping these connection terms, we introduce the shifted
variables \eqref{eq:TlogBoltVariables} and use the relations
\eqref{eq:TlogSourceOnBolt} for $\widetilde B$ and $C_-$,
the vanishing of the mixed tangent-normal components of
$F^+$ on the bolt, and the bolt values of $T^-$ and its
derivatives given after \eqref{eq:TlogNormalSource}.
This gives
\begin{align}\label{eq:TlogProjectedTwoForm}
\big(\Psi^+_2|_{\mathbb T_+}\big)_{12}
={}&4S(\cD_1z_2-\cD_2z_1-\cD_3z_4+\cD_4z_3)\nn\\
&+\frac Sb\Tr(\Theta\cD^2\widetilde B)-8bq\cdot y+4b\nabla_Ay^A\nn\\
&+Sp\left[8(f_{33}+f_{44})+12D+\frac bS T^+_{12}
-\frac4b\Tr(\Theta R(\cV)_{34})\right]
+w'\mathcal U\,.
\end{align}
The scalar $\mathcal U$, evaluated below, is independent of the
logarithmic source. The expression preceding $w'\mathcal U$ is the
ordinary weight zero kinetic expression, evaluated on the shifted fields.

To simplify the source-dependent terms, commuting derivatives on the
self-dual two-form gives 
\begin{align}\label{eq:TlogCurlIdentity}
&\cD_1z_2-\cD_2z_1+\cD_3z_4-\cD_4z_3
=\cD^2p-p(R_{11}+R_{22}-2R_{1212}-2R_{1234})\,.
\end{align}
The curvature sign here is that of \eqref{eq:app_Curvature}. Tangential
differentiation of \eqref{eq:TlogSourceOnBolt} also gives
$\Tr(\Theta\cD_a\cD^a\widetilde B)=4b\cD_a\cD^ap$.
Finally, the traces of \eqref{effexpression}, together with \eqref{DetaContraction},  
\eqref{dEtaSU2} and \eqref{NablaqEta}, imply 
\begin{align}\label{eq:TlogCurvatureCancellation}
	&8(f_{33}+f_{44})+12D+4(R_{11}+R_{22})
	-8(R_{1212}+R_{1234})\nn\\
	&\hspace{20mm}+\frac bS T^+_{12}
	-\frac4b\Tr(\Theta R(\cV)_{34})=-8\nabla^\Sigma_aq^a\,.
\end{align}
Substituting these identities and \eqref{eq:TlogNormalSource} into
\eqref{eq:TlogProjectedTwoForm}, the source-dependent terms become
\begin{align*}
&8S\big[\cD_1z_2-\cD_2z_1+q\cdot *_\Sigma z
-q\cdot\cD_\Sigma p-p|q|^2-p\nabla^\Sigma_aq^a\big]
+4b\nabla^\Sigma_a y^a
=\big(\diff_\Sigma\beta_-\big)_{12}\,.
\end{align*}
We have therefore shown that
\begin{align}\label{eq:TlogSourceExactness}
\Psi^+_2|_{\mathbb T_+}|_\Sigma
=\diff_\Sigma\beta_-+w'\mathcal U\,\vol_\Sigma\,.
\end{align}

It remains to evaluate the universal term. Set
$h_A=\cD^B T^-_{BA}$. Undoing the shifts in
\eqref{eq:TlogBoltVariables} and including the affine terms in the
logarithmic transformations gives
\begin{align}\label{eq:TlogUniversalRemainder}
\mathcal U={}&-2Sb\cD^2(S^{-1})
-\Tr\big[\Theta\big(R(\cV)_{12}+R(\cV)_{34}\big)\big]-6bD
+8b|q|^2-4b\nabla_Aq^A\nn\\
&-S(\cD_1h_2-\cD_2h_1)+S(\cD_3h_4-\cD_4h_3)
+\frac{b^2T^+_{12}}{2S}\,.
\end{align}
In particular, the affine transformation $\delta_S\Psi_-=2w'\eta_-$
adds an S-connection contribution $2w'b f_A{}^A$ in
\eqref{eq:TlogKineticFermion}, cancelling the corresponding term from
the triplet shift. The last term in
\eqref{eq:TlogUniversalRemainder} is the contribution
$SC_-T^+_{12}/w'$ from the non-zero lowest component of the output
multiplet, using \eqref{eq:TlogSourceOnBolt}.

The gravitino equation and \eqref{FierzMixOneForm} give
$S^{-1}\cD_A S=q_A-T^+_{AB}\xi^B/(8S)$ near the bolt.
Differentiating this relation, and differentiating
\eqref{eq:SpecialConformalBilinear} before restricting to $\Sigma$, gives
\begin{align}\label{eq:TlogWeylReductions}
-2Sb\cD^2(S^{-1})
&=-2b|q|^2+2b\nabla_Aq^A-\frac{b^2T^+_{12}}{2S}\,,\nn\\
S(\cD_1h_2-\cD_2h_1)
&=-2b\nabla^\Sigma_aq^a+2b|q|^2\,,\nn\\
S(\cD_3h_4-\cD_4h_3)
&=4b(f_{33}+f_{44})-2b\nabla_nq^n+6bD\,.
\end{align}
For the last equality one uses
$\nabla_3\etet1_4-\nabla_4\etet1_3=b\nabla_nq^n$.
This follows by differentiating the definition
\eqref{defEtaEtaOneForm}, using
$\eta_-=-\Theta\epsilon_-/(2S)-\slashed\xi\slashed q\epsilon_-/(2S)$
and $\eta_+=-\ii\slashed q\epsilon_-$ before restriction: the
terms quadratic in $q$ from differentiating the spinors cancel those
from differentiating $\xi$. Thus \eqref{eq:TlogUniversalRemainder}
reduces to
\begin{align}\label{eq:TlogUniversalReduced}
\mathcal U=-\Tr\big[\Theta\big(R(\cV)_{12}+R(\cV)_{34}\big)\big]
+4b\big(|q|^2-\nabla_nq^n+f_{33}+f_{44}\big)\,.
\end{align}
The normal counterpart of \eqref{DetaContraction} is
\begin{align}\label{eq:TlogNormalEtaContraction}
\frac{\ii}{S}\bar\epsilon_{i-}\gamma^n\cD_n\eta^i_+
&=\nabla_nq^n-|q|^2\nn\\
&=f_{33}+f_{44}
+\frac1{4b}\Tr\big[\Theta\big(R(\cV)_{12}-R(\cV)_{34}\big)\big]\,.
\end{align}
The first equality uses \eqref{FierzMixOneForm} and \eqref{DEpsBolt2};
the second follows from $\delta\phi^i_{n+}=0$, with
$\sum_n\gamma^n\gamma^{12}\gamma_n=2\gamma^{12}$ and
$\sum_n\gamma^n\gamma^{34}\gamma_n=-2\gamma^{34}$.
Hence $\mathcal U=-2\Tr(\Theta R(\cV)_{12})$, proving
\begin{align}\label{eq:TlogBoltExactMinus}
\Psi^+_2|_{\mathbb T_+}|_{\Sigma_-}
=-2w'\Tr(R(\cV)\Theta)+\diff_\Sigma\beta_-\,.
\end{align}
The same calculation with zero affine weight proves that the
two-form of the kinetic multiplet constructed from an ordinary
weight zero source is exact on the bolt.

The expression \eqref{eq:TlogBoltOneForm}, evaluated in the original
 supergravity fields, defines a global one-form on the bolt.  Indeed,
$Sz_a e^a$ and $Sp$ are R-symmetry neutral, $q$ is the global bilinear
ratio used in section~\ref{app:Weyl2}, and
$\diff A_--w'A$ is the global affine covariant derivative of the
logarithmic scalar. For the opposite chirality, reverse the normal
orientation and interchange the chiralities, with $A\mapsto-A$.
Then $\xi\mapsto-\xi$ and $\Theta\mapsto-\Theta$, while $b$,
the tangent orientation and the two-form projection are unchanged.
Both the highest-component variation of the source and the
lowest-component variation of the output change sign, so
\eqref{eq:TlogKineticFermion} has the same coefficients. This gives
\eqref{eq:TlogBoltRelation} on $\Sigma_+$, with $\beta_+$ obtained
from \eqref{eq:TlogBoltOneForm} using $S_+,q_+,F^-$ and
$y=\diff A_++w'A+w'q_+^\flat$.

It remains to return the local calculation to the original conformal
 gauge. Under a smooth Weyl rescaling $\widehat g=e^{2\sigma}g$ of the
 full configuration, with the K-gauge restored, the quantities on
 $\Sigma_-$ transform as follows. The one-forms in this equation are
 pulled back to the bolt:
\begin{align}\label{eq:TlogConformalTransfer}
\widehat S&=e^\sigma S\,,\qquad
\widehat p=e^{-\sigma}p\,,\qquad
\widehat q^\flat=q^\flat+\diff_\Sigma\sigma\,,\nn\\
\widehat y&=y\,,\qquad
\widehat z=e^{-\sigma}(z-p *_\Sigma\diff_\Sigma\sigma)\,.
\end{align}
Thus $\widehat\beta_-=\beta_-$, since $*_\Sigma$ on one-forms is
conformally invariant. The T-log output is a primary chiral multiplet
of weight two, so its two-form in \eqref{eqclosedactwo} is invariant.
The moment map $\Theta$ is unchanged on the bolt: the compensating
shift of $\eta$ is proportional to $\gamma^\mu(\partial_\mu\sigma)\epsilon$
and has opposite chirality to $\epsilon$ there. The same statements
hold for $\Sigma_+$.
Both sides of \eqref{eq:TlogBoltRelation} are therefore conformally
 invariant. Returning each local calculation to the original supergravity
 gauge gives the same globally defined $\beta_\pm$, so the identities
 agree on overlaps and establish the result on the whole bolt. 
Combining \eqref{eq:TlogBoltRelation} with
\eqref{SU2boltCoho}, we obtain
\begin{align}\label{eq:TlogBoltClass}
\big[\Psi^\mp_2|_{\mathbb T_\mp}\big]
=8\pi b w'\big[c_1(\cT)\mp c_1(\cN)\big]
\qquad\text{in }H^2_{\mathrm{dR}}(\Sigma_\pm)\,.
\end{align}
Integrating over the closed bolt proves the second relation in
\eqref{WTbolt}, for arbitrary genus of the bolt.

\section{Equivariant characteristic classes}\label{app:Euler}

Here we discuss equivariant characteristic classes and how they are related to the
Weyl-squared and T-log invariants. In section~\ref{app:RelativeLefschetz}
we first use relative equivariant localization to prove the Lefschetz formula
for the Euler characteristic and give the localization formula for the
Pontryagin integral. Section~\ref{app:WeylTlogInvariants} expresses combinations
of the supergravity Lagrangians in terms of these characteristic forms and exact terms,
and compares their localized integrals and equivariant completions.

\subsection{Relative localization and the Lefschetz formula}
\label{app:RelativeLefschetz}

Throughout this subsection, we assume that $\xi$ is a Killing vector
field for the metric $g$ on an oriented Riemannian four-manifold $M$:
\begin{align}
\nabla_{(\mu}\xi_{\nu)}=0\,.
\end{align}
We also assume that $\xi$ generates a one-parameter subgroup of a compact
torus of isometries. The connection $\omega$ below is the Levi-Civita
connection of $g$.

We begin with the equivariant extensions of the Euler and
Pontryagin densities \cite{BV:1982}.
Using the standard definition and sign of the torsion-free
spin connection $\omega^a{}_b$, its curvature $\Omega^a{}_b$ is
\begin{align}
	\Omega = \diff \omega + \omega\wedge \omega\, .
\end{align}
This $\omega^a{}_b$ is the connection $\omega_\mu{}^{ab}$ of \eqref{eq:app_Curvature}, so that $\Omega^{ab}=\frac12R_{\mu\nu}{}^{ab}\diff x^\mu\wedge\diff x^\nu$ with the Riemann tensor of appendix~\ref{app:randomstuff}.
The Euler density is given by
\begin{align}\label{eq:EulerDensity}
	\mathcal{E} &\equiv \frac{1}{32\pi^2}\left(C_{abcd}C^{abcd}-2 R_{ab}R^{ab}+\frac{2}{3}R^2\right) \vol_4\nn\\
	 &=
	\frac{1}{32\pi^2}\left(R_{abcd}R^{abcd}-4 R_{ab}R^{ab}+R^2\right) \vol_4\nn\\
	&= \frac{1}{32\pi^2}\varepsilon_{abcd}\Omega^{ab}\wedge \Omega^{cd} \, .
\end{align}
while the Pontryagin density is
\begin{align}\label{eq:PontryaginDensity}
	\mathcal{P}_1 \equiv -\frac{1}{8\pi^2} \mathrm{Tr}\mskip3mu (\Omega\wedge\Omega) = \frac{1}{8\pi^2}\Omega_{ab}\wedge\Omega^{ab}\, .
\end{align}

Working in a $\xi$-invariant local orthonormal frame $e^a$, the spin
connection is also invariant, and one checks that
\begin{align}
	\mu \equiv -\xi \hook \omega
\end{align}
is a \emph{moment map}. That is, defining
\begin{align}\label{covequivclosed}
	\Phi \equiv \Omega + \mu \quad \Rightarrow\quad 
	D_\xi \Phi = 0\, , 
\end{align}
where $D_\xi \equiv D - \xi \hook$ is the equivariant covariant 
derivative. A useful formula for the moment map is
\begin{align}
	\mu_{ab} = \frac{1}{2}(\diff \xi^\flat)_{ab}\, ,
\end{align}
where the two-form $\diff \xi^\flat$ is converted to 
a skew-symmetric matrix using the inverse frame. 
The expression $\mu=-\xi\hook\omega$ uses an invariant local frame.
The tensorial expression in terms of $\diff\xi^\flat$ defines $\mu$ globally
and remains smooth at fixed points, where an invariant frame need not extend smoothly.

Invariant polynomials in $\Phi$ give the equivariant Euler and
Pontryagin forms \cite{BV:1982}:
\begin{align}\label{equivEuler}
	e(\Phi) \equiv \frac{1}{32\pi^2}\varepsilon_{abcd}\Phi^{ab}\wedge \Phi^{cd} \, .
\end{align}
and
\begin{align}\label{equivp1}
	p_1(\Phi) \equiv -\frac{1}{8\pi^2}\mathrm{Tr}\mskip3mu \Phi\wedge \Phi \, .
\end{align}
Both are equivariantly closed by \eqref{covequivclosed},
$\diff_\xi e(\Phi)=0=\diff_\xi p_1(\Phi)$, and their four-form components
are the ordinary densities:
$e(\Phi)_4=\mathcal E$ and $p_1(\Phi)_4=\mathcal P_1$.

For localization, we take $M$ to be compact, possibly with smooth
boundary, and assume that $\xi$ is tangent to $\partial M$ and nowhere
zero there.
For a $\xi$-invariant even polyform $\Psi_M$ satisfying
$\diff_\xi\Psi_M=0$, the BVAB formula is
\begin{align}\label{eq:RelativeBVABBoundary}
\int_M\Psi_M
&=\int_{\mathscr F}\frac{\Psi_M|_{\mathscr F}}{e_\xi(N\mathscr F)}
+\int_{\partial M}\frac{\xi^\flat}{\diff_\xi\xi^\flat}
\wedge\Psi_M|_{\partial M}\,.
\end{align}
Here $\mathscr F=\{\xi=0\}$, the first integral sums over its connected
components, and $e_\xi(N\mathscr F)$ is the equivariant Euler class of their
normal bundles. Each integral picks out the component of the appropriate form
degree. The inverse of $\diff_\xi\xi^\flat=\diff\xi^\flat-\|\xi\|^2$
is defined by a geometric series in the two-form $\diff\xi^\flat$ and is smooth on $\partial M$ 
because $\xi$ has no zeros there.

Relative localization applies (e.g. see \cite{BenettiGenolini:2026cdw})
when there is also a $\xi$-invariant odd
polyform\footnote{The boundary polyform
$\Phi_{\partial}$ should not be confused with the equivariant curvature $\Phi$.} 
$\Phi_{\partial}$ on $\partial M$ such that
\begin{align}\label{eq:RelativeEquivariantPair}
\diff_\xi\Psi_M=0\,,\qquad
\diff_\xi\Phi_{\partial}=-\Psi_M|_{\partial M}\,.
\end{align}
The pair $(\Phi_{\partial},\Psi_M)$ then represents a relative equivariant
class, and the following integral localizes without a boundary contribution:
\begin{align}\label{eq:RelativeLocalizationFormula}
\int_M\Psi_M+\int_{\partial M}\Phi_{\partial}
=\int_{\mathscr F}\frac{\Psi_M|_{\mathscr F}}{e_\xi(N\mathscr F)}\,.
\end{align}
We will exhibit this pair explicitly for the Euler characteristic below.

We now evaluate both characteristic forms on the fixed sets in four
dimensions. For the Euler form, restriction to a bolt $\Sigma$ or a nut gives
\begin{align}\label{e20}
	e(\Phi)_2 |_\Sigma = \frac{b}{2\pi}\mathcal{E}(\Sigma)\, , \qquad 
	e(\Phi)_0 |_\text{nut} = \frac{b_1b_2}{(2\pi)^2}\, .
\end{align}
Here $\mathcal{E}(\Sigma)=\frac{1}{4\pi}R_\Sigma\vol_\Sigma$ is the
Euler density for the bolt, with intrinsic Ricci scalar $R_\Sigma$.
The weights $b$ and $b_1,b_2$ describe the action of $\xi$ on the oriented
normal two-plane to a bolt and on the two oriented rotation planes at a
nut, respectively.
At a bolt the zero-form $e(\Phi)_0|_\Sigma$ vanishes.

For the Pontryagin form, the corresponding restrictions are
\begin{align}\label{p20}
	p_1(\Phi)_2 |_\Sigma = \frac{b}{(2\pi)^2}2 R(\mathcal{N})\, , \qquad 
	p_1(\Phi)_0 |_\text{nut} = \frac{b_1^2+b_2^2}{(2\pi)^2}\, .
\end{align}
Here $R(\mathcal{N})$ is the curvature two-form 
for the $SO(2)$ normal bundle $\mathcal{N}$ to the bolt inside $M$.
Note that both the two-form 
and zero-form contribute to the bolt term in \eqref{p1integral}, 
where for a bolt one has $p_1(\Phi)_0|_\Sigma=b^2/(2\pi)^2$ 
(the nut result with $b_1=b$, $b_2=0$).

Applying \eqref{eq:RelativeBVABBoundary} to $e(\Phi)$ gives
\begin{align} \label{intEquivEuler}
\int_M\mathcal E
&=\sum_{\text{nuts}}\frac{(2\pi)^2}{b_1b_2}e(\Phi)_0
+\sum_{\text{bolts}}\frac{2\pi}{b}\int_\Sigma e(\Phi)_2
+\int_{\partial M}\frac{\xi^\flat}{\diff_\xi\xi^\flat}\wedge e(\Phi)\nn\\
&=\sum_{\text{nuts}}1+\sum_{\text{bolts}}\chi(\Sigma)
+\int_{\partial M}\frac{\xi^\flat}{\diff_\xi\xi^\flat}\wedge e(\Phi)\,,
\end{align}
where in the second line we used the Gauss--Bonnet theorem
on the closed bolt $\Sigma$.
To obtain the Euler characteristic we use the Gauss--Bonnet formula
for a manifold with boundary \cite{Eguchi:1980jx}, which expresses the
integer $\chi(M)$ as
\begin{align} \label{eulerboundary}
	\chi(M)=\int_M\mathcal{E}
	- \int_{\partial M}T(\omega,\omega^0)\, ,
\end{align}
where the integrand in the boundary integral is the \textit{transgression form} of the Euler density, which is a three-form on $\partial M$ defined by
\begin{align}
	T(\omega, \omega^0) \equiv \frac{1}{16\pi^2}\varepsilon_{abcd}\Big(\mskip1mu \fund^{ab}\wedge \Omega^{cd}
	-\frac{2}{3}\mskip1mu \fund^{ab}
	\wedge \fund^c{}_e\wedge \fund^{ed}\Big)\,,
\end{align}
where $\omega^0$ is the spin connection of a product metric near the boundary that agrees with the original metric on $\partial M$, and $\fund^a{}_b\equiv\omega^a{}_b-(\omega^0)^a{}_b$ denotes the second fundamental form of the boundary. 

Since $e(\Phi)_4=\mathcal E$, the bulk term in \eqref{eulerboundary}
is already the integral of the equivariant Euler form. To complete the boundary
term, we use the \textit{equivariant transgression form}
\cite{Berline:1983zer}, a polyform on $\partial M$ given by
\begin{align}
	T_\xi(\omega,\omega^0) = T(\omega,\omega^0)+\frac{1}{32\pi^2}\varepsilon_{abcd}(\mu+\mu^0)^{ab}\fund^{cd}\,,
\end{align}
where $\mu^0=-\xi\lrcorner \omega^0$, and we assume that the product metric corresponding to $\omega^0$ is $\xi$-invariant. The top-form is the ordinary transgression form, $T_\xi(\omega,\omega^0)_3=T(\omega,\omega^0)$. The equivariant transgression form satisfies $\diff_\xi T_\xi(\omega,\omega^0) = [e(\Phi) - e(\Phi^0)]|_{\partial M}$,
where $\Phi^0=\Omega^0+\mu^0$ is the equivariant curvature associated to $\omega^0$. Acting with $\Phi^0$ on a normal vector to the boundary gives zero, which implies $e(\Phi^0)|_{\partial M}=0$, and thus \begin{align}\label{dTxi}
	\diff_\xi T_\xi(\omega,\omega^0) = e(\Phi)|_{\partial M}\,.
\end{align}
Equation~\eqref{dTxi} is precisely the relative class condition
\eqref{eq:RelativeEquivariantPair}, with
\begin{align*}
\Phi_{\partial}=-T_\xi(\omega,\omega^0)\,,\qquad
\Psi_M=e(\Phi)\,.
\end{align*}
The relative integral in \eqref{eq:RelativeLocalizationFormula} is therefore
$\chi(M)$. Comparing \eqref{eq:RelativeLocalizationFormula} with
\eqref{intEquivEuler} gives
\begin{align}
	\int_{\partial M} T(\omega,\omega^0)= \int_{\partial M} \frac{\xi^\flat}{\diff_\xi \xi^\flat}\wedge e(\Phi)\,.
\end{align}
Thus the transgression integral cancels the boundary contribution
in \eqref{intEquivEuler} when substituted into \eqref{eulerboundary}.
The remaining fixed point terms give
\begin{align}\label{lef}
	\chi(M) = \sum_{\text{nuts}}1 + \sum_{\text{bolts}}\chi(\Sigma)\, .
\end{align}
This last equation is also sometimes called the 
Lefschetz fixed point formula for the Euler characteristic, which we have proven directly 
by  applying relative equivariant localization to the Gauss-Bonnet formula \eqref{eulerboundary}.
This proof immediately extends to any other even dimension. The relative class identification above makes explicit how the
relative equivariant localization formalism of \cite{BenettiGenolini:2026cdw}
enters this proof.

For the Pontryagin form, applying the same BVAB formula to the
fixed point data above gives
\begin{align}\label{p1integral}
	\int_M \mathcal{P}_1 = \sum_{\text{nuts}} \frac{b_1^2+b_2^2}{b_1 b_2}+\sum_{\text{bolts}} \int_{\Sigma} c_1(\mathcal{N}) + \text{boundary term}\, .
\end{align}
The boundary term is
$\int_{\partial M}\frac{\xi^\flat}{\diff_\xi\xi^\flat}\wedge p_1(\Phi)$,
as in \eqref{eq:RelativeBVABBoundary}. Both the two-form and zero-form
contributions at a bolt are crucial: with
$c_1(\mathcal N)=R(\mathcal N)/(2\pi)$, they give
$2c_1(\mathcal N)-c_1(\mathcal N)=c_1(\mathcal N)$.

The bulk integral in \eqref{p1integral} is related to the signature
$\tau(M)$: for a closed oriented four-manifold,
$\int_M\mathcal P_1=3\tau(M)$. With a boundary, the signature theorem
requires additional boundary contributions. The cancellation established
above for $\chi(M)$ does not extend directly: although
$e(\Phi^0)|_{\partial M}=0$, the corresponding Pontryagin form need not
vanish. Thus \eqref{p1integral} gives a localization formula for the bulk
integral, with a remaining boundary contribution.\footnote{For a metric
that is a product near the boundary, the Atiyah--Patodi--Singer signature
formula is
\[
\tau(M)=\frac13\int_M\mathcal P_1-\eta_{\mathrm{sig}}(\partial M)\,,
\]
where $\eta_{\mathrm{sig}}$ is the eta invariant of the odd signature operator
on even forms. A general metric requires an additional local transgression
correction. See e.g. \cite{Eguchi:1980jx} and, for equivariant versions,
\cite{donnelly1978eta}.}

\subsection{Weyl-squared and T-log invariants}
\label{app:WeylTlogInvariants}

We now return to supersymmetric configurations of conformal
supergravity satisfying the assumptions of section~\ref{sec:BVAB}, with
$\xi$ conformal Killing for the supergravity metric~$g$:
\begin{align}
\nabla_{(\mu}\xi_{\nu)}=\BilinearConf g_{\mu\nu}\,,
\qquad \left.\BilinearConf\right|_{\{\xi=0\}}=0\,.
\end{align}
We first relate the Weyl-squared and T-log Lagrangians to characteristic
densities, including their exact terms. For the final comparisons with
the Levi-Civita equivariant forms of section~\ref{app:RelativeLefschetz},
we will further restrict to $\xi$ Killing for $g$.
The ordinary bosonic identities \eqref{WL}--\eqref{WTtoeulerp1}
below require neither supersymmetry nor the Killing assumption.

Substituting the Weyl-squared components \eqref{weylsqchiraldecomp} into
the action formula \eqref{genactform} gives
\begin{align}\label{WL}
	\mathcal{L}_{\mathbb{W}^2_\pm}\vol_4 & = 32\mskip2mu\Big[- C^\mp_{abcd}C^{\mp abcd}-2 R(A)_{ab}^\mp R(A)^{\mp ab} - \frac{1}{2} R(\mathcal{V})^\mp_{ab}{}^i{}_jR(\mathcal{V})^{\mp ab}{}^j{}_i - 3 D^2\nonumber\\
	& \qquad \quad+ \frac{1}{4}(T^\mp)^{ab}D_aD^c(T^\pm)_{cb} + \frac{1}{1024}(T^\mp)^2 (T^\pm)^2\Big]\vol_4\, ,
\end{align}
where 
the curvature tensors are given in \eqref{curvatures}.
For the sum, we thus have 
\begin{align}\label{WLsum}
	&-\frac{1}{32}(\mathcal{L}_{\mathbb{W}^2_+}+\mathcal{L}_{\mathbb{W}^2_-})\vol_4  = 
	\Big[C_{abcd}C^{abcd}+2 R(A)_{ab} R(A)^{ab}+ \frac{1}{2} R(\mathcal{V})_{ab}{}^i{}_jR(\mathcal{V})^{ab}{}^j{}_i 
	+6 D^2 \nonumber\\
	&\qquad - \frac{1}{4}(T^-)^{ab}D_aD^c(T^+)_{cb}
	- \frac{1}{4}(T^+)^{ab}D_aD^c(T^-)_{cb}
	- \frac{1}{512}(T^-)^2 (T^+)^2\Big]\vol_4\, ,
\end{align}
For the difference we find
\begin{align}\label{WLdiff}
\frac{1}{32}&(\mathcal{L}_{\mathbb{W}^2_+}-\mathcal{L}_{\mathbb{W}^2_-})\vol_4
=\Big[C_{abcd}*C^{abcd}+2R(A)_{ab}*R(A)^{ab}\nn\\
&\qquad\qquad\qquad\qquad+\frac{1}{2}R(\mathcal{V})_{ab}{}^i{}_j*R(\mathcal{V})^{ab}{}^j{}_i
+\frac{1}{4}\nabla_aJ^a\Big]\vol_4\nn\\
&=2\Omega^{ab}\wedge\Omega_{ab}+4R(A)\wedge R(A)
+R(\mathcal{V}){}^i{}_j\wedge R(\mathcal{V}){}^j{}_i
-\frac{1}{4}\dd(*J^\flat)\,,
\end{align}
where the R-symmetry invariant vector $J^a$ is given by
\begin{align}
J^a\equiv (T^-)^{ab}D^c(T^+)_{cb}-(T^+)^{ab}D^c(T^-)_{cb}\,.
\end{align}
Here $\Omega^{ab}_{\mu\nu}=R_{\mu\nu}{}^{ab}$ denotes the Riemann curvature viewed as an $\mathtt{so}(4)$-valued two-form, with the standard sign convention of section~\ref{app:RelativeLefschetz}, which is also that of \eqref{eq:app_Curvature}.
To obtain \eqref{WLdiff} 
we used \eqref{Dsquared}, \eqref{connectiondefs}, the identity
\begin{align}\label{Tpmidentity}
	(T^-)_{[a}{}^b(T^+)_{c]b} = 0\,,
\end{align}
and recall \eqref{Kgauge} that we work in the K-gauge $b_\mu=0$. 
The identity \eqref{Tpmidentity} cancels the $f$ contributions,
while the remaining derivative terms give
$\nabla_aJ^a=(T^-)^{ab}D_aD^c(T^+)_{cb}-(T^+)^{ab}D_aD^c(T^-)_{cb}$.
Note that \eqref{WLdiff} differs from (2.53) of \cite{Bobev:2021oku}: the last term in the expression there
vanishes by \eqref{Tpmidentity} and there is no $\nabla_aJ^a$ term.

Similarly, starting from
\eqref{tlogaexpressions}, \eqref{eq:T-comp} for the component fields of the T-log multiplets, 
in the K-gauge one obtains 
\begin{align}\label{TlogL}
	\mathcal{L}_{\mathbb{T}_\pm}\vol_4 & = w' \Big[- R_{ab}R^{ab}+\frac{1}{3}R^2- R(A)_{ab}R(A)^{ab} -\frac{1}{2}R(\mathcal{V})^\pm_{ab}{}^i{}_j R(\mathcal{V})^{\pm ab}{}^j{}_i -3D^2\nonumber\\
	&+\frac{1}{4}(T^\mp)^{ab}D_a D^c(T^\pm)_{cb}	+\frac{1}{1024}(T^\mp)^2(T^\pm)^2
	+\frac{1}{2w'}\nabla_aV^a_\pm\Big]\vol_4\,,
\end{align}
where expressions for $V^a_\pm$, 
which are built out of  components of the $\log \Phi'_\mp$ multiplet used in the construction of the T-log multiplet, 
can be obtained from (4.7) of \cite{Butter:2013lta} and $\nabla_a$ is the Levi-Civita covariant derivative, as explained 
around \eqref{caldeeisnabladee}. 
We thus have for the sum:
\begin{align}\label{TlogLsum}
	&\frac{1}{w'}(\mathcal{L}_{\mathbb{T}_+} +\mathcal{L}_{\mathbb{T}_-})\vol_4\nn\\
	&\quad= \Big[- 2R_{ab}R^{ab}+\frac{2}{3}R^2- 2R(A)_{ab}R(A)^{ab}-\frac{1}{2}R(\mathcal{V})_{ab}{}^i{}_j R(\mathcal{V})^{ ab}{}^j{}_i -6D^2 \nonumber\\
	&\qquad+\frac{1}{4}(T^-)^{ab}D_a D^c(T^+)_{cb}
	+\frac{1}{4}(T^+)^{ab}D_a D^c(T^-)_{cb}
	+\frac{1}{512}(T^\mp)^2(T^\pm)^2\Big]\vol_4\nn\\
	&\qquad-\frac{1}{2w'}\dd *(V_++V_-)\,,
\end{align}
and for the difference:
\begin{align}\label{TlogLdiff}
\frac{1}{w'}(\mathcal{L}_{\mathbb{T}_+}-\mathcal{L}_{\mathbb{T}_-})\vol_4
&=-R(\mathcal{V}){}^i{}_j\wedge R(\mathcal{V}){}^j{}_i
-\frac{1}{2w'}\dd *(V_+-V_-)-\frac{1}{4}\dd(*J^\flat)\,.
\end{align}
Thus \eqref{TlogLdiff} agrees with a topological density up to an exact form.
As in \eqref{WLdiff}, the $J^a$ divergence is not given in (2.53) of
\cite{Bobev:2021oku}.

These expressions immediately give
\begin{align}\label{WTsum}					   
	\Big[-\frac{1}{32}\big(\mathcal{L}_{\mathbb{W}^2_+}+\mathcal{L}_{\mathbb{W}^2_-}\big)+\frac{1}{w'}\big(\mathcal{L}_{\mathbb{T}_+}+\mathcal{L}_{\mathbb{T}_-}\big)\Big]\vol_4 & =
	32\pi^2\mathcal{E}  -\frac{1}{2w'}\dd *(V_++V_-)\, ,
\end{align}
where $\mathcal{E}$ is the Euler density defined in \eqref{eq:EulerDensity}.
Similarly, one can compute
\begin{align}\label{WTdiff}
&\Big[\frac{1}{32}\big(\mathcal{L}_{\mathbb{W}^2_+}-\mathcal{L}_{\mathbb{W}^2_-}\big)
+\frac{1}{w'}\big(\mathcal{L}_{\mathbb{T}_+}-\mathcal{L}_{\mathbb{T}_-}\big)\Big]\vol_4\nn\\
&\qquad=16\pi^2\mathcal{P}_1+4\mskip1mu\diff[A\wedge R(A)]
-\frac{1}{2w'}\dd *(V_+-V_-)-\frac{1}{2}\dd(*J^\flat)\,,
\end{align}
where $\mathcal{P}_1$ is the Pontryagin density defined in \eqref{eq:PontryaginDensity}. 
Notice that since globally $A$ is an $SO(1,1)$ gauge field, where the identity component of this group 
is contractible, $A$ can be taken to be a global 
one-form and the second term in \eqref{WTdiff} 
is exact.

Adding and subtracting \eqref{WTdiff} from \eqref{WTsum} pairs the
characteristic combinations $\mathcal E\pm\tfrac12\mathcal P_1$ with one
Weyl-squared and one T-log invariant of opposite chiralities:
\begin{align}\label{WTtoeulerp1}
\Big[-\frac{1}{16}\mathcal{L}_{\mathbb{W}^2_\mp}
+\frac{2}{w'}\mathcal{L}_{\mathbb{T}_\pm}\Big]\vol_4
&=32\pi^2\Big(\mathcal{E}\pm\frac{1}{2}\mathcal{P}_1\Big)\nn\\
&\quad\pm4\mskip1mu\diff[A\wedge R(A)]-\frac{1}{w'}\dd *V_\pm
\mp\frac{1}{2}\dd(*J^\flat)\,.
\end{align}

Under the assumptions of section~\ref{sec:BVAB}, we can localize the
individual invariants using the supersymmetric equivariant forms
\eqref{eqclosedactwo}. Their chiral support is complementary:
$\mathbb W^2_\mp$ contributes at nuts and bolts of chirality $\pm$, whereas
$\mathbb T_\pm$ contributes at those of chirality $\mp$. Each multiplet thus
contributes only where the spinor has the opposite chirality. The nut and
bolt formulas \eqref{genclocresult}, \eqref{WTbolt} give:
\begin{align}
	\frac{1}{16}\int_M\mathcal{L}_{\mathbb{W}^2_\mp}\vol_4& = 32\pi^2\left[ \sum_{\text{nuts}_\pm}  \mp\frac{(b_1\pm b_2)^2}{2b_1b_2} - \sum_{\text{bolts}_\pm}\int_{\Sigma}\big[c_1(\mathcal{T})\pm \frac{1}{2}c_1(\mathcal{N})\big]\right]\nonumber\\
&\qquad+\text{boundary}\, ,\nonumber\\[4pt]
	\frac{2}{w'}\int_M\mathcal{L}_{\mathbb{T}_\pm}\vol_4 & = 32\pi^2\left[ \sum_{\text{nuts}_\mp}  \pm\frac{(b_1\pm b_2)^2}{2b_1b_2} + \sum_{\text{bolts}_\mp}\int_{\Sigma}\big[c_1(\mathcal{T})\pm \frac{1}{2}c_1(\mathcal{N})\big]\right]\nonumber\\
&\qquad+\text{boundary}\, ,
\end{align}
where $\int_\Sigma c_1(\mathcal{T})= \chi(\Sigma)$.
The T-log bolt contribution follows from the proof in
appendix~\ref{app:Tlog}, with the source regularity assumption stated there. 
Note these formulae are also consistent with the results for 
the four-derivative on-shell action in minimal gauged supergravity 
\cite{Bobev:2021oku, Genolini:2021urf}.  
In the latter case also the boundary terms are fully worked out, and indeed 
all cancel.

For the remainder of this subsection, we further assume that $\xi$
is Killing for the supergravity metric $g$, equivalently,
\begin{equation}\label{eq:AppendixDKillingAssumption}
\BilinearConf=0\qquad\text{on }M\,.
\end{equation}
We may then use the Levi-Civita equivariant forms and localization formulas
of section~\ref{app:RelativeLefschetz} for this same metric.

Substituting \eqref{intEquivEuler} and \eqref{p1integral} into the
integral of \eqref{WTtoeulerp1} expresses this combination in terms of
fixed point data and boundary contributions. Comparing with the individual
fixed point contributions above gives a consistency check of
\eqref{WTtoeulerp1}. The boundary contributions include both the BVAB
boundary terms and the exact terms displayed in \eqref{WTtoeulerp1}.
These contributions can all be made explicit, while further boundary terms
may be required in the full action, as discussed in the main text.

Finally, we show that the four-form identity
\eqref{WLdiff} for the difference of Weyl-squared invariants extends to a
relation between the corresponding full equivariant polyforms on $M$,
up to an equivariantly exact term.
The left hand side has the equivariant completion
$\frac{1}{32}(\Psi^+|_{\bW^2_+}-\Psi^-|_{\bW^2_-})$, while the curvature terms on the
right hand side have the equivariant completion
$16\pi^2 p_1(\Phi)+4\PsiSO^2+\Tr(\PsiSU^2)$.
The complete right hand side also contains the exact four-form
$-\tfrac14\diff(*J^\flat)$. The fixed point set $\mathscr{F}=\{\xi=0\}$ of $\xi$ is a disjoint union of nuts and bolts, so the restriction of all these polyforms to the fixed point set picks out the two-form and zero-form components. The condition \eqref{eq:AppendixDKillingAssumption}, together with
the fixed point relation $\BilinearSO=\pm\BilinearConf$ of
section~\ref{sec:FixedPointRestrictions}, gives
$\BilinearSO|_{\mathscr F}=0$ and hence $\PsiSO^2|_{\mathscr F}=0$. Together with \eqref{WeylSquared2formSU2} and \eqref{WeylSquared0formSU2}, this implies
\begin{align}	\label{Wplus-WminusOnF}
	\frac{1}{32}\big(\Psi^+|_{\bW^2_+}-\Psi^-|_{\bW^2_-}\big) = 16\pi^2 p_1(\Phi) + 4\PsiSO^2 +\Tr(\PsiSU^2)\,\quad \text{on $\mathscr{F}$.}
\end{align}
A priori, this equality only holds on the fixed point set $\mathscr{F}$. Using the compact torus assumption of section~\ref{sec:BVAB},
we may apply Proposition~2.1 in \cite{Berline:1985kirillov}, which states that the restriction map from equivariant cohomology of $\diff_\xi$ on $M$ to de Rham cohomology of the fixed point set $\mathscr{F}$ is an isomorphism.
Although the proposition is stated for compact $M$, its proof also applies to non-compact $M$ under the compact torus assumption used here.
We have proven that the equality \eqref{Wplus-WminusOnF} holds pointwise on $\mathscr{F}$, so it also holds in de Rham cohomology. The theorem then implies that this equality holds globally on $M$, up to some equivariantly exact polyform $\diff_\xi \Lambda$, so
\begin{align}
	\frac{1}{32}\big(\Psi^+|_{\bW^2_+}-\Psi^-|_{\bW^2_-}\big) = 16\pi^2 p_1(\Phi) + 4\PsiSO^2 +\Tr(\PsiSU^2)+\diff_\xi\Lambda\,\quad \text{on $M$.}
\end{align}
Comparing the four-form components with \eqref{WLdiff} gives
\begin{align*}
\diff\Lambda_3=-\frac{1}{4}\diff(*J^\flat)\,,
\end{align*}
where $\Lambda_3$ is the three-form component of $\Lambda$. Thus the
exact term in \eqref{WLdiff} is included in $\diff_\xi\Lambda$.

\bibliographystyle{utphys}
\bibliography{helical}{}

\end{document}